\documentclass[amsmath,twocolumn,twocolappendix]{aastex702}
\usepackage{xcolor}

\newcommand{\teff}{\ensuremath{T_{\text{eff}}}}

\newcommand{\prot}{\ensuremath{P_{\rm rot}}}
\newcommand{\bprp}{\ensuremath{(G_{\rm BP}-G_{\rm RP})_0}}
\newcommand{\mg}{\ensuremath{M_{G,0}}}
\newcommand{\rj}{\ensuremath{r_{\rm J}}}

\defcitealias{Hunt2023}{HR23}
\defcitealias{Hunt2024}{HR24}

\begin{document}

\title{When Do Star Clusters Become the Field?}

\author[orcid=0000-0001-6037-2971]{Andrew W. Boyle}
\altaffiliation{NSF Graduate Research Fellow}
\affiliation{Department of Physics and Astronomy, The University of North Carolina at Chapel Hill, Chapel Hill, NC 27599, USA}
\email[show]{awboyle@unc.edu}

\author[orcid=0000-0002-0514-5538]{Luke G. Bouma}
\affiliation{Caltech/IPAC, Pasadena, CA 91125, USA}
\email{lbouma@ipac.caltech.edu}

\author[orcid=0000-0003-3654-1602]{Andrew W. Mann}
\affiliation{Department of Physics and Astronomy, The University of North Carolina at Chapel Hill, Chapel Hill, NC 27599, USA}
\email{awmann@unc.edu}

\begin{abstract}
 Star clusters and associations provide precise stellar ages, which anchor our understanding of how young stars and planets evolve. However, these groups disperse, and the fraction of stars that remain in clusters at a given age has not been measured directly. Existing estimates rely on counts of clusters, because a star-by-star measurement requires ages for stars with no known group, which membership cannot provide. Here, we measure the fraction of stars in bound clusters and known associations as a function of age, using empirical color--magnitude diagram and rotation ages for 541,336 stars within 500~pc from the TESS All-Sky Rotation Survey. We find that about 20\% of stars lie inside bound open clusters at 5--10~Myr, 6\% at 15--150~Myr, and about 1\% by 500--900~Myr. Membership in cataloged associations lasts longer but also declines: nearly all stars belong to an association at 10~Myr, about half at 30~Myr, and 20--30\% at 100~Myr. Stars outside bound clusters spread out quickly, and by about 100~Myr their positions and velocities are similar to those of field stars. The field is therefore built early, with four in five stars already outside a bound cluster at 10~Myr. Beyond a few tens of megayears, most stars cannot be connected to their birth association, so studies limited to spatiokinematic members, including searches for young planets, miss most stars of those ages. We release our empirical age code, our selection corrections, and ages for every star in the catalog.
\end{abstract}


\section{Introduction}\label{sec:intro}

Coeval stellar populations are among our best tools for studying stellar and planetary evolution. Young planets contract and lose their atmospheres over their first few hundred megayears \citep[e.g.,][]{OwenWu2013, GinzburgCorepowered2018}, so mapping that evolution requires host stars with precise ages, which membership in a cluster or association provides \citep[e.g.,][]{mannZODIACALEXOPLANETSTIME2016, newtonTESSHuntYoung2019, Vach2024, Barber2024b}. Open clusters likewise anchor empirical models of stellar spin-down and gyrochronology \citep{skumanichTimeScalesCA1972, Meibom2015, curtisWhenStalledStars2020, Bouma2023}, calibrate age indicators such as lithium depletion and chromospheric activity \citep{mamajekImprovedAgeEstimation2008, soderblomAgesStars2010}, and trace the chemical and dynamical history of the Galactic disk \citep{2002ARA&A..40..487F, Cantat-Gaudin2020_ages}.

Alas, clusters do not last. Many stars never belong to a bound cluster at all and fewer than 4--7\% of bound clusters survive to the age of the Pleiades \citep{2003ARA&A..41...57L}. This ``infant mortality'' was originally attributed to the expulsion of residual gas \citep{1980ApJ...235..986H, 2006MNRAS.373..752G}, but stars form over a continuous range of densities \citep{2010MNRAS.409L..54B}, and only the densest regions may remain bound, leaving most stars in groups that are unbound from the outset \citep{2012MNRAS.426.3008K, 2020MNRAS.495..663W}. Estimates of the fraction of stars that form in bound clusters near the Sun are correspondingly low, $\sim7$--$16\%$ \citep{2012MNRAS.426.3008K, 2021A&A...645L...2A}. Clusters that do survive then lose stars gradually through two-body relaxation, mass loss from stellar evolution, the Galactic tidal field, and encounters with giant molecular clouds \citep{2003MNRAS.340..227B, 2005A&A...441..117L, 2006MNRAS.371..793G}.

Stars that leave a cluster do not immediately vanish into the field. Gaia has revealed extended coronae and tidal tails around nearby clusters \citep[e.g.,][]{Roser2019, Meingast2021} and elongated, unbound strings of young stars \citep{Kounkel2019}, and in the Orion and Sco-Cen complexes roughly one-third of cataloged cluster members have left their cluster boundaries by 10--30~Myr \citep{2026arXiv260905179A}. The stellar census therefore divides into bound clusters, unbound but still identifiable groups, and the field, and the fraction assigned to each depends on how membership and boundedness are defined. Averaged over stars of all ages, only $\sim0.1\%$ reside in bound clusters \citep[][hereafter HR24]{Hunt2024}.

The fraction of stars that remain clustered at each age limits what clusters and associations can tell us. It determines how many coeval populations survive to each age, and therefore the age beyond which stars must be dated individually. It also determines whether the survivors are representative: if only the most massive or compact clusters outlive a few hundred megayears, the rotation sequences, abundances, and planets measured in them may reflect a particular birth environment rather than the typical one \citep[e.g.,][]{2020RSOS....701271P}. And it governs how long a field star can be traced back to its birth group \citep[e.g.,][]{2010ApJ...713..166B, 2019ApJ...884L..42K}. Yet the fraction of stars in bound clusters has so far been inferred indirectly, from counts of embedded and open clusters or from the cluster age function, rather than measured star by star as a function of age.

The guiding question for this work begins where open clusters end: what fraction of stars of a given age reside in clustered populations, and how quickly does that fraction decline as clusters release their stars into the field? Answering this requires ages for stars outside known groups, which membership cannot provide. Two observables provide such ages over complementary ranges. Pre-main-sequence stars fade toward the main sequence as they contract, so their position on a color--magnitude diagram (CMD) gives an age that is most informative below $\sim100$~Myr, especially for K and M dwarfs \citep[e.g.,][]{2018A&A...620A.172Z, kerrStarsPhotometricallyYoung2021}. Rotation is a poor clock at these ages, but once FGK stars converge onto the slow-rotator sequence (by 80--100~Myr), their periods follow well-calibrated spin-down relations \citep[e.g.,][]{Bouma2023}. Together the two methods span the ages over which we expect most cluster dissolution to occur.

Here, we combine CMD and rotation ages for the $\sim10^6$ stars within 500~pc with rotation periods from the TESS All-Sky Rotation Survey \citep[TARS;][]{Boyle2026} to measure the fraction of stars in bound clusters and in recognizable associations as a function of age. We correct the counts for the TARS selection function, remove binaries that masquerade as young stars, and account for residual age errors by unfolding the observed age distributions through an empirical response matrix. We find that only $\sim20\%$ of stars at 5--10~Myr reside in bound clusters, falling below 10\% by 20~Myr and to $\sim1\%$ by 500--900~Myr, and that more than half of stars older than 30~Myr do not reside in an identifiable population. Sections~\ref{sec:overview}--\ref{sec:inference} describe our methods. Readers interested mainly in our results should read Section~\ref{sec:overview} for an overview of our procedure but can then skip to Section~\ref{sec:results}, followed by our discussion (Section~\ref{sec:discussion}) and conclusions (Section~\ref{sec:conclusions}).

\section{Overview of the Approach}\label{sec:overview}

Our goal is to measure the fraction of stars of a given age that reside in a clustered population and to trace how the non-clustered stars disperse into the field. This requires three quantities for every star (a clustered or non-clustered label, an adoption probability weight, and an age posterior), followed by a population-level correction for residual age errors. We proceed as follows.

\begin{enumerate}
 \item \textit{Define the clustered and non-clustered populations} (Section~\ref{sec:bound}). We label each star as clustered or non-clustered under several membership definitions, ranging from gravitationally bound open cluster members to any star in a cataloged association.

 \item \textit{Correct for the TARS adoption probability} (Section~\ref{sec:completeness}). We train a neural-network ensemble on stars with literature rotation periods to predict the probability that TARS adopts a period, given each star's Gaia photometry and sector-level periodogram statistics, and weight each detection by the inverse of this probability.

 \item \textit{Estimate an age for every star} (Section~\ref{sec:ages}). We compute an empirical CMD age by interpolating between reference cluster sequences, which is informative for pre-main-sequence stars, and a rotational age with \texttt{gyro-interp} \citep{Bouma2023}, which is informative once stars reach the main sequence, and combine the two posteriors where both apply.

 \item \textit{Remove binaries and define the dateable sample}
 (Sections~\ref{sec:binaries} and \ref{sec:sample_definition}). We remove astrometric, spectroscopic, and photometric binaries, the last identified with a random-forest classifier, and restrict the sample to stars where both the adoption probability correction and at least one age method apply.

 \item \textit{Unfold the age distributions} (Section~\ref{sec:inference}). We build an empirical response matrix from benchmark cluster and Kepler-field stars of known age, and use iterative Bayesian unfolding to recover the true age distributions of the clustered and non-clustered populations from their observed, adoption probability-weighted histograms.
 
 \item \textit{Measure the clustered fraction} (Section~\ref{sec:results}). The ratio of the unfolded clustered and total counts in each age bin gives the clustered fraction. 
 
\end{enumerate}

\section{Data}\label{sec:data}

\subsection{The TARS catalog}\label{subsec:tars}

We start from the 1,046,317 stars with measured rotation periods in the TARS catalog \citep{Boyle2026}. For every star we compute a dereddened absolute magnitude and color from the Gaia DR3 photometry and parallax,
\begin{equation}
\mg = G - 5\log_{10}\!\left(\frac{1000\ {\rm mas}}{\varpi\,{\rm }}\right) + 5 - k_G A_0,
\end{equation}
and similarly for $G_{\rm BP}$ and $G_{\rm RP}$. The extinction $A_0$ at the star's position is integrated through the three-dimensional dust map of \citet{2024A&A...685A..82E}. The \citet{2024A&A...685A..82E} map uses the dimensionless extinction scale of \citet{2023MNRAS.524.1855Z}. To convert these values to $A_0$, we interpolate the extinction curve from the latter study at 550~nm, obtaining a conversion factor of 2.68, which we apply to both the extinctions and their uncertainties. The passband coefficients $k_X(A_0, \bprp)$ are the Gaia EDR3 polynomials of \citet{Fitzpatrick2019}. The magnitude uncertainty $\sigma_m$ combines the photometric error, the parallax error (inflated for stars with elevated RUWE following \citealt{ElBadry2025}), and the uncertainty in $A_0$ along the line of sight. The color uncertainty $\sigma_c$ combines the $G_{\rm BP}$ and $G_{\rm RP}$ photometric errors with the extinction term. Following this procedure, the median uncertainties across the stars with adopted TARS periods are 0.01 mag in color and 0.02 mag in \mg. The color error grows toward redder colors, reaching 0.02 mag at $\bprp > 3$, while the \mg{} error peaks at 0.04 mag near $\bprp \approx 2$ and falls again for the nearest M dwarfs.

\subsection{Defining cluster membership}\label{sec:bound}

The clustered fraction depends on the adopted definition of a cluster, for which there is no universal consensus. Rather than choose one, we label every star as clustered or non-clustered under a ladder of definitions, ordered from strictest to most inclusive. The strictest definition, gravitationally bound members of open clusters, measures how quickly stars leave bound clusters. The most inclusive, any star that a published catalog places in an association, measures how long stars remain identifiable with any group at all. The definitions we consider are:

\begin{enumerate}
 \item \textit{Inside the Jacobi radius} --- An \citetalias{Hunt2024} member located within the Jacobi radius (\rj) of a group designated as an open cluster. \citetalias{Hunt2024} used completeness-corrected cluster masses to estimate the Jacobi radius as the distance to the first Lagrange point in the Galactic tidal field. This provides a dynamical boundary between bound cluster members and stars in the surrounding corona or tidal tails. They also classified each group as an open cluster or a moving group; the latter is any group with a mass below that required to establish a Jacobi boundary. 
 \item \textit{Any member inside the \citet{Hunt2023} tidal radius} --- \citet{Hunt2023} (hereafter HR23) defined a tidal radius for each group as the largest radius at which each cluster can be significantly separated from the field population. This value is generally larger than the Jacobi radius.
 \item \textit{Any member in \citetalias{Hunt2023}} --- No cuts on tidal or Jacobi radius are applied, so this includes coronae and tidal tails out to the limits of the \citetalias{Hunt2023} clustering algorithm.
 \item \textit{Kerr et al. + \citetalias{Hunt2023}} --- \citet{Kerr2023} performed a clustering search focused on young stars, so we concatenate the two lists.
 \item \textit{Any member in MOCAdb} --- We download the membership lists compiled in the Montreal Open Clusters and Associations database \citep[MOCAdb;][]{2026ApJS..287....8G} and concatenate them. We make no assessment as to the quality of these membership lists so this definition is best thought of as ``Has a study said that this star could be part of an association?''.
\end{enumerate}

The first two definitions test our sensitivity to how a bound cluster is delimited; the last three test current search and membership-assignment methods.

Throughout the paper we use clustered and non-clustered when a statement applies to any of these definitions. Because the Jacobi radius is a dynamical boundary, we call clustered and non-clustered stars under the first definition bound and unbound, and we call stars under the catalog definitions association members and non-members.

\section{The TARS Adoption Probability Corrections}\label{sec:completeness}

\subsection{Motivation}

TARS does not adopt a period for every rotating star, and the probability that it does depends on brightness, spectral type, observing coverage, and choices made in building the catalog. Without a correction, we would measure the clustered fraction among stars \textit{with an adopted TARS period} rather than among the underlying population of rotators. We therefore estimate the probability that TARS adopts a period for each star and weight each detection by its inverse. We release these weights on the TARS Zenodo page\footnote{\url{https://doi.org/10.5281/zenodo.19917941}}.

The standard approach is injection--recovery \citep[e.g.,][]{2016ApJ...828...99C}, which for rotation would inject synthetic variability \citep[e.g., \texttt{butterpy};][]{2022ApJ...927..219C} and repeat the period search \citep[e.g.,][]{aigrainTestingRecoveryStellar2015, Claytor2024, 2026ApJS..282...10S}. The probability that TARS adopts a period, however, depends not only on a star's period and variability amplitude but on how its evolving spot signal is sampled in each sector, because TARS searches sectors independently before combining them. Simulating this would require assumptions about active-region evolution and sector-level noise. We instead use stars with independently measured literature periods as a calibration population and ask which of them TARS adopts. This preserves the real variability, noise, and coverage of the TESS data, at the cost of assuming that the calibration sample spans the parameters that drive TARS period adoption, which we test below.

\subsection{The adoption probability model}

We model the adoption probability $C_i$ as
\begin{equation}
 C_i \equiv P(D_i=1\mid\boldsymbol{x}_i,\ \mathrm{rotator}),
 \label{eq:completeness_probability}
\end{equation}
where $D_i=1$ if star $i$ has an adopted TARS period,  $\boldsymbol{x}_i$ contains its Gaia and TESS photometry, observing coverage, and sector-level measurements, and ``rotator'' means that the model is trained on stars that have a literature rotation period measurement. The target is adoption of \emph{any} TARS period, not agreement with the literature period, so $C_i$ is the probability a star appears in the TARS catalog, not that its period is correct. We refer to $C_i$ as the adoption probability.

The calibration sample combines the rotation catalogs of \citet{McQuillan2014} for Kepler, \citet{reinholdStellarRotationPeriods2020} for K2, and \citet{Lu2022} for ZTF, restricted to stars searched by TARS (32,710, 16,823, and 18,894 stars, respectively). The three cover complementary populations. The Kepler sample is dominated by old, slowly rotating field stars \citep{2022ApJ...937...94M, Bouma2024b}, the K2 sample includes open clusters of 4--4000~Myr \citep{2023ApJS..268...30L}, and the ZTF sample adds high-amplitude M dwarfs and stars in the TESS continuous viewing zones. Together they span, and exceed, the spectral types, periods, and amplitudes in TARS. We split the 68,180 unique stars into seven folds stratified by survey and adoption outcome, using five for training (48,886 stars), one for validation (9,771), and one for testing (9,770). The test fold is not used for fitting or calibration.

The model is a multilayer perceptron (MLP) with a global branch and a sector branch. The global inputs are the Gaia $G$, $G_{\rm BP}$, and $G_{\rm RP}$ magnitudes, the TESS magnitude, and the number of sectors. The sector branch takes the 32 per-sector measurements from TARS Table~4 \citep{Boyle2026}, which include the periods, powers, and signal-to-noise ratios of the five strongest periodogram peaks, variability amplitudes, point-to-point scatter, and fit statistics, along with the camera, CCD, and an eight-dimensional learned sector embedding. It shares weights across sectors and pools them by their mean and maximum, masking the padding used to give stars a common number of sectors, so it accepts any number of sectors in any order. These measurements exist for adopted and non-adopted stars alike. We do not supply the literature period, age, distance, or cluster membership. The global and sector branches each have two hidden layers, of 32 and 64 units respectively, and their pooled outputs pass through a final network with hidden layers of 64 and 32 units and a single output. We train five networks with different random seeds and average their logits to reduce variance from initialization and optimization. We then map the mean logit $\bar{\ell}_i$ to a probability with a logistic calibration, $C_i=[1+\exp(-a\bar{\ell}_i-b)]^{-1}$, with $a$ and $b$ fit to the validation fold in order to ensure our predicted probabilities are accurate.

\subsection{Count correction and validation}

The corrected count of a population is
\begin{equation}
 N_{\rm corr}
 = \sum_{i}\frac{1}{C_i}.
 \label{eq:completeness_count}
\end{equation}
Below $C=0.05$ the weights become unstable and overestimate the number of missed stars, so we restrict the correction to stars with $C_i>0.05$ (weights below 20), which we call the supported sample.

\begin{figure*}
 \centering
 \includegraphics[width=\linewidth]{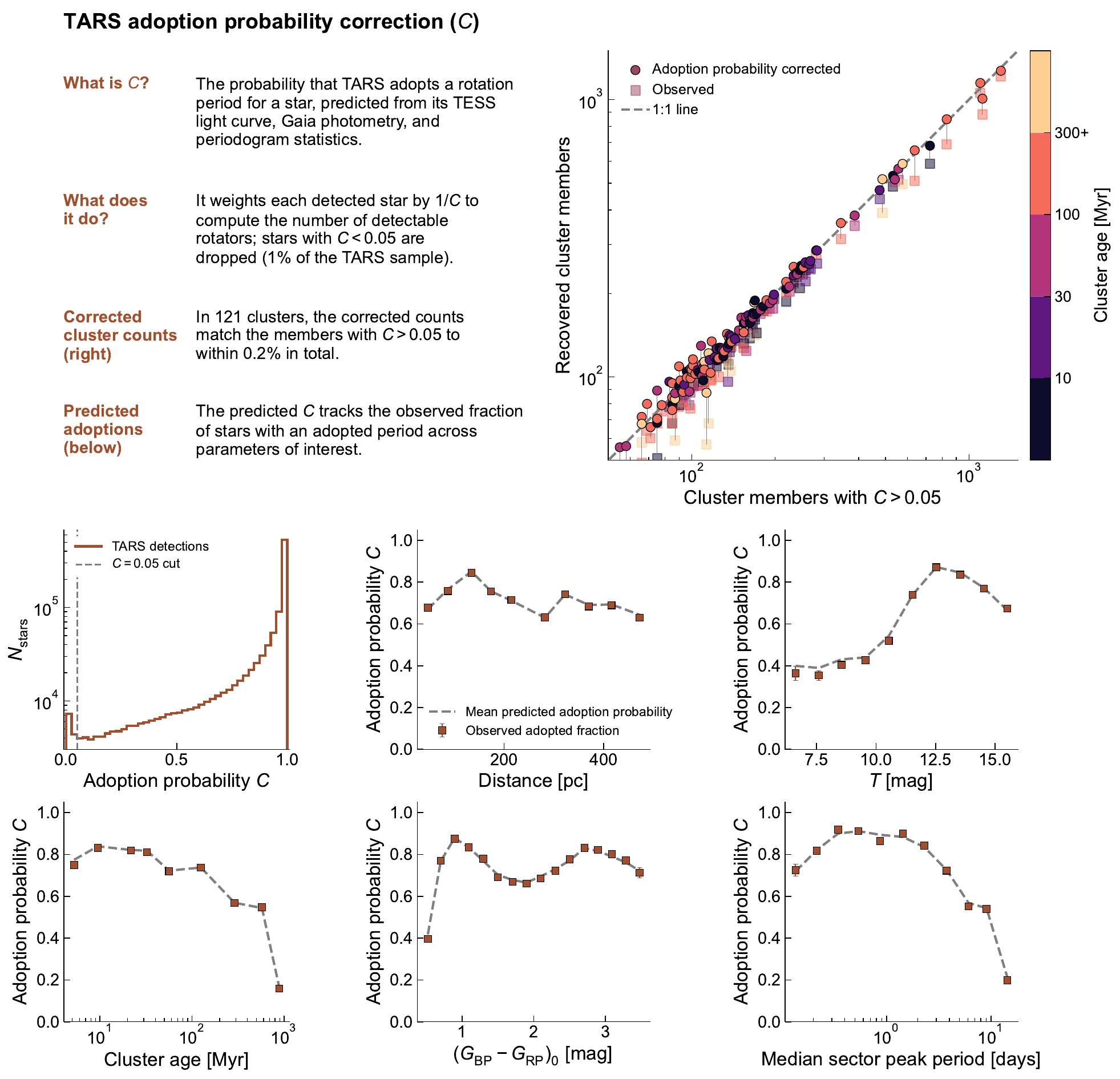}
 \caption{
 \textbf{Inverse-probability weights recover the number of supported cluster members to a few percent.}
 \textit{Upper right:} Adoption probability corrected counts (circles) and uncorrected adopted counts (squares) for the $C>0.05$ sample in the \citetalias{Hunt2023} clusters, compared with the number of searched members passing the same cut. Vertical segments connect the two estimates for each cluster, colors indicate cluster age, and the dashed line marks equality. Ages are used only for display, not as model inputs. The uncorrected counts lie below the 1:1 line while the corrected counts bracket the line, implying the adoption probability correction can accurately predict missed detections within its applicability range.
 \textit{Middle left:} The adoption probability distribution of the TARS sample. The $C < 0.05$ spike is removed in further analysis.
 \textit{Lower two rows:} Mean predicted adoption probability (gray dashed curves) and observed TARS adoption fractions (brown squares) among \citetalias{Hunt2023} cluster members, without an adoption probability cut, as functions of distance, TESS magnitude, age, color, and the median strongest periodogram peak period across sectors. The latter is available even when TARS does not adopt a period. Each star's age is the \citetalias{Hunt2023} age for its cluster.
 }
 \label{fig:completeness}
\end{figure*}

On the held-out test fold, corrected counts reproduce the number of supported searched stars to $3.0\%$ for Kepler (1,930 vs.\ 1,990), $0.8\%$ for K2 (759 vs.\ 765), and $1.3\%$ for ZTF (2,325 vs.\ 2,296). As an independent test, we apply the model without retraining to \citetalias{Hunt2023} members of the 121 clusters within 500~pc that have more than 100 members searched by TARS. Of their 24,618 supported searched members, 21,867 have adopted periods. The inverse-weighted count of these is 24,568 ($-0.2\%$), with a median absolute error of 3.1\% per cluster (Figure~\ref{fig:completeness}, upper right panel). The predicted adoption probability also tracks the observed adoption fraction as a function of distance, magnitude, age, color, and periodogram peak period (Figure~\ref{fig:completeness}, lower two rows). The adoption probability is low for bright stars, most of which lie above the Kraft break, and for stars whose spin-down pushes their periods beyond TESS's reach. It recovers for M dwarfs, which rotate faster and vary with larger amplitudes at a given age.

We estimate uncertainties in corrected counts with 1,000 Monte Carlo realizations. Each realization resamples the five networks with replacement and refits the logistic calibration to a bootstrap resampling of the validation stars. It applies the resulting model to every star jointly, preserving the correlated effect of model changes on the total, while the supported sample is held fixed at its nominal $C_i>0.05$ selection. Of the 1,046,317 stars in TARS, 1,034,652 (98.9\%) are supported. Their corrected count is 
\begin{equation} 
\widehat N_{\rm TARS,supp}
 = \left(1.492^{+0.044}_{-0.032}\right)\times10^{6}
 \quad\left({}^{+2.96\%}_{-2.14\%}\right).
\label{eq:tars_corrected_total} 
\end{equation} 
This corrected count implies that the default TARS adopts a period for 69.3\% of stars within the supported range.

\subsection{Scope of the correction}

The correction recovers only stars whose periods TESS can detect. In the Pleiades ($\sim$135~pc, $\sim$120~Myr), 1,098 of 1,230 searched members are supported, and their corrected count exceeds the supported membership by 4.6\%. In NGC~752 ($\sim$430~pc, $\sim$1.4~Gyr), only 87 of 292 are supported, and the corrected count falls 4.4\% short. Both are recovered within their support, but most of NGC~752's cool members are too faint at 430~pc for TESS to detect their rotation, and no reweighting can restore them.     

This residual incompleteness cancels in the clustered fraction if clustered and non-clustered stars of the same age have similar properties. It could fail at older ages, when mass segregation has preferentially moved fainter, lower-mass stars into tidal features. Missing those stars would bias the clustered fraction high. We test this with the ratio 
\begin{equation}
 R_{\rm supp} = \frac{f_{\rm supp,bound}}{f_{\rm supp,unbound}},
\end{equation}
where $f_{\rm supp}$ is the fraction of searched stars in each population that is supported. We compute $R_{\rm supp}$ for members of \citetalias{Hunt2024} open clusters inside and outside the Jacobi radius. We require membership probabilities of at least 0.5 and at least ten searched members on each side, which leaves 43 clusters, and adopt the \citetalias{Hunt2023} ages. The median $R_{\rm supp}$ in the 0--20, 20--50, 50--100, 100--200, and 200--400~Myr bins is 1.00, 0.95, 0.95, 1.03, and 1.00, with no trend in age. The cluster-to-cluster scatter (0.05--0.15) includes unity in every bin except 50--100~Myr. That bin contains four clusters, three of which are individually consistent with unity, and a real 5\% deficit there would most naturally reflect field contamination among the outer members. Faintness alone therefore does not set detectability, because the larger amplitudes of low-mass stars offset their faintness, an effect the model captures through the photometry and sector-level features. We conclude that selection into the supported sample does not favor bound or unbound members of the same cluster.

\section{Stellar ages}\label{sec:ages}

Gyrochronology is well calibrated at ages older than $\sim80$~Myr \citep{Bouma2023}. At younger ages, stellar rotation is dominated by the initial spin (which varies from star to star) and spin-up while contracting onto the main sequence. For younger stars we use a star's position on a color-magnitude diagram to derive its age. We first describe our framework for estimating CMD-based ages, then present the rotation-based ages and the procedure for combining them into a final age estimate for each star over 0--4000~Myr. 

\subsection{Empirical CMD Ages}\label{subsec:cmd}\label{sec:cmd}

Below 50~Myr, pre-main-sequence models often disagree with one another and with lithium-based ages \citep[e.g.,][]{Jeffries2023_eagles, 2024A&A...690A..16R}. We therefore adopt an empirical approach where we calibrate our ages by comparing a star's CMD position to that of reference clusters with well-established, independently determined ages. Similar methods have been used to estimate ages for young associations \citep{bellSelfconsistentAbsoluteIsochronal2015, gagneTauAssociation602020, Boyle2023}. 
One difference here is that such studies inferred ages from the association CMD sequence; here we extend their approach to estimate individual stellar ages.

For a star with observed color $c = (G_{\rm BP} - G_{\rm RP})_0$ and magnitude $m = M_{\rm G, 0}$ (and uncertainties $\sigma_c$, $\sigma_m$), the posterior probability of its age $t$ is:

\begin{equation}
p(t \mid c, m) \propto \mathcal{L}(t)\,\pi(t).
\label{eq:cmd_posterior}
\end{equation}

We assume a Gaussian likelihood accounting for uncertainties in both magnitude and color. The likelihood compares the observed magnitude with the magnitude $\mu(c, t)$ that a star of age $t$ would have at that color:

\begin{equation}
\mathcal{L}(t) = \int \mathcal{N}\!\left(m \,\middle|\, \mu(\tilde{c}, t),\ \sigma(\tilde{c}, t)\right)\,
 \mathcal{N}\!\left(\tilde{c} \,\middle|\, c,\ \sigma_c\right)\, d\tilde{c}.
\label{eq:cmd_like}
\end{equation}
Here $\tilde{c}$ is the star's true color, $\mu(\tilde{c},t)$ is the magnitude the model assigns to a star of age $t$ at that color, and $\sigma(\tilde{c},t)$ is the expected scatter about it. Because the sequences are steep, a small color error translates into a larger magnitude error, so we marginalize over the true color with the second Gaussian rather than evaluating the model at the observed color alone.

We adopt a prior $\pi(t)$ that is flat in age between 0 and 4000~Myr. Beyond the data $(c, m, \sigma_c, \sigma_m)$, the ingredients that have to be specified are the model sequence $\mu(c, t)$ and the width $\sigma(c, t)$. We describe each in turn below.

The model is a set of eight empirical cluster sequences in the \mg{}--\bprp{} plane, each with an adopted age: UBC~17a at 4.6 Myr, $\rho$~Lup at 14.4~Myr, the $\beta$~Pictoris moving group at 24.3 Myr, IC~2602 at 52.5 Myr, $\alpha$~Persei at 79 Myr, the Pleiades at 127.4 Myr, MELANGE-5 at 210~Myr, and Coma Berenices at 675 Myr. The ages of $\beta$~Pic, IC~2602, $\alpha$~Per, and the Pleiades are lithium depletion boundary (LDB) ages from \citet{Galindo-Guil2022}, which helps create a homogeneous age scale with \texttt{gyro-interp} \citep{Bouma2023}, who also use the \citet{Galindo-Guil2022} LDB ages to anchor part of their age scale and which we use for our rotation-based ages. We adopt the UBC~17a age from \citetalias{Hunt2023}, $\rho$~Lup from \citet{2023A&A...678A..71R}, MELANGE-5 from \citet{Thao2024}, and the Coma Ber age from \citet{2025ApJ...993..144A}. 

\begin{figure}
 \centering
 \includegraphics[width=1\linewidth]{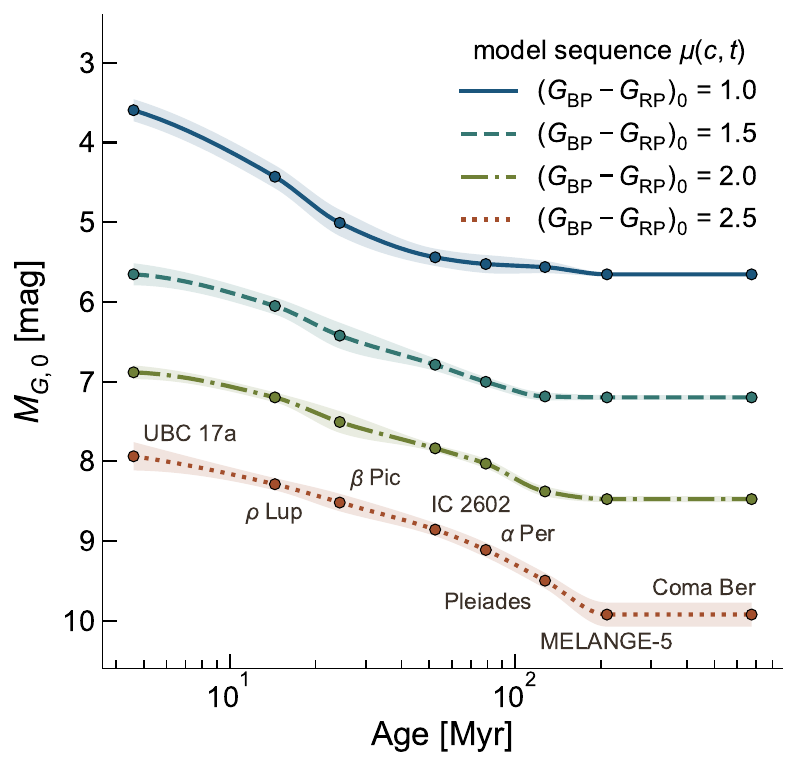}
 \caption{
 \textbf{The path stars follow as they age on a Gaia color-magnitude diagram.}
 Our interpolated paths show the implied luminosity decrease at various colors as stars contract toward the main sequence. Each curve is the model sequence $\mu(c, t)$ at a fixed color. Points mark the eight reference clusters and the curves between them are the PCHIP interpolation.
 }
 \label{fig:cmd_paths}
\end{figure}

The sequences for these clusters were created with the \texttt{EmpiricalArchive} code\footnote{\url{https://empirical-isochrones.readthedocs.io/en/latest/}} from \citet{2024A&A...690A..16R}. Rather than adopt sequences from \citet{2024A&A...690A..16R}, we used their code to fit each benchmark cluster with our de-reddened Gaia DR3 photometry so that the CMD sequences lie on the same scale as the rest of our sample. Between the references, the magnitude at age $t$ and color $c$ is the interpolation of the sequences at fixed color. We follow \citet{Bouma2023} and use Piecewise Cubic Hermite Interpolating Polynomial (PCHIP) interpolation to interpolate a cubic polynomial through the references that cover that color in log age. Figure~\ref{fig:cmd_paths} shows the resulting paths that stars of different colors follow through the CMD as they contract toward the main sequence.

Each reference sequence has an intrinsic width. For a reference cluster of age $t$ we take all members, manually exclude any obviously overluminous stars in the CMD (indicative of an unresolved binary), and measure the scatter in \mg{} in a sliding window of $\pm 0.25$ mag in color, using the median absolute deviation so that any remaining binaries do not dominate. This gives $\sigma_{{\rm seq}}(c)$ for each reference as a function of color. The width of the model at age $t$ is then the quadrature sum of the photometric error, the sequence scatter interpolated between the references in the same way as the magnitude, and a systematic floor,
\begin{equation}
\sigma^2(c, t) = \sigma_m^2 + \sigma_{\rm seq}^2(c, t) + \sigma_{\rm sys}^2.
\label{eq:cmd_sigma}
\end{equation}

The floor absorbs any unaddressed systematic issues (such as uncertainty in our extinction corrections) and keeps the likelihood from becoming unrealistically sharp for bright stars with tiny photometric errors.

We evaluate Equation~\ref{eq:cmd_like} with 15-point Gauss--Hermite quadrature in $\tilde{c}$ on a grid that runs from 0 to 4000 Myr with 1 Myr spacing between 4.6 and 675 Myr and 5 Myr spacing above. Below the youngest reference cluster and above the oldest the data cannot distinguish ages, so the posterior is held flat at its edge value. A star that lies above the UBC~17a sequence has a posterior that is flat below 4.6 Myr, and a star on the main sequence has a posterior that is flat from 675 Myr to the end of the grid.

The value of $\sigma_{\rm sys}$ was set empirically. We rebuilt the posteriors of the $\beta$~Pic, IC~2602, $\alpha$~Per, and Pleiades members for a grid of $\sigma_{\rm sys}$ from 0 to 0.3~mag and took the mean log posterior density at the adopted cluster age so that the chosen $\sigma_{\rm sys}$ value maximizes the probability the posteriors assign to the true age. This procedure finds that the best fit $\sigma_{\rm sys}$ value across these test clusters is 0.05~mag.

\begin{figure*}
 \centering
 \includegraphics[width=1\linewidth]{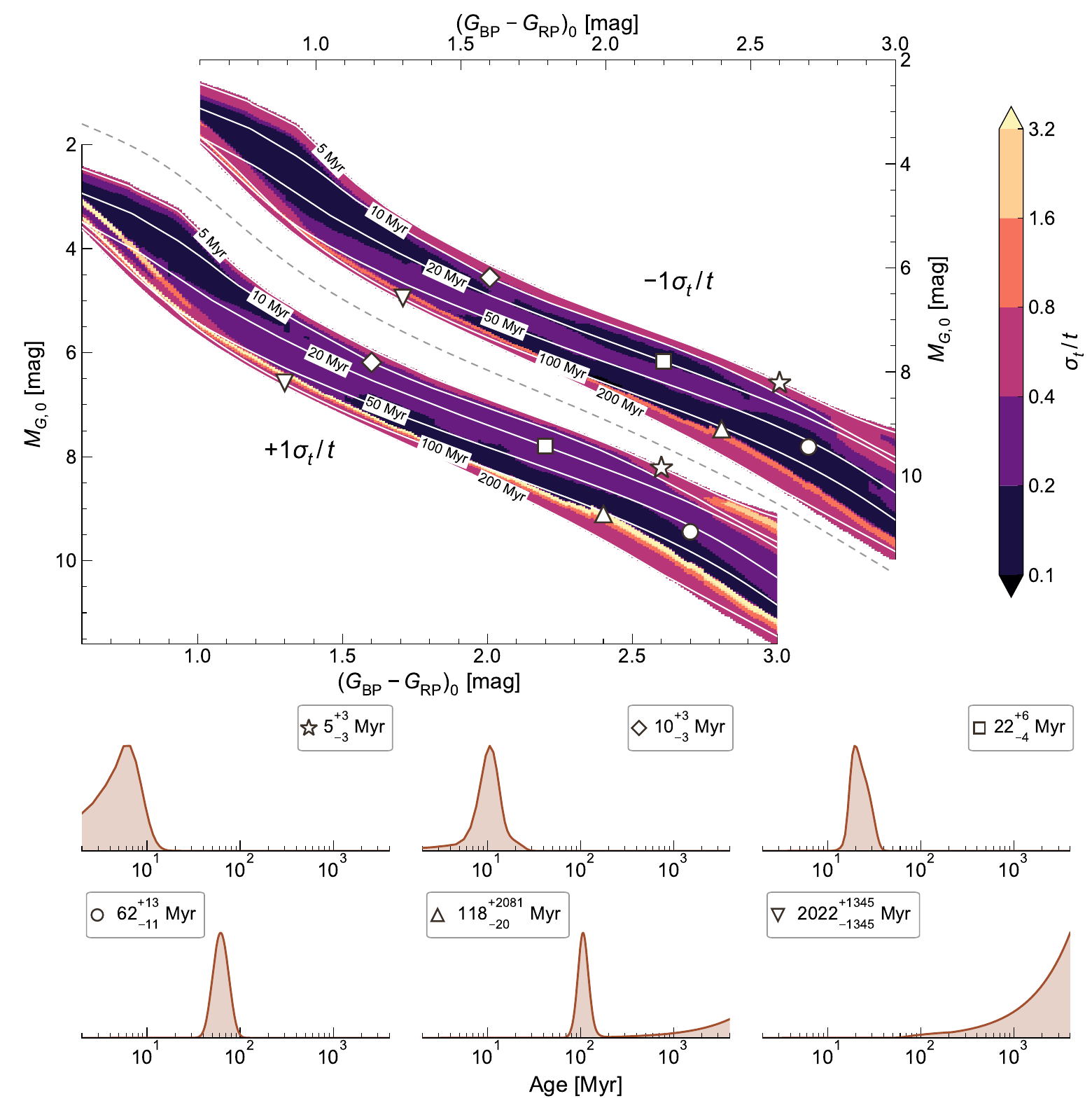}
 \caption{\textbf{The precision of our CMD ages across the color--magnitude
  diagram.} 
  \textit{Top:} Upper ($+1\sigma_t/t$, lower left) and lower ($-1\sigma_t/t$, upper right) age uncertainties as a fraction of the median age, for synthetic stars with uncertainties of 0.01~mag in color and 0.02~mag in $M_{G,0}$. A value of 0.1 $\sigma_t / t$ indicates an uncertainty of 10\% on the median age. The second map is the same CMD, shifted for clarity. White lines are the model sequences at the labeled ages. 
  \textit{Bottom:} Age posteriors of six example stars marked by white symbols on the maps, with the median age and 16th--84th percentile range beside each symbol.}
\label{fig:cmd_precision}
\end{figure*}

Figure~\ref{fig:cmd_precision} shows the precision yielded by this procedure. We placed synthetic stars on a grid of color and absolute magnitude, gave each the median uncertainties of our sample (0.01~mag in color and 0.02~mag in $M_{G,0}$), and calculated its age posterior. The maps show the upper and lower uncertainties as a fraction of the median age. Positions brighter than the youngest reference sequence or fainter than the oldest are left blank, because the posterior there is flat to the edge of the age grid. The ages are most precise where the reference sequences are well separated, which is at young ages and red colors. Along the faint edge of the grid the photometric uncertainties begin to reach the main sequence, where stars of all older ages overlap. The posterior there gains a long tail toward old ages, and the upper uncertainty grows to several times the median age.

The lower panels of Figure~\ref{fig:cmd_precision} show the posteriors of six
example stars. Stars well above the main sequence have narrow posteriors, with uncertainties of 20--60\% from 5 to 60~Myr. A star in the pale band of the upper-uncertainty map has a sharp peak near 120~Myr and a tail extending to several Gyr. A star on the main sequence itself has a posterior that only excludes ages below $\sim$100~Myr, and for such stars the CMD age carries little information.

\subsubsection{Validation of CMD ages}\label{subsubsec:cmd_validation}

To validate our CMD ages, we selected three clusters with LDB ages from \citet{Galindo-Guil2022} that were not used to construct the reference sequences: NGC~2547, IC~2391, and Tuc~Hor. We adopted the NGC~2547 and IC~2391 membership lists from \citetalias{Hunt2023}. Tuc~Hor is absent from that catalog, so we obtained its membership list from the Montreal Open Clusters and Associations database \citep[MOCAdb;][]{2026arXiv260215695G}. We retained members with adopted TARS periods and manually excluded stars that had converged to the main sequence or were clear photometric binaries in the Gaia CMD. We then calculated an age posterior for each remaining star using the empirical CMD framework described above.

We combine the individual age posteriors, $p_i(t)$, using a hierarchical Bayesian model:
\begin{equation}
 \mathcal{L}(\mu,\sigma)
 =
 \prod_{i=1}^{N}
 \int p_i(t)\,\mathcal{N}(t\mid\mu,\sigma)\,dt,
 \label{eq:stacker}
\end{equation}
where $\mu$ and $\sigma$ describe the mean and dispersion of the cluster age distribution. We evaluate this model with \texttt{PosteriorStacker} \citep{2020MNRAS.498.5284B}, which uses \texttt{UltraNest} \citep{2021JOSS....6.3001B} for posterior sampling, and report the inferred mean $\mu$ and its uncertainty as the cluster age.

For NGC~2547, we obtain $47.9^{+1.1}_{-1.2}$~Myr, compared with the LDB age of $43.5^{+1.7}_{-4.0}$~Myr. For IC~2391, we obtain $61.8\pm1.6$~Myr, compared with $57.7^{+0.5}_{-1.0}$~Myr. For Tuc~Hor, we obtain $55.2^{+1.4}_{-1.2}$~Myr, compared with $51.0^{+0.5}_{-0.2}$~Myr. These held-out comparisons therefore indicate a 5--10\% systematic when applying the method outside its calibration sample. These ages are sufficient for our purposes, especially given that the relative ages of these clusters have the correct ordering.

We also repeat the procedure for three clusters included in the reference sample. For $\beta$~Pic we obtain $25.5^{+1.8}_{-1.9}$~Myr, compared with our adopted reference age of $24.3 \pm 0.3$~Myr. For IC~2602, we obtain $53.9^{+0.9}_{-2.8}$~Myr, compared with its LDB age of $52.5^{+2.2}_{-3.7}$~Myr. For $\alpha$~Per (Melotte~20), we obtain $83.0^{+1.1}_{-1.0}$~Myr, compared with $79.0^{+1.5}_{-2.3}$~Myr. 

Our empirical CMD age code is available on GitHub\footnote{\url{https://github.com/awboyle/cmd-interp}}. The code can additionally perform the extinction corrections and Gaia photometry uncertainty calculations, enabling a user to reproduce our results or derive CMD-based ages for their own stars of interest.

\subsection{Rotation Ages}\label{subsec:gyro}\label{sec:gyro}

For stars with a rotation period we compute an age posterior with \texttt{gyro-interp} \citep[\texttt{v0.6;}][]{Bouma2023}, which interpolates between the empirical rotation sequences of reference clusters from $\alpha$~Per (80 Myr) to M67 (4 Gyr). The inputs are the TARS adopted period and \teff. We apply it to stars with $3800 \le \teff \le 6200$ K, the range over which the model is calibrated, with a \teff{} uncertainty of 50 K for every star and period uncertainties from TARS. The posterior is evaluated on a grid from 0 to 4000 Myr in 5 Myr steps with a flat prior in age, using the \texttt{pchip\_m67} interpolation and the model's 4 Gyr extrapolation option for the oldest stars. Below 80 Myr the model has no reference sequences and the posterior is flat.

\subsection{Combining posteriors}\label{subsec:combining}\label{sec:combining}

The CMD and rotation methods constrain age through different observables. For stars with both estimates, we combine their posteriors:
\begin{equation}
 p(t\mid{\rm CMD},\prot)
 \propto
 p(t\mid{\rm CMD})\,p(t\mid\prot,\teff).
\end{equation}
We interpolate both posteriors onto a common grid spanning 0--4000~Myr in 1~Myr steps, multiply them, and normalize the product. Because both posteriors use the same flat
prior, this is equivalent to multiplying the likelihoods. Stars with only one age estimate retain that posterior. When the two methods agree, their product is sharper than either posterior alone. When they disagree, as may occur for a spun-up binary whose CMD position indicates an older age, the combined estimate balances the competing constraints, with its location and width determined by their overlap.

\begin{figure*}
 \centering
 \includegraphics[width=1\linewidth]{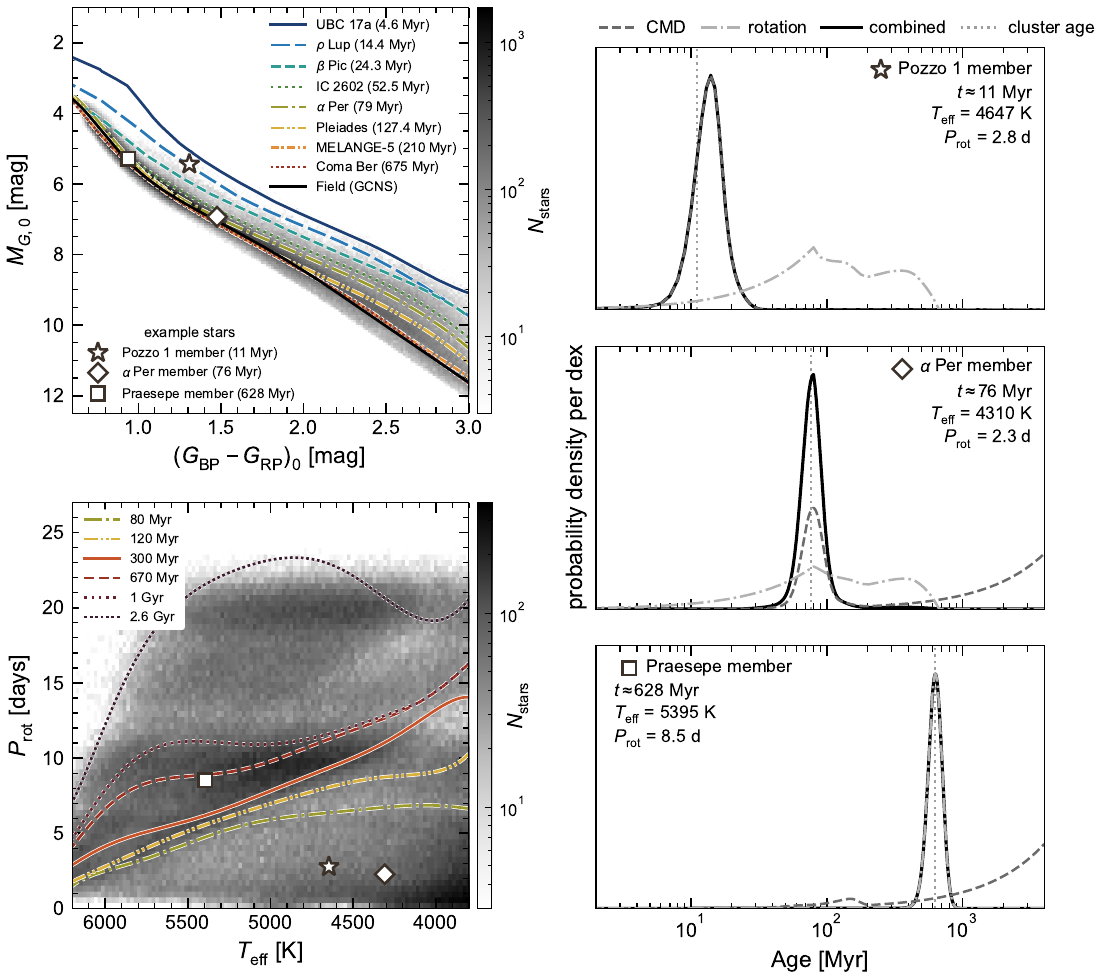}
 \caption{
 \textbf{Our combination of empirical CMD ages and rotation-based ages lets us derive ages for individual stars from 4 -- 4000 Myr.}
 \textit{Upper left}: the eight reference sequences, de-reddened, over the TARS stars that pass our sample cuts (gray; Section~\ref{sec:sample_definition}). Three example cluster members are marked: a Pozzo~1 member (star), an $\alpha$~Per member (diamond), and a Praesepe member (square). The Pozzo~1 and $\alpha$~Per members are elevated above the main-sequence so are dateable by the CMD, while the Praesepe member has already converged to the main sequence so receives a flat, old-age posterior.
 \textit{Lower left:} The same three stars in rotation-temperature space. The curves are \texttt{gyro-interp} sequences at the labeled ages. Only the older Praesepe member provides a useful rotation age with our methodology.
 \textit{Right}: the age posteriors of those three stars from the CMD (dashed), from rotation (dash-dotted), and their combination (solid), as probability density per dex. The gray dashed line is the cluster age. The CMD posterior dominates for the two young stars and carries no information for the main-sequence star. The combination of the two age-dating methods allows us to derive accurate ages across the pre-main sequence and main-sequence.}
 \label{fig:cmd_ages}
\end{figure*}

Figure~\ref{fig:cmd_ages} shows three regimes. The Pozzo~1 member (${\sim}11$~Myr) has a CMD age of $9.8^{+2.5}_{-2.2}$~Myr; its rotation posterior is flat over that range, so the combined posterior is unchanged. The $\alpha$~Per member lies where the older sequences converge in the CMD, so its CMD posterior is broad with a long old-age tail ($844^{+2154}_{-770}$~Myr), while rotation gives $97.6^{+230}_{-68}$~Myr. Their product suppresses the tail and yields $76.4^{+12.0}_{-9.8}$~Myr, consistent with the LDB age of $79.0^{+1.5}_{-2.3}$~Myr. The Praesepe member is on the main sequence, so its CMD posterior is flat ($1967^{+1388}_{-1387}$~Myr) and the combined age, $627^{+77}_{-72}$~Myr, is set by rotation ($628^{+77}_{-72}$~Myr).


\subsection{The Impact of Metallicity}\label{subsec:metallicity}

Our reference clusters have near-solar metallicities \citep{Netopil2016, Spina2017}, so a star with a different metallicity can receive a biased CMD age: at fixed \teff, metal-rich stars are brighter and therefore appear younger. In Appendix~\ref{app:cmd_met}, we quantify this effect by using PARSEC isochrones \citep{Bressan2012_PARSEC} to predict how much metallicity shifts a star's position on a CMD, apply this shift to synthetic stars, and re-derive their CMD ages. For young stars ($t<20$~Myr), variations of $\pm0.1$~dex in metallicity produce age shifts smaller than the CMD age uncertainties. By 50~Myr, the typical shift is comparable to these uncertainties, and by 100~Myr it is larger. 

As shown in Sections~\ref{subsec:gyro} and \ref{subsec:combining}, rotation-based ages are available for most stars by the time metallicity becomes a dominant source of CMD age uncertainty. Rotation-based ages are less sensitive to metallicity but not immune: at fixed mass, metal-rich stars have deeper convective envelopes and spin down faster \citep{2020ApJ...889..108A}, and metallicity measurably shifts rotation-based ages for field stars \citep{2020ApJ...888...43C}. Fortunately, the biases in each of these have opposite signs, allowing for partial cancellation.

\section{Binary Contamination}\label{sec:binaries}

Multi-star systems can bias both of our age estimates. An unresolved companion makes a star appear overluminous and therefore younger in the CMD, while tidal spin-up can shorten its rotation period and make the star appear rotationally young. In TARS, the fraction of stars that are overluminous in the CMD increases toward shorter periods, reaching nearly 50\% at $P_{\rm rot}<2$~days. This indicates that many rapid rotators are tidally spun-up multiples. Because older stars are preferentially unbound, assigning these systems young ages would bias the inferred bound fraction low. We therefore apply the multi-star filters described below and test their effectiveness.

\textit{Astrometric binaries.} We flag stars whose Gaia DR3 RUWE exceeds the position-dependent threshold of \citet{2024A&A...688A...1C}, as implemented in \texttt{gaiaunlimited}\footnote{\url{https://gaiaunlimited.readthedocs.io/en/latest/}}. This threshold accounts for the dependence of the RUWE distribution on magnitude, color, and crowding.

\textit{Gaia non-single stars.} We flag stars with Gaia DR3 \texttt{non\_single\_star}$>0$, which identifies astrometric, spectroscopic, and eclipsing binaries.

\textit{Photometric binaries.} Within individual clusters, photometric binaries can be easily identified by their elevated positions relative to the cluster sequence. For our predominantly field-star sample, however, there is no single coeval sequence against which to make this comparison so photometric binaries and pre-main sequence stars can occupy overlapping positions in a CMD.

We therefore train a random-forest classifier to recognize photometric binaries from properties other than their position relative to a coeval sequence. The full implementation, training features, and results are available in Appendix~\ref{app:classifier}. We find that the classifier correctly identifies 79\% of single stars and 68\% of binaries. We flag stars with a binary-classification score greater than 0.5 as possible binaries and remove them from the sample.

\begin{figure}
 \centering
 \includegraphics[width=\linewidth]{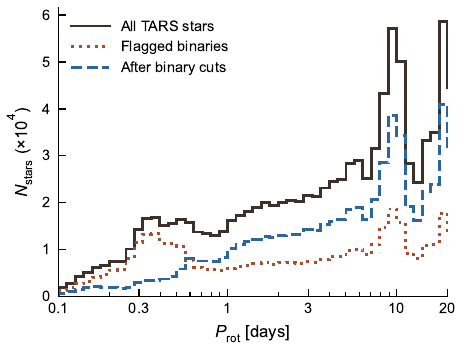}
 \caption{
 Histograms of the period distribution of the TARS sample, the stars in the TARS sample flagged as binaries, and the stars in the TARS sample that survive the binary filters. Many of the fast rotators with $P_{\rm rot} < 1$~day are flagged as binaries and removed from our final sample.
 }
 \label{fig:period_binary}
\end{figure}

Figure~\ref{fig:period_binary} compares the period distributions of the full TARS sample, flagged binaries, and stars retained after the binary cuts. The excess of short-period rotators is prominent in the flagged-binary distribution and disappears from the retained sample, indicating that our filters remove the likely binary-induced overdensity.

\begin{figure*}
 \centering
 \includegraphics[width=1\linewidth]{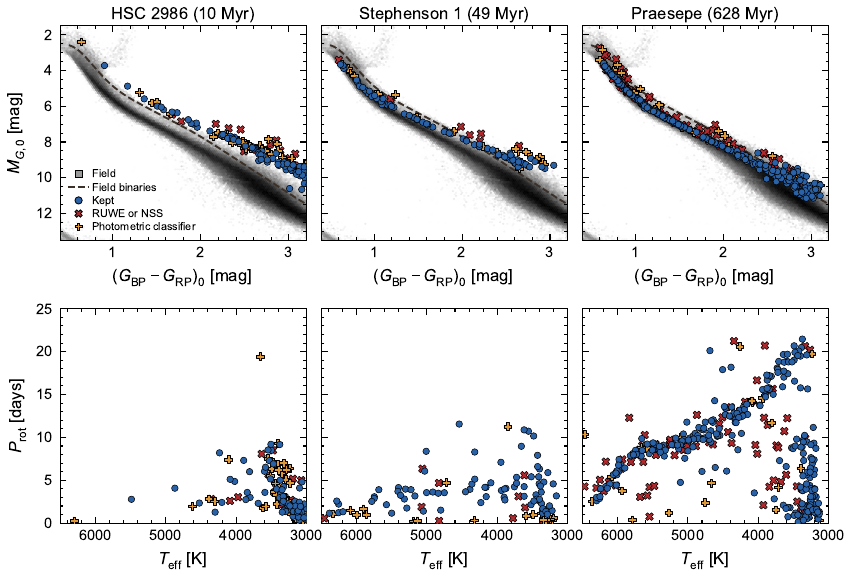}
 \caption{
 \textbf{Our binary filters enable effective cleaning of cluster sequences and are able to identify and remove photometric binaries among field stars.}
 \textit{Top:} Color-magnitude diagrams of HSC 2986 (10~Myr), Stephenson~1 (49~Myr) and Praesepe (628~Myr) with our binary filters applied. Blue circles are stars that pass all binary checks, red crosses are stars flagged by RUWE or the Gaia non-single star flag, and orange crosses are stars flagged as binaries by the photometric binary classifier. The gray background is the field and the dashed line is the equal-mass field-binary sequence. The photometric binary classifier is able to separate out single pre-main sequence stars from overlapping field photometric binaries in the same part of parameter space. In Praesepe, the binary filters remove stars elevated above the Praesepe sequence that would otherwise receive artificially low CMD ages. The listed association ages are derived in Section~\ref{subsec:matrix}.
 \textit{Bottom:} Same as above but in the period-temperature plane. The binary filters isolate the slow sequence where gyrochronology applies and remove most tidally spun-up stars in these clusters.
 }
 \label{fig:cluster_binary}
\end{figure*}

Figure~\ref{fig:cluster_binary} illustrates the filters in HSC~2986, Stephenson~1, and Praesepe. The HSC~2986 and Stephenson~1 CMDs show that the photometric classifier is able to distinguish young pre-main-sequence members from photometric binaries. Retained stars redder than $(G_{\rm BP}-G_{\rm RP})_0\sim2$ lie above the equal-mass field-binary sequence, demonstrating that the classifier does not reject stars solely because they are elevated in the CMD. It therefore preserves the single pre-main-sequence stars needed for our age analysis. In Praesepe, the filters remove many overluminous members that would otherwise receive artificially young CMD ages. The corresponding $P_{\rm rot}$--$T_{\rm eff}$ panels show that the cuts remove many fast rotators (likely spun-up binaries) while largely preserving the stars our age methods can date in all three clusters.

As an independent check on our binary cuts we used the eclipsing binaries of \citet{2017AJ....154..250L}, who classified 2,278 Kepler eclipsing binaries \citep{2016AJ....151...68K}. We took the 789 systems they classify as ellipsoidal variables or as starspot modulation mistaken for ellipsoidal variation (their classes \texttt{ev} and \texttt{ce}), which are the closest and most tidally distorted binaries in the catalog, with orbital periods mostly below a day. Of these, 34 have a TARS period. Our binary cuts remove all 34. The RUWE threshold catches six and the non-single-star flag two, and the photometric classifier catches the remaining 26 with binary scores of 0.73--0.88, well above the 0.5 threshold.

\section{Defining a Dateable Sample}\label{sec:sample_definition}

We use the adoption probability corrections, age estimates, and binary filters of the preceding sections to define the sample of stars that have ages usable for this work (hereafter the dateable sample). Starting from the full TARS catalog, we apply the cuts below. The number in parentheses gives the number flagged by each cut when applied independently to the full sample of 1,046,317 stars (stars may be flagged by more than one cut):

\begin{enumerate}
 \item \textit{Adoption probability.} We exclude stars with $C<0.05$ (11,665 stars).

 \item \textit{CMD position.} We exclude stars more than two magnitudes brighter than our youngest empirical sequence, UBC~17a, to remove evolved stars. We also exclude stars more than 0.5~mag below the Gaia Catalogue of Nearby Stars (GCNS) main-sequence ridge line, mostly subdwarfs and white dwarfs (15,854 stars).

 \item \textit{Temperature.} \texttt{gyro-interp} is calibrated only up to 6200~K so we exclude stars with $\teff>6200$~K (77,938 stars).

 \item \textit{CMD-age calibration.} We exclude stars redder than $\bprp=3$, as our empirical reference sequences do not consistently cover this regime (28,336 stars).

 \item \textit{Astrometric binaries.} We exclude stars flagged by the RUWE filter (203,022 stars).

 \item \textit{Gaia non-single stars.} We exclude stars flagged by the \texttt{non\_single\_star} filter (48,754 stars).

 \item \textit{Photometric binaries.} We exclude stars with photometric binary-classification scores greater than 0.5 (404,043 stars, including most of the stars flagged by the previous two cuts).
\end{enumerate}

These selections leave a dateable sample of 541,336 stars, whose CMD and $P_{\rm rot}$--$T_{\rm eff}$ distributions are shown in the left-hand panels of Figure~\ref{fig:cmd_ages}. Every star in the dateable sample has a CMD posterior (Section~\ref{subsec:cmd}); 375,175 of them also have a rotation period in the range where gyrochronology applies (Section~\ref{subsec:gyro}). This is the sample we use throughout the remainder of the analysis to infer the clustered fraction. Stellar ages for every star in the dateable sample are given in Appendix~\ref{app:cluster_ages}. Matching on Gaia DR3 source ID, 17,723 stars in the dateable sample are members of an \citetalias{Hunt2023} cluster. Applying the bound definition of a cluster (Section~\ref{sec:bound}, definition 1) identifies 7,715 bound stars among the 541,336 stars in our dateable sample, giving an overall bound fraction of 1.4\%.

\section{Inferring the Clustered Fraction}\label{sec:inference}

Every star in the dateable sample now has an age posterior, an adoption probability weight, and a clustered or non-clustered label. In this section we describe how we correct for residual errors in the ages using a response matrix built from stars of known age (Section~\ref{subsec:matrix}), how we construct adoption probability-weighted age histograms of the clustered and non-clustered populations (Section~\ref{subsec:matrix}), and how we unfold these histograms through the matrix to recover their true age distributions and their ratio (Section~\ref{sec:ibu}).

\subsection{The Response Matrix}\label{subsec:matrix}

Our dateable sample remains subject to residual age biases from incomplete binary removal, incorrect rotation periods, and other uncorrected systematics. In particular, the short TESS observing baseline can yield half-period harmonics of the true rotation period. The TARS harmonic correction can be wrong in either direction, leading to some stars having half or double their true period. An example appears in the Praesepe rotation--temperature sequence in Figure~\ref{fig:cluster_binary}: several stars between 4000 and 5000~K have periods approximately half those of the slow-rotator sequence and these stars therefore receive artificially young rotation-based ages. The TARS catalog reduces but does not eliminate contamination, and adoption probability weighting does not correct a star being measured at an incorrect age. This redistribution can distort the age distributions of the clustered and non-clustered populations and therefore bias their inferred ratio.

We account for these effects with an empirical age-response matrix. Rather than treating an inferred age as the true age, the matrix describes how stars of a given true age are distributed among observed ages after passing through our selection and age-estimation procedures. We define a star's observed age, $t_{\rm obs}$, as the median of its posterior age estimate and denote its true age by $t_{\rm true}$. Once ages are grouped into matrix bins, the matrix elements are
\begin{equation}
 R_{ij}
 =
 P\!\left(
 t_{\rm obs}\in{\rm bin}\ i
 \,\middle|\,
 t_{\rm true}\in{\rm bin}\ j
 \right),
\end{equation}
where $R_{ij}$ is the probability that a star whose true age lies in bin $j$ is observed in bin $i$. A perfectly accurate age estimator would produce a diagonal response matrix. Age uncertainties broaden the response around the diagonal, while systematic errors produce offsets or asymmetric tails. For example, residual half-period harmonics transfer stars from an older true-age bin into younger observed-age bins. By constructing the response from populations with known ages, we can characterize the combined effect of these errors without identifying their cause for every individual star. We use logarithmically spaced binning for our ages; the first bin, 0--5~Myr, is the range over which the CMD posteriors are flat. The bin edges are listed in Table~\ref{tab:results}.

{\bf Building the matrix:} We use cluster members to populate the matrix at true ages below 1400~Myr and supplement them with Kepler-field stars at older ages. Clusters are ideal because they have known ages independent of our single-star estimates, and individual stars' ages pass through the same selection and age-estimation procedures as the rest of our sample.

{\bf Benchmark clusters:} To place ages on a consistent scale, we re-derive the cluster ages from our own stellar age posteriors with the hierarchical model of Equation~\ref{eq:stacker}. For this we use the \citetalias{Hunt2023} clusters with at least 50 members in TARS. For clusters with \citetalias{Hunt2023} ages below 80~Myr, we manually exclude clear photometric binaries and stars that have reached the main sequence, then infer updated cluster ages from their CMD posteriors. For older clusters, we use rotation posteriors after excluding clear photometric binaries and half-period harmonics. This yields updated age estimates for 100 CMD-dated groups and 60 rotation-dated clusters spanning approximately 2--1400~Myr. We refer to these 160 clusters as the benchmark clusters and list their ages in Table~\ref{tab:clusters} (Appendix~\ref{app:cluster_ages}). Beyond choosing the dating method for each cluster, we do not use the \citetalias{Hunt2023} ages; the only \citetalias{Hunt2023} age we adopt is that of UBC~17a for our youngest reference sequence in our CMD age calculations. Applying the dateable-sample cuts from Section~\ref{sec:sample_definition} to the benchmark-cluster members leaves 11,875 calibrators. Each of these stars is placed in the matrix at its cluster's derived age, which we take as its true age.

{\bf Kepler-field calibrators:} Past 700~Myr the clusters contain fewer than 100 stars. Older stars are needed to quantify the occurrence of old field-stars incorrectly assigned as young stars. We therefore supplement the clusters with stars in the Kepler field from \citet{Bouma2024b}. These calibrators provide reliable reference ages while retaining the residual binaries, harmonics, and other problematic measurements that can scatter older field stars into young observed-age bins. We crossmatch the catalog with TARS and apply our dateable-sample cuts, resulting in 2,385 matches. We then use the \citet{Bouma2024b} catalog quality flags to assign reference ages.

We adopt the published ages of 1,759 stars with none of \citet{Bouma2024b}'s quality bits 0--11 raised. These comprise the recommended gyrochronology flags, bits 0--10, and the close-binary and contamination flag from \citet{Santos_2021}, bit 11. Another 98 otherwise acceptable stars have only a 4~Gyr lower age limit because they rotate more slowly than the oldest gyrochrone. Their median Kepler period is 33~days, which is beyond TESS's recovery range. None of their TARS periods agrees with the Kepler value, and 56\% receive observed ages below 708~Myr. Retaining these stars therefore helps characterize leakage from old stars.

The remaining 529 stars have at least one of bits 0--11 raised, making their published ages unreliable. They include 145 stars outside the \citet{Bouma2024b} 3800--6200~K temperature range but within our temperature range due to different temperature calibrations, 105 stars far from the main sequence, and 227 flagged as likely close binaries or contaminated sources \citep{Santos_2021}. The latter have published ages with a median of only 130~Myr. We retain these stars but draw their reference ages independently with a fixed kernel density estimate of the Kepler-field age distribution, constructed from the 19,181 \citet{Bouma2024b} stars with all quality bits clear. This assumes that flagged stars share the Kepler field age distribution; their observed ages still come from their own TARS posteriors. Excluding them would remove an important source of old-to-young leakage and underestimate field contamination among young stars.

\begin{figure}
 \centering
 \includegraphics[width=1\linewidth]{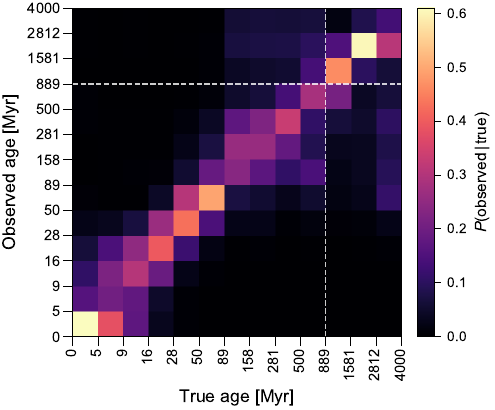}
 \caption{
 \textbf{The response matrix}.
 The color shows the probability that a star whose true age lies in bin $j$ is observed in bin $i$. Each column of the image is therefore one column of $R_{ij}$ and sums to one. White dashed lines mark the 900~Myr point where our sample begins to have fewer calibrator stars.}
 \label{fig:matrix}
\end{figure}

{\bf Matrix realizations:} We construct 100 matrix realizations. In each, we redraw each benchmark cluster's age within its uncertainties, draw an observed age from each calibrator's posterior, and assign its true age as described above. Each calibrator is weighted by its adoption probability weight $w = 1/C$ (Equation~\ref{eq:completeness_count}), so the matrix describes how the ages of the adoption probability-corrected population scatter. Column $j$ of $R_{ij}$, which corresponds to true-age bin $j$, is the adoption probability-weighted mean of the posterior bin masses of the calibrators with true ages in that bin (the benchmark-cluster members below 700~Myr and the Kepler stars above it). For the 529 Kepler stars with unreliable ages, we redraw their age from the Kepler-field age KDE in each realization. We normalize the observed-age distribution at each true age so each column sums to one and average the realizations to obtain the response matrix shown in Figure~\ref{fig:matrix}. For example, stars with true ages near 50~Myr can receive observed ages of approximately 20--100~Myr. The response broadens above approximately 100~Myr as stalled spin-down spreads the rotation posteriors over a wider age range. Leakage from old true ages into young observed bins, produced by residual binaries, harmonics, and posterior tails, is 0.1--10\% per bin; leakage in the opposite direction is comparable.

\subsection{Iterative Bayesian Unfolding}\label{sec:ibu}

The response matrix provides a forward model connecting an underlying age distribution to the observed one:
\begin{equation}
 N_{{\rm obs},i} = \sum_j R_{ij}\,N_{{\rm true},j}.
 \label{eq:forward}
\end{equation}
The observed histograms are built in each realization by drawing one age from every dateable-sample star's posterior and summing the adoption probability weights $w=1/C$ of the clustered and non-clustered stars in each bin, so that they count the same adoption probability-corrected population the matrix describes. Under the bound cluster definition (definition 1), the 7,715 bound stars correspond to 8,584 after correction (mean weight 1.11) and the 533,621 unbound stars to 776,110 (mean weight 1.45); the weights matter because unbound stars at a given observed age have on average lower adoption probabilities than cluster members. Clustered stars that are members of a benchmark cluster have known ages and are placed directly in their true bin at the cluster's age in that realization rather than unfolded.

We want the reverse of Equation~\ref{eq:forward}: given the smeared, observed age distribution, recover the true one. This cannot be read off the matrix alone, because the probability depends on the (unknown) parent age distribution. Instead, we use iterative Bayesian unfolding \citep[IBU;][]{1995NIMPA.362..487D, 2010arXiv1010.0632D}, which builds up the true distribution step by step. We start from a flat guess of the true age distribution, with the same number of stars in every true-age bin. Each iteration smooths the current guess across neighboring bins, then pushes the guess through the response matrix to predict the observed histogram. That comparison combined with Bayes' theorem reassigns the counts in each observed bin among the true bins in proportion to how likely each true bin is to have produced them. The reassigned counts then become the guess for the next iteration. Repeated, this converges to a distribution that reproduces the observations.

We unfold the clustered and non-clustered age histograms separately, each with its own smoothing width. Because the unfold acts on adoption probability-weighted counts, the true-age histograms it returns are adoption probability-corrected counts. 
The clustered fraction in true-age bin $i$ is then
\begin{equation}
f_{{\rm clustered},i} = \frac{N^{\rm c}_{{\rm true},i}}{N^{\rm c}_{{\rm true},i} + N^{\rm n}_{{\rm true},i}},
\end{equation}
where $N_{\rm true}^{\rm c}$ and $N_{\rm true}^{\rm n}$ are the numbers of clustered and non-clustered stars in each bin, respectively.

The unfold additionally needs to know how strongly to smooth, set separately for the clustered and non-clustered stars. This plays the role of a regularization parameter. Too little smoothing lets noise through; too much erases real features. We choose the two widths by testing the method on simulated data where we know the right answer. We build mock samples whose true age distributions span a wide range of plausible shapes, including smooth declines (our expected shape of the clustered fraction), sharp steps (as might be seen in the first few tens of megayears), and narrow bumps in the clustered fraction (which could be caused by large clusters at older ages). We pass each mock through the response matrix, add realistic counting noise, and unfold it exactly as we unfold the real data. To include our uncertainty in the matrix itself, each mock is generated with one realization of the matrix and unfolded with another. We adopt the widths that recover the true clustered fraction most accurately across the mocks, selecting them on one set of mocks and reporting the error on a separate set that played no part in the choice. We also tried applying the smoothing to the counts or to the number of stars per Myr instead of per dex; smoothing per dex recovers the clustered fraction best.

\subsection{Uncertainties}

We repeat the unfold in each of the 100 realizations, which redraw every star's age from its posterior and perturb the 160 benchmark cluster ages within their uncertainties, and we add Poisson counting noise to cover the finite samples. This gives a Monte Carlo estimate of our uncertainties, but it does not capture model misfit. The unfolded histograms, when pushed back through the matrix, do not always reproduce the observed histograms perfectly. We measure this misfit as the median residual of each population's observed histogram against its forward model in each age bin and add it in quadrature to the Monte Carlo range.

\section{Results}\label{sec:results}

\begin{figure*}
 \centering
 \includegraphics[width=1\linewidth]{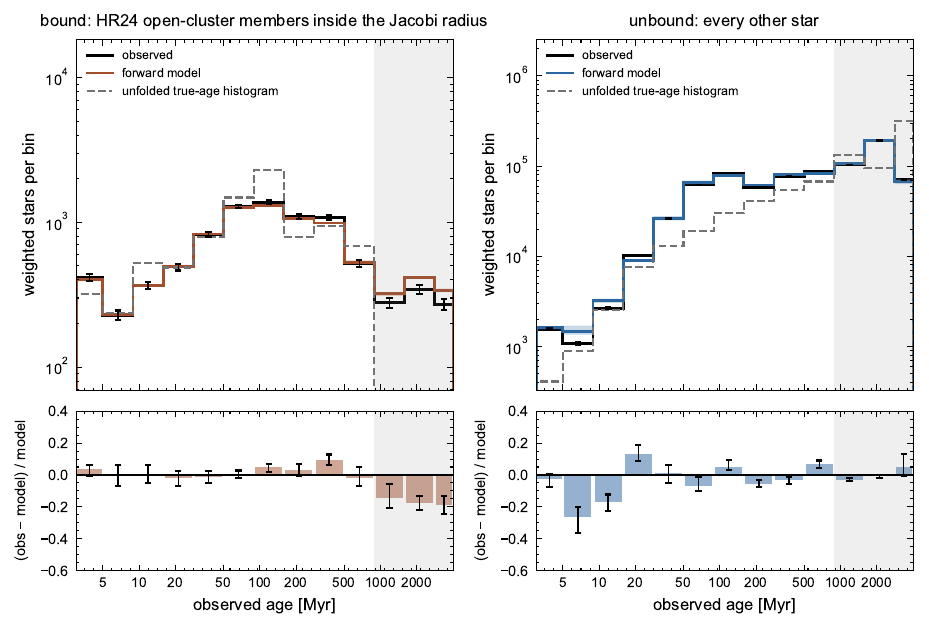}
 \caption{
 \textbf{Our matrix-based correction method allows us to develop a forward model that closely maps the observed age population to the true ages.}
 \textit{Top}: the observed adoption probability-weighted histogram of posterior draws (black, with weighted-Poisson errors), the unfolded true-age histogram (dashed), and the unfolded histogram pushed back through the matrix (colored, with its 16th--84th percentile range over realizations) for the bound (left) and unbound (right) populations. The black error bars indicate Poisson uncertainty.
 \textit{Bottom}: Relative residuals. The region above 900 Myr (shaded) is poorly constrained. The black error bars indicate the 16th--84th percentile range of our monte carlo realizations.}
 \label{fig:forward}
\end{figure*}

\begin{deluxetable}{lccc}
\tablecaption{Bound fraction by true age bin (\citetalias{Hunt2024} open-cluster members inside the Jacobi radius).
\label{tab:results}}
\tablehead{\colhead{Age bin (Myr)} & \colhead{$f_{\rm bound}$} & \colhead{Range} & \colhead{$N_{\rm bound}$}}
\startdata
0--5 & 0.43 & 0.36--0.54 & 320 \\
5--9 & 0.21 & 0.14--0.29 & 240 \\
9--16 & 0.17 & 0.14--0.21 & 530 \\
16--28 & 0.060 & 0.051--0.071 & 490 \\
28--50 & 0.058 & 0.050--0.066 & 800 \\
50--89 & 0.072 & 0.059--0.083 & 1500 \\
89--158 & 0.070 & 0.060--0.088 & 2300 \\
158--281 & 0.019 & 0.016--0.025 & 790 \\
281--500 & 0.018 & 0.014--0.022 & 940 \\
500--889 & 0.010 & 0.0084--0.0134 & 690 \\
\enddata
\tablecomments{$f_{\rm bound}$ is the median over realizations; the range is the 16th--84th percentile range combined in quadrature with the forward-model misfit, truncated at 1; $N_{\rm bound}$ is the adoption probability-weighted number of bound stars in the bin, rounded. The first row is poorly constrained. Bins above 889~Myr are omitted (see text).}
\end{deluxetable}

Figure~\ref{fig:forward} shows the forward models for the bound fraction result (definition 1). The bound histogram is reproduced to within 5\% in every bin between 5 and 900~Myr, with a median residual of 1.6\%. The unbound histogram is reproduced to within 7\% in every bin older than 28~Myr and to within 10\% at 16--28~Myr. In the two youngest bins the forward model over-predicts the observed unbound counts, by 14\% at 9--16~Myr and by 23\% at 5--9~Myr, where the unbound histogram holds the fewest stars. These residuals are added in quadrature to the uncertainty on the bound fraction in each bin, so the larger misfit at the youngest ages is carried in the error band. This indicates that the unfolded distributions reproduce the structure seen in the data.

\begin{figure*}
 \centering
 \includegraphics[width=0.85\linewidth]{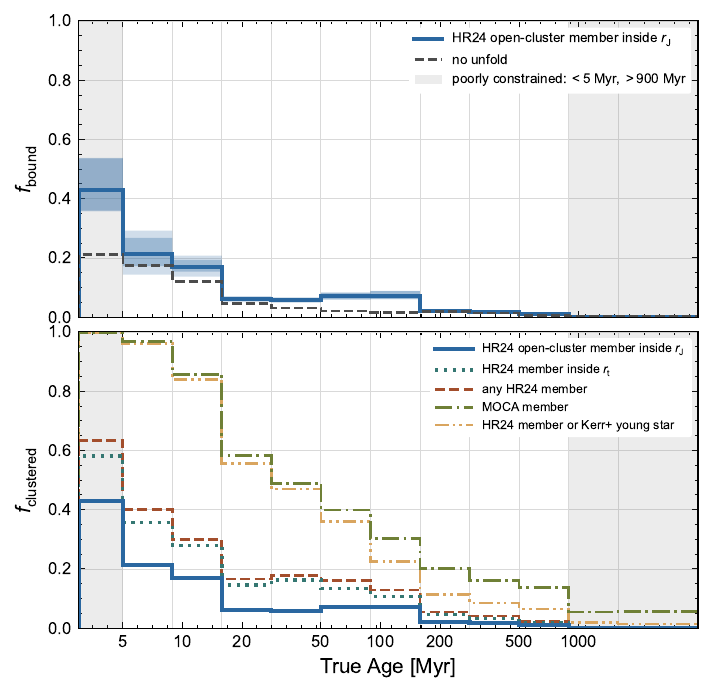}
 \caption{
 \textbf{The fraction of clustered stars as a function of age within 500~pc.}
 \textit{Top:} Bound stars, assuming bound stars are members of \citetalias{Hunt2024} open clusters inside their Jacobi radius (solid line). The dark band is the 16th--84th percentile range over 100 realizations of the matrix and the posterior draws; the light band adds the forward-model misfit in quadrature. The dashed line is the median age result without the matrix unfold. The first bin (0--5 Myr) and ages above 900 Myr (both shaded) are poorly constrained.
 \textit{Bottom:} Different definitions of ``clustered''. The five curves correspond to the five definitions in Section~\ref{sec:bound}; the solid line is the same as in the top panel. We note that the MOCAdb \citep{2026ApJS..287....8G} line is made from every star listed as being part of an association in MOCAdb, so is best thought of as how well clustering algorithms have done at identifying young stars as a function of age at the time of this writing.
}
\label{fig:labels}
\end{figure*}

The top panel of Figure~\ref{fig:labels} shows the results of applying the above framework with the \citetalias{Hunt2024} Jacobi-radius bound cluster definition to derive the fraction of bound stars as a function of age for stars within 500~pc. We flag the two age ends because of challenges with the sample. The youngest reference sequence in our CMD ages is UBC~17a at $\sim5$~Myr, so ages below this are unreliable. Heavy extinction in star forming regions also makes age determination in young stars less precise. Above 900~Myr, the bound sample contains only ${\sim}30$ stars, all from NGC 752, so the bound fraction there reflects the presence of those clusters within 500~pc rather than a dissolution trend. We thus mark these age ranges in gray.

The bound fraction decreases rapidly. By 10~Myr, only 20\% of stars are gravitationally bound to their parent cluster. By 20~Myr, less than 10\% are. Between 50 and 200 Myr the bound fraction follows the age range of nearby open clusters. The 50--100 Myr excess comes from 26 clusters, led by $\alpha$ Per, NGC 6405, IC 2602, and Trumpler 10. NGC 2516 and the Pleiades together contribute 60\% of the bound stars at 89--158 Myr. The structure therefore reflects the age distribution of a small number of massive clusters near the Sun, rather than a smooth trend in cluster dissolution (i.e., a bump from Galactic variance).

\subsection{Alternative membership definitions}\label{subsec:alt_defs}

For each membership definition in Section~\ref{sec:bound} we follow the same procedure as above to derive the clustered fraction curve, using the same response matrix, adoption probability weights, and smoothing as for the bound definition. The results are shown in the bottom panel of Figure~\ref{fig:labels}. The tidal-radius and any-member curves track each other closely with the tidal-radius curve lying 7--25\% below the any-member curve at all ages, and both are about twice the Jacobi-radius curve (1.4--2.8 and 1.5--3.1 times, respectively). The excess is largest, about three times, at 16--50 and 158--281 Myr, where the Jacobi-radius curve dips. The two association-catalog definitions (MOCAdb and Kerr + \citetalias{Hunt2023}) are 2--10 times higher than the Jacobi-radius curve below 158 Myr (median ratios of 5.0 for MOCAdb and 4.9 for the \citetalias{Hunt2023} and Kerr et al.\ combination). The MOCAdb and Kerr + \citetalias{Hunt2023} curves agree within 6\% below 50 Myr and diverge at older ages, where MOCAdb is 1.1--2.1 times higher, as expected because the Kerr et al.\ catalog targets stars younger than about 50 Myr. The ordering is the expected one, from the strictest definition of clustered to the most inclusive, and every curve falls by a factor of 7--22 between 5--9 and 500--889 Myr. The decline of the clustered fraction with age therefore does not depend on which catalog is used.

The clustered fractions inferred above are therefore a convolution of selections applied by clustering methods, the local structure within 500~pc, and the physical processes that drive cluster dispersal. The \citetalias{Hunt2024} Jacobi-radius cluster definition is most indicative of cluster dispersal since it is tied to a physical definition of what a cluster is. The MOCAdb result is a reflection of how well our clustering algorithms have done at grouping young stars into associations.

\subsection{The dispersal of unbound stars}

\begin{figure*}
 \centering
 \includegraphics[width=1\linewidth]{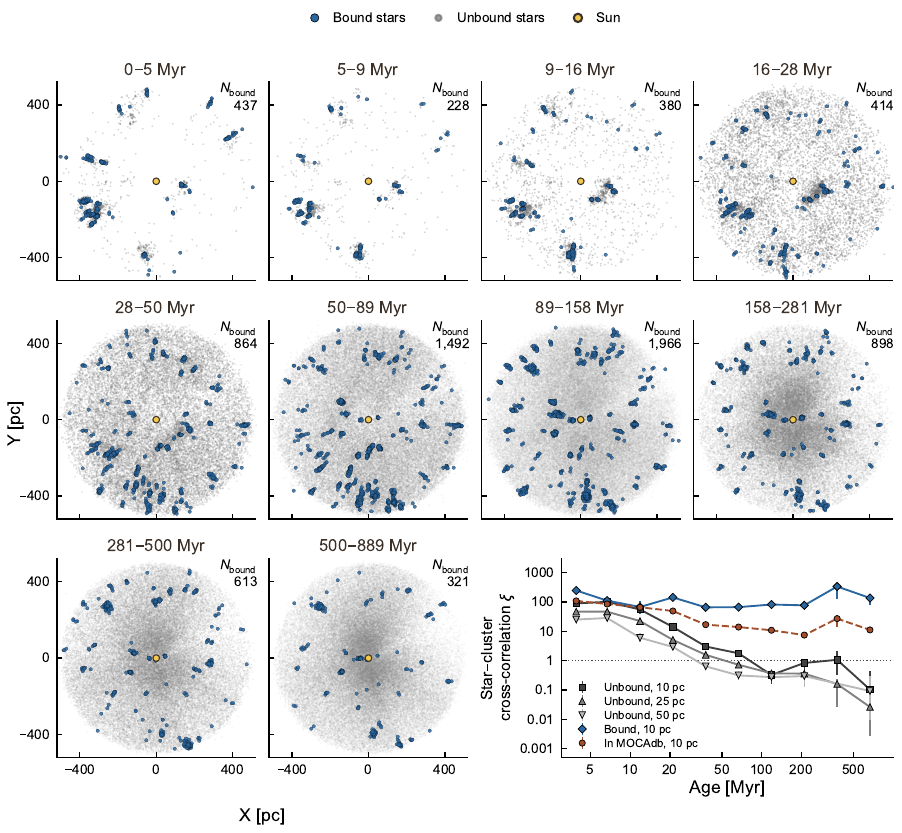}
 \caption{
 \textbf{Where are the unbound stars?}
 Here we plot the bound and unbound stars as a function of each star's MAP age in the same bins as Figure~\ref{fig:labels} using our \citetalias{Hunt2024} Jacobi-radius definition. Each panel lists the number of bound stars and the yellow circle marks the Sun. The Galactic center is in the $+\hat{x}$ direction and Galactic rotation is in the $+\hat{y}$ direction. In the lower right panel we show the two-point cross-correlation $\xi$ between stars and the centers of the bound clusters in the same age bin. $\xi$ is the fractional excess of stars near a cluster relative to randomly selected stars of all ages; the dotted line marks $\xi = 1$, twice the random density. Error bars are 16th--84th percentile ranges from a bootstrap over clusters. Bound stars stay concentrated around the cluster centers at all ages, while unbound stars begin concentrated and lose their association with the clusters by $\sim100$~Myr.
 }
 \label{fig:xy}
\end{figure*}

\begin{figure*}
 \centering
     \includegraphics[width=1\linewidth]{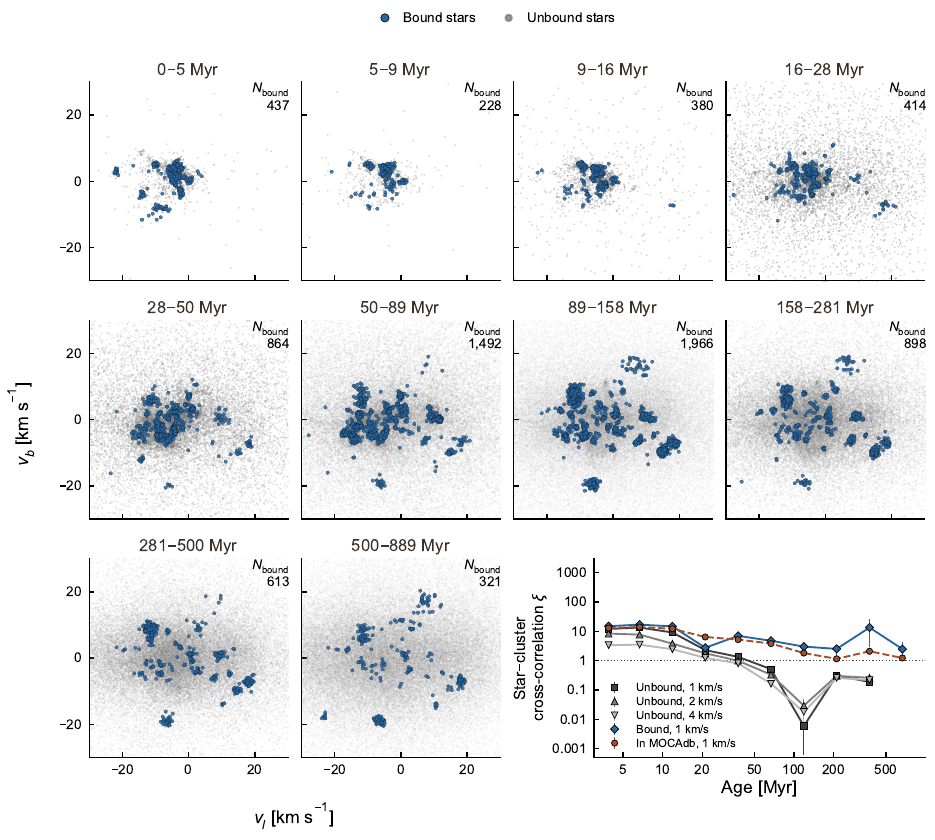}
 \caption{
 \textbf{Where are the unbound stars?}
 Same as Figure~\ref{fig:xy} except in tangential velocity space. Unbound stars share the velocities of bound clusters at young ages before becoming kinematically similar to randomly selected stars at older ages. The 500--889~Myr bin has a negative $\xi$ so cannot appear on the logarithmic axes.
 }
 \label{fig:vt}
\end{figure*}

Figures~\ref{fig:xy} and \ref{fig:vt} show the spatial and tangential-velocity distributions of bound and unbound stars in successive age bins using the \citetalias{Hunt2024} Jacobi-radius bound definition (definition 1 in Section~\ref{sec:bound}). The lower-right panels quantify dispersal by showing how closely stars of each age follow bound clusters of the same age by using the two-point correlation function ($\xi$) between stars and bound cluster centers. For the bound clusters, we take the median positions and velocities of each bound \citetalias{Hunt2024} cluster and place the cluster in the bin corresponding to the median maximum a posteriori (MAP) age of its members. $\xi$ is then the fractional excess of stars at a given age and separation from a cluster of the same age when compared to a randomly selected sample. $\xi = 0$ means no excess and $\xi = 1$ means twice the comparison density. We show $\xi$ at separations of 10~pc and 1~km~s$^{-1}$ for stars in bound clusters (definition~1), stars not in a bound cluster, and stars in MOCAdb (definition~5). 

Bound stars remain clustered in both position and velocity throughout the age range. In contrast, unbound stars lose spatial and velocity coherence, reaching densities only fractionally higher than those of randomly selected field stars by $\sim100$~Myr. This is visually apparent in the successively older age bins in both position and velocity space, where bound stars at young ages form large, concentrated groups and at older ages are small, dispersed fragments. The MOCAdb line traces an intermediate path in both position and velocity dispersal plots, with its stars staying more spatiokinematically coherent with bound clusters for longer than unbound stars. 

Age uncertainties mix stars between the bins in Figures~\ref{fig:xy} and \ref{fig:vt}. Older field contaminants have broad spatial and velocity distributions and could therefore mimic dispersal. We tested this possibility by constructing mock bins that combine stars drawn from the youngest bin with field contaminants in the proportions predicted by the response matrix, and measuring $\xi$ against the cluster centers of the youngest bin. These mocks represent a young population that remains compact, with any apparent dispersal caused by contamination. At 16--28~Myr, the mocks have $\xi = 41$ at 10~pc and $5.3$ at 1~km~s$^{-1}$, compared with the observed $14$ and $2.3$. At 28--50~Myr, the mocks have $32$ and $4.3$, compared with the observed $3.0$ and $1.4$, and at 50--89~Myr, $32$ and $4.2$, compared with $1.8$ and $0.5$. These tests show how low $\xi$ could fall if contamination was the only driving force for the decline. Our observed $\xi$ values are smaller at each age, indicating that contamination alone cannot account for the loss of clustering with age that we see here.

\subsection{Unresolved binarity}

The response matrix accounts for binaries that survive our cuts, provided that their contamination rate in the field matches that in the sample used to construct the matrix. We therefore test how much additional binary contamination the field could contain before the inferred bound fraction shifts by more than its uncertainty.

The Kepler field provides an empirical estimate of the residual contamination. Of the 2,386 Kepler stars with ages from \citet{Bouma2024b} that survive our cuts, 40 (1.7\%) have median ages below 50~Myr and 10 (0.4\%) below 28~Myr. Before the cuts, these counts were 339 and 201, respectively. The cuts therefore remove approximately 90\% of the stars that would otherwise appear this young. The surviving contaminants are represented in the response matrix, which accounts for their contribution to the inferred bound fraction. The remaining concern is whether binary contamination is higher in the wider field than in the Kepler sample.

To test this possibility, we used stars rejected by the binary cuts as an empirical contaminant population, retaining their inferred age posteriors. We added these stars back into the unbound sample and repeated the unfolding, increasing their number until the bound fraction in an age bin between 5 and 900~Myr shifted by its uncertainty.

For bins between 15 and 900~Myr, this threshold corresponds to additional binaries numbering 22--38\% of the original unbound population in each bin. The youngest bins, spanning 0--15~Myr, require additions of 75--150\%. In every bin, adding binaries lowers the inferred bound fraction by increasing the unbound count. For scale, the field would need 8 times as many contaminants as our results with the Kepler sample imply to bias the bound fraction at 5--9~Myr, 4 times as many at 9--16~Myr, twice as many at 16--28~Myr, and 1.4 times as many at 28--50~Myr. We consider missing this much contamination to be unlikely.

\section{Discussion}\label{sec:discussion}

\subsection{Comparison with observations}

Only approximately 20\% of nearby stars are in bound clusters at 10~Myr, falling below 10\% by 20~Myr. This agrees with widespread expansion in young associations \citep{Kuhn2019, 2024A&A...683A..10D, 2026arXiv260905179A} and is compatible with the local cluster formation fraction of $16^{+11}_{-8}\%$ inferred by \citet{2021A&A...645L...2A}, although that estimate refers to formation rather than survival. Our measurements cannot distinguish early unbinding from formation in structures that were never bound.

In contrast, \citet{2025A&A...701L...2Q} inferred that 50--95\% of stars form in compact clusters by comparing the mass in \citetalias{Hunt2024} clusters younger than 10~Myr with the local star formation rate. We measure 43\% and 21\% in the same age range, with substantial uncertainty in the first bin. Two methodological differences can explain this discrepancy. Their calculation compares cluster masses from the last 10~Myr with a star formation rate averaged over approximately 400~Myr, whereas ours compares bound and unbound stars of the same age. Their result also depends on cluster ages: our ages are older by a median factor of 1.4, placing 38\% of their cluster mass at ages $\geq10$~Myr. Repeating their calculation within 500~pc using our ages yields 24--46\%, consistent with our measurements.

At older ages, our fractions agree with both local and extragalactic estimates. The approximately 7\% stellar fraction at the Pleiades age inferred by \citet{2010MNRAS.405..857G} from \citet{2003ARA&A..41...57L} is comparable to our approximately 7\% at 100~Myr. Across eight galaxies, \citet{2017ApJ...849..128C} measured median fractions of approximately 5\% at 10--100~Myr and 3\% at 100--400~Myr, close to our averages of 7\% and 3\%. Our younger interval also agrees with the 4--8\% measured in M31 \citep{2016ApJ...827...33J}. Thus, despite differences in the accessible cluster masses, these populations show similar average bound fractions.

\subsection{Comparison with theory and simulations}\label{subsec:sims}

The low bound fraction is compatible with both early dispersal and inefficient formation of bound clusters. Gas-expulsion models can reproduce young clustered fractions even if all stars initially form bound, but overpredict the clustered population at 10--300~Myr \citep{2022A&A...660A..61D}. Alternatively, hierarchical formation models predict approximately 7\% for Milky Way conditions \citep{2012MNRAS.426.3008K}, comparable to our 7\% at 10--100~Myr. Some of our early decline may reflect the departure of already unbound stars: at $1$~km~s$^{-1}$, crossing a 5--10~pc Jacobi radius takes 5--10~Myr.

The STARFORGE simulations \citep{Grudic2022}, followed for a further 200~Myr by \citet{2024MNRAS.527.6732F}, place an average of 20\% of the stellar mass in bound clusters near 10~Myr, consistent with our fractions of 0.21 at 5--10~Myr and 0.17 at 10--15~Myr. The mass-versus-number comparison is reasonable because bound and unbound stars in the simulations have similar mass distributions at gas removal \citep{2022MNRAS.515..167G}. This agreement is a population average: simulated bound fractions vary from zero to 40\% among clouds, and the simulated clusters are less massive than several clusters dominating our older bins.

Our subsequent decline is steeper than in these isolated simulations, suggesting an additional role for the Galactic environment. The simulations omit Galactic tides and molecular-cloud encounters, and many groups soon fill their expected solar-neighborhood Jacobi radii \citep{2024MNRAS.527.6732F}. Models including cloud encounters predict dissolution times of approximately 1.7--2~Gyr for a $10^4\,M_\odot$ cluster, compared with 6.9~Gyr in a smooth tidal field \citep{2003MNRAS.340..227B}. External disruption therefore offers a plausible explanation for the difference, and we discuss such processes in the next section.

\subsection{What drives the decline?}

Our bound fraction falls by a factor of $\sim4$ between $\sim10$ and $\sim30$\,Myr, and by another factor of $\sim7$ between $\sim100$ and $\sim600$\,Myr. Neither decline is explained by stellar-evolution mass loss and relaxation-driven escape in a smooth, static Galactic potential alone. Near the Sun, these processes allow a cluster with an initial mass of $10^4\,M_\odot$ to survive for $\sim7$\,Gyr \citep{2003MNRAS.340..227B}, with the same scaling implying $\sim1$\,Gyr for a few hundred $M_\odot$. The early decline also precedes mass segregation at tens of megayears \citep{1998MNRAS.295..691B}, arguing against two-body relaxation as its main driver.

In the youngest panels of Figures~\ref{fig:xy} and \ref{fig:vt}, stars outside bound groups remain concentrated around them, often within cataloged associations (Figure~\ref{fig:labels}). This configuration is consistent with stars dispersing at their birth velocity dispersion after feedback removes the natal gas. In Sco--Cen, feedback-driven expansion occurs at typical speeds of 1--2\,km\,s$^{-1}$, with characteristic expansion times of 10--15\,Myr \citep{2025arXiv250913607H}. At these speeds, stars cross a typical local cluster's 5--10\,pc Jacobi radius in $\sim3$--10\,Myr, matching the timescale of our steepest decline.

After the first few tens of megayears, encounters with giant molecular clouds gradually erode surviving clusters, preferentially disrupting low-mass, extended systems due to their lower binding energy. Near the Sun, cloud encounters alone would dissolve a $10^4\,M_\odot$ cluster in $\sim2$\,Gyr, a factor of 3.5 faster than the Galactic tide and stellar evolution together. For clusters of a few hundred solar masses, dissolution takes a few hundred megayears, consistent with the decline of our bound fraction to $\sim1\%$. The increasingly massive survivors further support preferential disruption of low-mass clusters. Two-body relaxation also becomes important: clusters of a few hundred to $\sim1000\,M_\odot$ with half-mass radii of 2--4\,pc have half-mass relaxation times of $\sim50$--150\,Myr \citep{1987degc.book.....S}. By $\sim100$\,Myr, surviving clusters have therefore had time to mass-segregate and move low-mass stars into their outskirts. These stars can then escape through the Lagrange points into tidal tails or be removed by cloud encounters, linking relaxation to tidal and cloud-driven mass loss.

Other processes, including Galactic bar resonances, spiral-arm passages, disk-crossing shocks, radial migration, and satellite perturbations, are expected to have smaller effects on clusters near the plane at these ages \citep{2026arXiv260531439K}. Together, these results favor expansion following natal gas removal within $\sim20$\,Myr, followed by cloud-driven erosion of surviving clusters over the next few hundred megayears.

\subsection{From clusters to the field}

Figures~\ref{fig:xy} and \ref{fig:vt} compare the spatial and tangential velocity distributions of bound and unbound stars over 0--900\,Myr, adopting the \citetalias{Hunt2024} Jacobi-radius definition of binding. In the youngest bins, compact bound groups lie within larger concentrations of unbound stars that also overlap them in velocity. At $\sim10$\,Myr, MOCAdb assigns $\sim95\%$ of stars to associations, compared with only $\sim20\%$ in bound clusters (Figure~\ref{fig:labels}). These results support a hierarchical picture in which bound clusters occupy the densest parts of larger, substructured associations, with clustered and non-clustered stars representing different outcomes within the same birth environment \citep{2023ASPC..534..129W}. The concentration of young stars in a handful of associations also agrees with \citet{2024Natur.631...49S}, who traced over half of the young clusters within 1\,kpc to three compact star-forming complexes.

With increasing age, unbound stars fill more of the surveyed volume and span a broader range of tangential velocities. Their cross-correlation statistic falls over $\sim100$~Myr until it is only fractionally higher than that of randomly selected stars. The bound population retains its clustered nature throughout the plotted age range. By $\sim50$--90\,Myr, the strong spatial concentrations in the youngest bins are much less evident against the diffuse unbound population. Galactic shear can contribute to this dispersal after stars escape. For the local Oort constant $A=15.3\pm0.4$\,km\,s$^{-1}$\,kpc$^{-1}$ \citep{2017MNRAS.468L..63B}, stars on circular orbits separated by 50\,pc in Galactocentric radius drift apart at $\sim1.5$\,km\,s$^{-1}$, accumulating $\sim100$\,pc of separation in roughly 65\,Myr.

Stars in associations are represented by the MOCAdb line in Figures~\ref{fig:xy} and \ref{fig:vt}. This line is intermediate to the bound and unbound lines in both figures, highlighting the continuum between bound stars, gravitationally unbound yet spatiokinematically coherent groups, unbound stars, and the field. Association membership also declines more slowly than the bound fraction, falling to roughly half by $\sim30$\,Myr and remaining near 40\% through $\sim70$\,Myr. Between $\sim10$ and $\sim30$\,Myr, the association fraction drops by only a factor of $\sim2$--3, compared with the factor of $\sim5$ decline in bound membership. Recognizable associations therefore persist long after most of their stars lie outside bound clusters. As these populations disperse, their outskirts can fall below the density threshold of the HDBSCAN algorithm used by \citetalias{Hunt2023} \citep{McInnes2017}. Searches targeting extended associations can recover additional members \citep[e.g.,][]{Kerr2023, Boyle2025b}, although stars outside the Jacobi radius remain unbound under our definition. The declining association fraction thus reflects both physical dispersal and the decreasing ability to recover associations with standard clustering techniques.

By $\sim100$\,Myr, 70--80\% of stars are absent from the group catalogs considered here, rising to 90--95\% by $\sim500$\,Myr. Surviving open clusters therefore preserve only a small and selective part of the nearby star-formation history. Recovering that history requires connecting the much larger field population to the dispersed groups in which its stars formed.

\subsection{Robustness}

Our bound fraction depends on the completeness of the \citetalias{Hunt2023} cluster census, but future discoveries should have little effect. The mass-dependent completeness relation of \citet{Hunt2024} gives limiting masses of $27\,M_\odot$ at 500~pc and $20\,M_\odot$ at 300~pc, below their least massive open clusters ($\sim40\,M_\odot$). All 144 open clusters in our volume lie within their estimated completeness radii, consistent with \citet{2026A&A...706A.341H} treating the census within 500~pc as complete. Missing bound stars would therefore lie mainly in systems below $40\,M_\odot$, either undetected or classified as moving groups. Clusters of $40$--$60\,M_\odot$ contain only 4\% of the local bound mass; extrapolating their numbers down to $27\,M_\odot$ increases the bound count by 3--4\% and the bound fraction by a smaller percentage. This is below our fractional uncertainty of 14--37\% in every bin younger than 150~Myr.

Low-mass systems also dissolve rapidly. \citet{2025A&A...693A.305A} infer dissolution times scaling as $M^{0.7}$, or approximately 60~Myr at $40\,M_\odot$ and 25~Myr at $12\,M_\odot$. They find no bound clusters below $\sim60\,M_\odot$ in the solar neighborhood apart from a few sparse, super-virial systems nearing dissolution. Missing clusters should therefore affect mainly the youngest bins, where our uncertainties are largest.

Other systematics affect both the inferred ages and clustered fractions. Extinction errors add uncertainty to CMD ages, especially in the 0--5~Myr bin, which lies below our youngest reference sequence. Residual binaries can also inflate the apparent young population. The response matrix corrects for this contamination using the benchmark clusters and Kepler field, but a higher rate in the wider field would lower the inferred clustered fraction. Our tests show that shifting a bin by its uncertainty requires additional binaries equivalent to 22--38\% of the non-clustered population at 15--900~Myr and 75--150\% at younger ages. The absolute age scale depends on the reference lithium-depletion-boundary ages and the \texttt{gyro-interp} calibration. A common age offset would shift the curve along the age axis, while metallicity can introduce further shifts for non-solar stars. The curve also depends on the clusters within our survey volume. A few massive clusters supply most of the bound stars at 50--160~Myr, so the structure at these ages may differ elsewhere.

\subsection{Implications}

Our results carry two distinct implications. First, bound clusters are a minority outcome of star formation at every age we can reliably measure. By 10~Myr about four in five stars are already outside a bound cluster, and by 20~Myr more than nine in ten are. The field is therefore built mostly from stars that left their birth groups, or were never bound to them, within the first 20~Myr. The slow dissolution of open clusters over the following several hundred megayears adds only a few percent of stars to the field. Most stars also spend little time in a bound cluster, so processes that require close interactions between many stars can act on only a small share of stars after the first 20~Myr.

Second, most stars older than a few tens of megayears are not members of any cataloged group. Even under our most inclusive definition, only about half of stars at $\sim30$\,Myr belong to a cataloged association, and the fraction falls at older ages (Figure~\ref{fig:labels}). Bound clusters hold less than a tenth of stars at these ages. Coeval groups provide reliable stellar ages, but become harder to identify at older ages, limiting how many stars can be dated through membership.

At the youngest ages, unbound stars still lie close to recognized groups in both position and velocity (Figures~\ref{fig:xy} and \ref{fig:vt}). Wider searches that combine astrometry with rotation, lithium, or radial velocities could recover additional members \citep[e.g.,][]{Kerr2023, Boyle2025a}. By $\sim100$~Myr, however, typical separations between unbound stars in position and velocity space resemble those of the field. Better astrometry alone may then fail to identify a unique birth group, although additional velocity, abundance, or age information could still reveal related stars.

This matters for young planets, whose searches have often targeted clusters and associations because membership provides reliable host-star ages \citep[e.g.,][]{Mann2016a, newtonTESSHuntYoung2019, Vach2024}. Beyond $\sim30$\,Myr, restricting searches to known members excludes most potential hosts in our sample. The fraction of planets missed also depends on whether planet occurrence differs between these stars and the field. Surviving bound clusters may also sample a narrower range of birth environments than the field. If planet formation or evolution depends on those environments \citep[e.g.,][]{2020Natur.586..528W}, their planets may not represent those around field stars of the same age. 

The same concern applies to any science calibrated on older open clusters. If survival mainly reflects chance cloud encounters at fixed initial conditions, the survivors need not have unusual birth environments. If survival instead favors initially massive or dense clusters, those environments will be overrepresented among older groups. The surviving clusters in our sample become increasingly massive with age, consistent with mass-dependent survival.

\section{Conclusions}\label{sec:conclusions}

In this work we combined empirical CMD and rotation ages for 541,336 TARS stars within 500~pc. After correcting for the TARS selection function and residual age errors, we inferred the fraction of stars in clusters as a function of age. Our main results are as follows.

\begin{enumerate}
    \item The fraction of stars in bound clusters is about 20\% at 5--10~Myr, falling to 6--7\% between 15 and 150~Myr, and reaching about 1\% by 500--900~Myr. The fraction at 0--5~Myr is higher but poorly constrained.

    \item The steepest decline in the fraction of stars in bound clusters occurs in the first 10~Myr. This timescale is consistent with stars dispersing at their birth velocity dispersion after feedback removes the natal gas. 

    \item Membership in cataloged associations persists longer than membership in bound clusters, but also declines with age. Nearly all stars belong to an association at 10~Myr, about half at 30~Myr, and 20--30\% at 100~Myr. Under every membership definition we tested, the clustered fraction declines by about an order of magnitude between 10 and 700~Myr.

    \item Unbound stars become spatially and kinematically similar to the field by $\sim100$~Myr. At the youngest ages, they lie close to the bound groups in both position and velocity, but by about 100~Myr their spreads resemble those of the field.

    \item The field is built early. About four in five stars are already outside a bound cluster at 10~Myr, leaving only a minority to be added through later cluster dissolution.
\end{enumerate}

We release our empirical CMD age code and adoption probability corrections online, along with ages for every star in the TARS catalog. Future data could sharpen these measurements. Gaia DR4 should improve the identification of binaries, the largest source of contamination among our young stars, and could improve extinction corrections in star-forming regions. These improvements would be especially valuable in the youngest bin, where the clustered fraction changes fastest. Longer rotation baselines, such as those expected from Gaia, LSST, and Argus, would extend the sample to older and slower rotators and to larger distances, reducing our dependence on the few massive clusters near the Sun. Most stars older than 30~Myr lack a cataloged group, so their ages must come from the stars themselves. Individual ages such as those presented here offer a way to study young stars and their planets across the wider field population.

\appendix

\section{The effect of metallicity on empirical CMD age}\label{app:cmd_met}

\begin{figure}
 \centering
 \includegraphics[width=\linewidth]{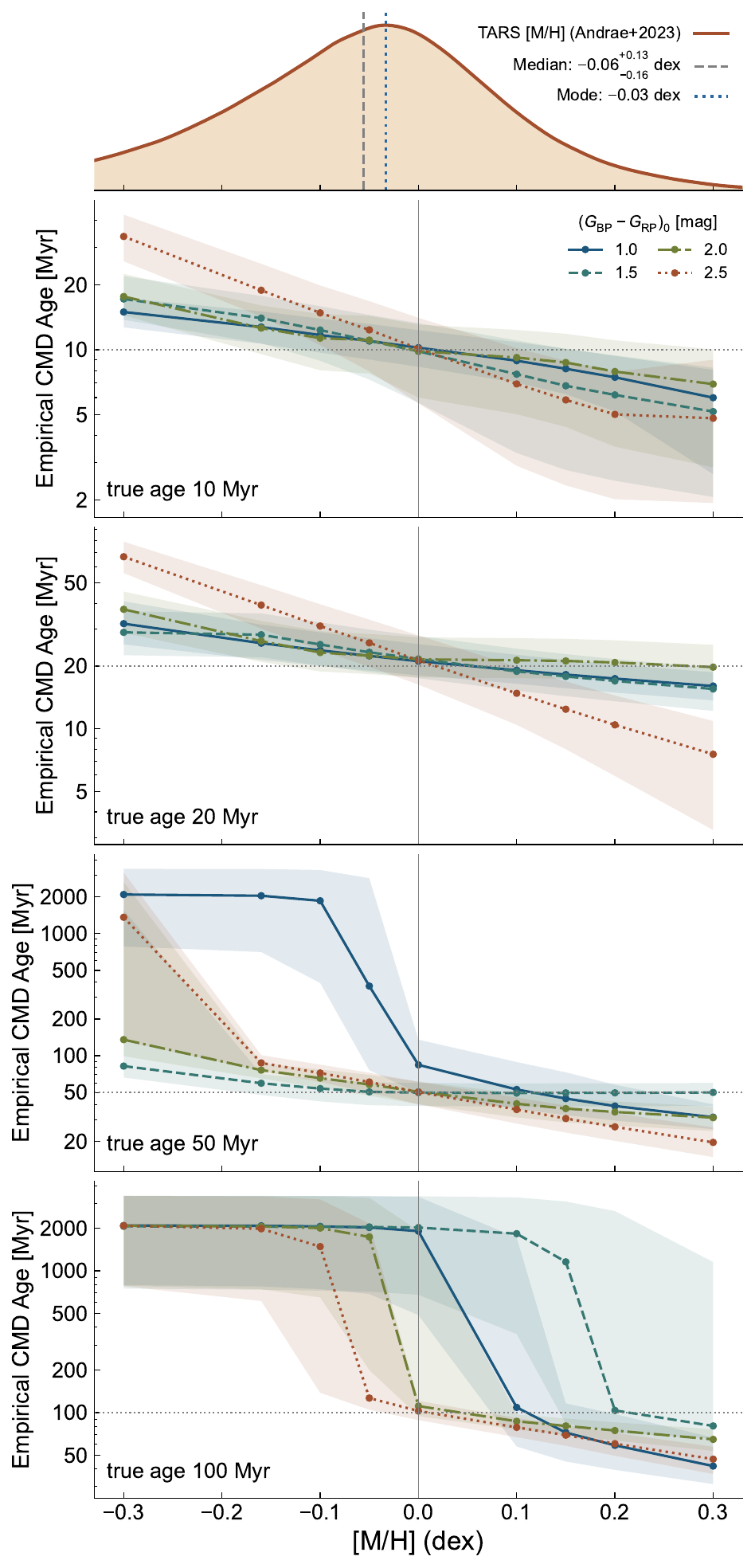}
 \caption{
 \textit{Top:} The metallicity distribution of the TARS sample, taken from the photometric metallicities from \citet{2023ApJS..267....8A}. 
 \textit{Bottom four panels}: The impact of metallicity on our CMD ages as a function of color at 10, 20, 50, and 100~Myr. Lines show the recovered age at four colors, shaded bands show its uncertainty, and the dotted horizontal line marks the true age. At the youngest ages only the most metal-poor stars change our CMD ages by greater than the one-sigma confidence intervals. At older ages, low metallicity pushes stars into the main sequence and gives them a flat CMD posterior, making them appear artificially old.
 }
 \label{fig:cmd_met}
\end{figure}

For a fixed $G_{\rm BP} - G_{\rm RP}$ color, metal-rich stars are more luminous than their more metal-poor counterparts. Young stars near the Sun generally have near-solar metallicities \citep[e.g.,][]{2008A&A...480..889S,2012A&A...539A.143N}, including many of the clusters and star-forming regions considered here \citep[e.g.,][]{2009A&A...501..973D, 2011A&A...526A.103D}. The issue arises if our CMD-estimator assigns spuriously young ages to old, metal-rich main-sequence stars in the field, leading to an overestimate of the number of non-clustered stars.

We estimate the metallicity distribution by first crossmatching TARS with the photometric metallicity catalog of \citet{2023ApJS..267....8A}. Following their suggested cuts, we restrict the comparison to $0.5<(G_{\rm BP}-G_{\rm RP})_0<1.5$. The resulting distribution, shown in the top panel of Figure~\ref{fig:cmd_met}, has a median $\mathrm{[M/H]}=-0.06^{+0.13}_{-0.16}$~dex, similar to what is seen in nearby associations and star-forming regions. 

Next, we quantify the effect of metallicity on the inferred age using PARSEC isochrones \citep{Bressan2012_PARSEC, Nguyen2022_parsec}. We pull model photometry in Gaia EDR3 passbands at [M/H] = $-0.5$, $-0.3$, $-0.16$, $-0.10$, $-0.08$, $-0.05$, $-0.03$, $0$, $+0.10$, $+0.15$, $+0.20$, and $+0.30$, spanning $\log t=6.6-10.1$ in steps of 0.05~dex. At each age and color, we calculate the magnitude difference between the non-solar and solar-metallicity isochrones,
\begin{equation}
 \Delta M_G(\mathrm{[M/H]},t,c)
 =
 M_G(\mathrm{[M/H]},t,c)-M_G(0,t,c),
\end{equation}
with positive values indicating that the non-solar star is fainter. For each color $c=(G_{\rm BP}-G_{\rm RP})_0\in\{1.0,1.5,2.0,2.5\}$ and true age $t$, we place a synthetic star on the empirical model sequence and assign the median photometric uncertainties of TARS stars within 0.1~mag of that color. We then shift its magnitude by $\Delta M_G$ and infer its CMD age using the procedure in Section~\ref{subsec:cmd}.

The lower four panels of Figure~\ref{fig:cmd_met} show the recovered ages for true ages of 10, 20, 50, and 100~Myr. Metal-poor stars generally receive older ages, while metal-rich stars receive younger ages. At 10~Myr, the recovered ages remain consistent with the true age within uncertainties over $\mathrm{[M/H]}=-0.1$ to $+0.2$~dex across the tested colors. The reddest stars are most sensitive to metallicity.

The effect becomes more pronounced as stars approach the main sequence. By 50~Myr, a star at $\bprp=1.0$ has already reached the zero-age main sequence. Metal deficiency moves it farther below the empirical sequences, where the CMD posterior becomes flat and its median is driven toward the old end of the age grid. At 100~Myr, only the reddest tested stars retain useful CMD age information at solar metallicity. An enrichment of 0.1~dex can move a main-sequence star onto the pre-main-sequence side of the reference sequences. These effects occur where the CMD channel already has little age leverage; above approximately 100~Myr where our ages are primarily determined by rotation (Section~\ref{subsec:gyro}).

Because the reference clusters are near-solar and the field-star metallicity distribution is solar within uncertainties, the net effect is a small bias toward older ages in the metal-poor tail rather than a coherent shift of the entire population. We do not correct individual ages for metallicity because the measurements of \citet{2023ApJS..267....8A} are not reliable for the pre-main-sequence stars themselves. Nevertheless, the sweep bounds the systematic effect: for metallicity variations of $\pm0.1$~dex, which encompass approximately two thirds of the sample, the CMD ages of K- and M-dwarfs at 10--20~Myr shift by 1--22\% (which is within their statistical uncertainties of 26--51\%). At 50~Myr the shift grows to 28\% at $(G_{\rm BP} - G_{\rm RP})_0 = 2.0$, comparable to the uncertainty, and G and earlier type stars no longer have a CMD age at all.

\section{The photometric binary classifier}\label{app:classifier}

We construct photometric binary labels from open-cluster members. At a common age and metallicity, single stars trace a narrow CMD sequence, while unresolved binaries lie up to 0.75~mag above it. We select \citetalias{Hunt2023} clusters within 500~pc with more than 50 members crossmatched to TARS, yielding 228 clusters. For each cluster, we use stars with membership probabilities above 0.7 to fit the single-star sequence in the \mg{}--\bprp{} plane.

\begin{figure}
 \centering
 \includegraphics[width=\linewidth]{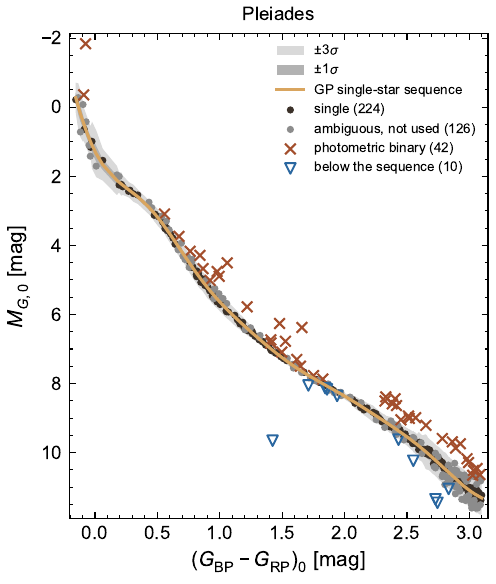}
 \caption{The Pleiades single-star sequence and the photometric binary labels derived from it. The line shows the Gaussian-process fit to the converged inliers, with local $1\sigma$ and $3\sigma$ scatter bands. Stars within $1\sigma$ are labeled single, while those more than $3\sigma$ above the sequence are labeled photometric binaries. Intermediate cases and stars more than $3\sigma$ below the sequence are excluded from training.}
 \label{fig:gp_example}
\end{figure}

We fit a Gaussian process (GP) using \texttt{tinygp} \citep{2024zndo..10463641F}, with a squared-exponential kernel in color and a fitted white-noise term. After each fit, we exclude stars more than $2\sigma$ from the sequence and repeat until the inlier set stabilizes. Here, $\sigma$ is the robust scatter of the inliers within a sliding color window of $\pm0.25$~mag, widened where necessary to include at least 15 stars. This follows the procedure used by \citet{2026MNRAS.551g1557H} to identify photometric binaries. Relative to the converged sequence, we label stars more than $3\sigma$ brighter as photometric binaries and stars within $1\sigma$ as single. Intermediate cases are ambiguous and excluded from training, as are stars more than $3\sigma$ fainter than the sequence, which include white dwarfs and interlopers. Figure~\ref{fig:gp_example} illustrates the resulting labels for the Pleiades.

Across the 228 clusters, this procedure labels 23,867 stars, including 3,451 photometric binaries. We visually inspect each fit and its binary labels, excluding seven clusters with poor fits or broad CMD sequences. We then retain stars with adopted TARS periods and $3000<\teff<6500$~K, matching the population to which the classifier will be applied. We also exclude stars already flagged by the RUWE or non-single-star filters, so that the classifier targets binaries missed by those cuts. This leaves 1,394 photometric binaries and 8,044 singles. Randomly selecting 1,394 singles produces a balanced labeled sample of 2,788 stars across 221 clusters.

\subsection{Features}

We use 33 features per star from Gaia DR3 and TARS, shown in Figure~\ref{fig:classifier}. We exclude positions, parallaxes, proper motions, apparent magnitudes, fluxes, signal-to-noise ratios, astrometric residual statistics, and observation counts. Positions and kinematics could allow the forest to memorize cluster membership and assign binary probabilities based on proximity to known clusters. Apparent magnitudes and signal-to-noise ratios also encode distance when absolute magnitude is available. Because no training cluster is closer than approximately 130~pc, including the above features placed ordinary slow rotators in the Hyades in a region of feature space otherwise occupied by bright training binaries.

\subsection{Training and held-out performance}

We evaluate performance on a set of 56 (of 221) held-out clusters, which harbor 707 labeled stars: 349 binaries and 358 singles. Hyperparameters are selected using cluster-grouped five-fold cross-validation on the remaining training clusters. This procedure led to 400 trees being selected as the optimum; all other settings were left at the \texttt{scikit-learn} default values.

The selected random forest achieves a cross-validated area under the ROC curve of 0.83 and handles missing values natively. Approximately 20\% of stars lack GSP-Phot parameters. We score these stars with a second forest trained on the same labels but excluding the six GSP-Phot and ESP features, preventing the model from using their absence as a binary diagnostic.

\begin{figure*}
 \centering
 \includegraphics[width=\linewidth]{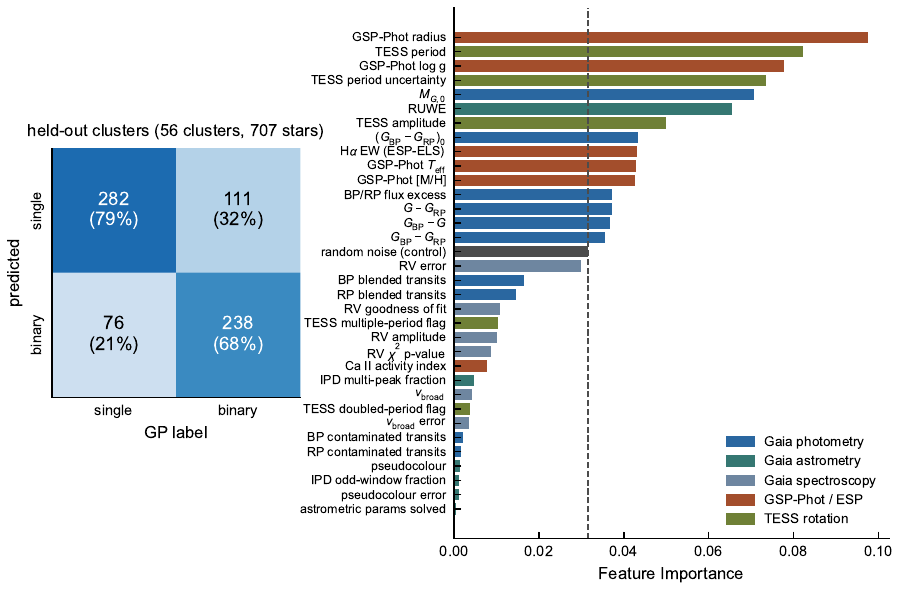}
 \caption{Photometric binary classifier performance on held-out clusters. Left: confusion matrix for the 707 labeled stars in the 56 test clusters. Right: feature importances, measured by the mean decrease in impurity, for the main forest and colored by feature source. The dashed line marks the random-noise control; features with importance at or below this baseline are treated as uninformative.}
 \label{fig:classifier}
\end{figure*}

Figure~\ref{fig:classifier} shows the held-out confusion matrix and feature importance. The classifier identifies 68\% of photometric binaries (238 of 349) and correctly retains 79\% of singles (282 of 358), giving a precision of 76\%, an accuracy of 74\%, and an area under the ROC curve of 0.81. Fifteen features rank above the noise control. 

The most informative features are the GSP-Phot radius and surface gravity. GSP-Phot assumes that every source is a single star and fits its BP/RP spectrum, $G$ magnitude, and parallax with stellar isochrones \citep{2023A&A...674A..27A}. The inferred radius is therefore the radius a single star would need to reproduce the observed flux at the parallax distance. An unresolved binary is brighter than a single star of the same temperature, causing the fit to assign a larger radius and lower surface gravity. For an equal-mass pair, the radius is overestimated by approximately 40\% and the gravity underestimated by approximately 0.3~dex. This effect is observed in known binaries: the Gaia Multiple Star Classifier, which fits two-star models, returns gravities 0.3--0.4~dex higher than GSP-Phot\footnote{\url{https://gea.esac.esa.int/archive/documentation/GDR3/Data_analysis/chap_cu8par/sec_cu8par_validation/ssec_cu8par_qa_nonsinglestars.html}}. The GSP-Phot radius thus traces overluminosity at a given temperature, closely matching the quantity used to construct our labels. Other highly informative features are the TARS period and its uncertainty, which respond to tidal spin-up, followed by absolute magnitude and RUWE.

The classifier might remove clustered and non-clustered stars at different rates and mistake genuine pre-main-sequence (PMS) stars for photometric binaries. Removing single stars does not bias $f=B/(B+U)$ if both populations have equal survival fractions at fixed age. The losses then cancel in the ratio, while the response matrix accounts for age-dependent selection.

Across 172 clusters, the classifier flags 30\% of 12,875 members inside the Jacobi radius and 28\% of 4,525 members outside it, with per-cluster differences of at most 0.05 in every age bin below 160~Myr. This indicates little dependence on environment at fixed age. However, the forest partly memorizes its training stars, flagging only 1.2\% of single stars in 165 training clusters, compared with 21.5\% in 56 unseen clusters. Because 2,005 of the 16,237 benchmark members passing the astrometric cuts were training stars, whereas all field stars are unseen, this preferential retention could bias $f$ high.

We quantified this effect by retraining the forest with each of 117 benchmark clusters younger than 160~Myr excluded in turn. The ratio $\rho$ of survival fractions when a cluster is excluded versus included estimates field-star survival relative to benchmark members at fixed age. We find $\rho=0.86^{+0.06}_{-0.05}$ at 0--5~Myr, $0.89\pm0.03$ at 5--9~Myr, 0.96--0.98 at 9--50~Myr, and 1.01--1.03 at 50--158~Myr, with uncertainties from bootstrapping clusters. Excluding a different cluster of similar size gives $1.00\pm0.02$. Applying $f_{\rm corr}=B/(B+U/\rho)$ lowers $f$ from 0.43 to 0.40 and from 0.21 to 0.19 in the two youngest bins. At older ages, relative changes are 2--4\% downward at 9--50~Myr and 1--3\% upward at 50--158~Myr. These shifts are less than half the uncertainty band in the two youngest bins, and at most 0.2 times elsewhere.

Young single stars can also lie above the main sequence, overlapping photometric binaries. Of 1,026 benchmark members aged 17--58~Myr lying 0.4--1.0~mag above the main sequence, the classifier flags 36\%. For comparison, it flags 52\% of 204 members older than 300~Myr lying 0.6--1.0~mag above the ridge, where the excess indicates binarity. Rotation provides the main distinction. Assigning young stars the TESS periods and amplitudes of color-matched old stars at similar heights raises their flagged fraction from approximately 35\% to 62\%, whereas replacing any other feature group changes it by at most five percentage points.

The classifier therefore removes roughly a third of the PMS sample, but the similar survival fractions of clustered and non-clustered stars at these ages ($\rho=0.96$--0.98) limit the resulting bias in $f$ to 2--4\%. These losses are already represented in the response matrix built from surviving benchmark members. Overall, differential selection changes $f$ by less than half the quoted uncertainty in every bin.

\subsection{Validation on field stars}

Because the training clusters are all farther than 130~pc, we test transfer to nearby field stars using the volume-limited multiplicity survey of \citet{Raghavan2010}. Its 447 solar-type stars within 25~pc have Gaia DR3 counterparts: 253 have no known companion, 87 have a close companion within $1.5''$ or detected only spectroscopically or astrometrically, and 107 have only a wide, Gaia-resolved companion. We calculate absolute magnitudes directly from the Gaia photometry and parallaxes, assuming negligible extinction at these distances.

The classifier flags 76\% of close binaries, 22\% of wide-only systems, whose resolved components should appear single to Gaia, and 17\% of stars with no known companion. The area under the ROC curve for distinguishing singles from close binaries is 0.87. Flagged singles are concentrated among bright stars: 28 of the 42 have $G<6$. The flagged fraction is 34\% among singles brighter than $G=6$, compared with 8\% among fainter singles, consistent with saturation affecting Gaia's astrometric and photometric quality indicators. These bright stars are not a concern for the fainter TARS sample. Only 35 Raghavan stars have adopted TARS periods, so this test primarily evaluates the Gaia features.

We also tested an alternative labeling scheme in which cluster members were classified as binaries if their inferred ages were more than $3\sigma$ younger than the cluster age. This produced similar validation results but identified only 58\% of the Raghavan close binaries, compared with 76\% using CMD-based labels. We therefore adopt the CMD-based labeling procedure.

\section{Data tables for this work}\label{app:cluster_ages}

\defcitealias{Hunt2023}{HR23}
\begin{deluxetable}{lcccc}
\tablecaption{Benchmark clusters and their adopted ages.\label{tab:clusters}}
\tablewidth{0pt}
\tablehead{\colhead{Cluster} & \colhead{\protect \citetalias{Hunt2023} age} & \colhead{Adopted age} & \colhead{Method} & \colhead{$N_{\rm dated}$} \\
\colhead{} & \colhead{(Myr)} & \colhead{(Myr)} & \colhead{} & \colhead{}}
\startdata
Sigma Orionis & $3.7^{+0.8}_{-1.1}$ & $2.7^{+1.1}_{-1.2}$ & CMD & 14 \\
UBC 159 & $4.8^{+1.5}_{-1.7}$ & $2.8^{+1.1}_{-1.1}$ & CMD & 17 \\
UPK 39 & $4.1^{+1.1}_{-1.4}$ & $3.0^{+1.2}_{-1.3}$ & CMD & 19 \\
OCSN 100 & $3.6^{+0.8}_{-1.1}$ & $3.0^{+1.0}_{-1.4}$ & CMD & 9 \\
Alessi-Teutsch 10 & $3.4^{+0.5}_{-0.9}$ & $3.1^{+1.1}_{-1.4}$ & CMD & 13 \\
\enddata
\tablecomments{Cluster names and membership are from \citetalias{Hunt2023}. The \citetalias{Hunt2023} age is the 16th--50th--84th percentile; it is listed for comparison only and is not used in this work. The adopted age is our own fit to the stars in each association as described in Section~\ref{subsec:matrix}. $N_{\rm dated}$ is the number of members of the association included in our age calculation. Only the youngest five clusters are shown here; the rest are available as a machine-readable table.}
\end{deluxetable}

Table~\ref{tab:clusters} lists the 160 benchmark clusters of Section~\ref{subsec:matrix}, the ages we derive for them, and their \citetalias{Hunt2023} ages for comparison. The first five rows are shown here as examples.

Table~\ref{tab:star_ages} contains the individual stellar ages derived in this work (through gyrochronology, CMD position, and our combined ages) as well as our extinction corrections, TARS periods and adoption probabilities, and whether the star appears in our dateable sample.

\begin{table*}
    \centering
    \caption{Extinctions, photometry, binary flags, ages, and adoption probabilities for the 1{,}046{,}317 stars in the default TARS catalog.}
    \begin{tabular}{ccc}
    \hline    \hline
    Parameter & Example Value & \textbf{Description} \\
    \hline
    \texttt{TICID} & 238644807 & TESS Input Catalog identifier \\
    \texttt{dr3\_source\_id} & 5514369229297396736 & Gaia DR3 source identifier \\
    \texttt{extinction\_a0} & 0.1203 & Monochromatic extinction at 550\,nm (mag) \\
    \texttt{extinction\_a0\_err} & 0.0056 & Uncertainty on \texttt{extinction\_a0} (mag) \\
    \texttt{phot\_g\_mean\_mag\_0} & 6.6510 & Absolute $G$ magnitude, corrected for extinction \\
    \texttt{phot\_g\_mean\_mag\_0\_err} & 0.0182 & Uncertainty on \texttt{phot\_g\_mean\_mag\_0} (mag) \\
    \texttt{phot\_bp\_mean\_mag\_0} & 7.3163 & Absolute $G_{\rm BP}$ magnitude, corrected for extinction \\
    \texttt{phot\_bp\_mean\_mag\_0\_err} & 0.0216 & Uncertainty on \texttt{phot\_bp\_mean\_mag\_0} (mag) \\
    \texttt{phot\_rp\_mean\_mag\_0} & 5.8365 & Absolute $G_{\rm RP}$ magnitude, corrected for extinction \\
    \texttt{phot\_rp\_mean\_mag\_0\_err} & 0.0203 & Uncertainty on \texttt{phot\_rp\_mean\_mag\_0} (mag) \\
    \texttt{BpmRp0} & 1.4798 & Extinction-corrected $G_{\rm BP} - G_{\rm RP}$ color (mag) \\
    \texttt{BpmRp0\_err} & 0.0154 & Uncertainty on \texttt{BpmRp0} (mag) \\
    \texttt{teff} & 4380.7 & TARS effective temperature (K) \\
    \texttt{adopted\_period} & 6.5598 & TARS adopted rotation period (days) \\
    \texttt{adopted\_period\_unc} & 0.1125 & Uncertainty on \texttt{adopted\_period} (days) \\
    \texttt{ruwe} & 0.994 & Gaia Renormalized Unit Weight Error \\
    \texttt{non\_single\_star} & 0 & Gaia DR3 non-single star flag (0 = single, $>$0 = non-single) \\
    \texttt{ruwe\_binary} & False & RUWE exceeds the local threshold \\
    \texttt{nss\_binary} & False & Flagged as a Gaia non-single star \\
    \texttt{p\_binary} & 0.2550 & Photometric-binary classifier probability \\
    \texttt{rf\_binary} & False & Flagged by the photometric-binary classifier \\
    \texttt{is\_binary} & False & Flagged by any of the three binary filters \\
    \texttt{gyro\_age\_map} & 85.00 & Maximum a posteriori gyrochronological age (Myr) \\
    \texttt{gyro\_age\_p16} & 45.22 & 16th percentile of the gyrochronological age posterior (Myr) \\
    \texttt{gyro\_age\_median} & 140.48 & Median of the gyrochronological age posterior (Myr) \\
    \texttt{gyro\_age\_p84} & 368.44 & 84th percentile of the gyrochronological age posterior (Myr) \\
    \texttt{cmd\_age\_map} & 45.30 & Maximum a posteriori CMD age (Myr) \\
    \texttt{cmd\_age\_p16} & 33.61 & 16th percentile of the CMD age posterior (Myr) \\
    \texttt{cmd\_age\_median} & 44.20 & Median of the CMD age posterior (Myr) \\
    \texttt{cmd\_age\_p84} & 53.86 & 84th percentile of the CMD age posterior (Myr) \\
    \texttt{comb\_age\_map} & 45.00 & Maximum a posteriori combined age (Myr) \\
    \texttt{comb\_age\_p16} & 33.12 & 16th percentile of the combined age posterior (Myr) \\
    \texttt{comb\_age\_median} & 43.70 & Median of the combined age posterior (Myr) \\
    \texttt{comb\_age\_p84} & 53.36 & 84th percentile of the combined age posterior (Myr) \\
    \texttt{adoption\_probability} & 0.9922 & Adoption probability $C$ \\
    \texttt{in\_dateable\_sample} & True & Star is in the dateable sample \\
    \texttt{bound} & True & Dateable star inside the Jacobi radius of an open cluster \\
    \hline
    \multicolumn{3}{c}{\footnotesize \textbf{Note.} This table is published in its entirety in machine-readable format. One entry is shown for guidance regarding form and content.}
    \end{tabular}
    \label{tab:star_ages}
\end{table*}

\begin{acknowledgments}

The authors would like to thank Jonathan Gagn\'e for helpful discussions regarding this manuscript. This material is based upon work supported by the National Science Foundation Graduate Research Fellowship Program under Grant No. DGE-2439854. Any opinions, findings, and conclusions or recommendations expressed in this material are those of the authors and do not necessarily reflect the views of the National Science Foundation. AWB thanks the LSST-DA Data Science Fellowship Program, which is funded by LSST-DA, the Brinson Foundation, the WoodNext Foundation, the Research Corporation for Science Advancement Foundation, and Kevin Wells; his participation in the program has benefited this work.

AWM and AWB were funded by a grant from NASA's Astrophysics Data Analysis program (ADAP 80NSSC24K0619). AWM was further supported by a grant from the NSF CAREER program (AST-2143763).

This paper includes data collected by the TESS mission. Funding for the TESS mission is provided by NASA's Science Mission Directorate. The TESS data used in this paper can be found at MAST \citep{https://doi.org/10.17909/0cp4-2j79}.

This work has made use of data from the European Space Agency (ESA) mission
Gaia (\url{https://www.cosmos.esa.int/gaia}), processed by the Gaia Data Processing and Analysis Consortium (DPAC, \url{https://www.cosmos.esa.int/web/gaia/dpac/consortium}). Funding for the DPAC has been provided by national institutions, in particular the institutions
participating in the Gaia Multilateral Agreement.

This research made use of the Montreal Open Clusters and Associations (MOCA) database, operated at the Montr\'eal Plan\'etarium \citep{2026ApJS..287....8G}.

\end{acknowledgments}

\facilities{TESS \citep{Ricker2015}, Gaia \citep{2016A&A...595A...1G, 2023A&A...674A...1G}, Kepler \citep{Borucki2010}, K2 \citep{Howell2014}, ZTF \citep{Bellm2019}}

\software{astropy (\!\citealt{astropy:2013, astropy:2018, astropy:2022}),
matplotlib \citep{hunter2007matplotlib},
pandas \citep{mckinney-proc-scipy-2010, reback2020pandas},
scikit-learn \citep{scikit-learn},
gyro-interp \citep{Bouma2023},
UltraNest \citep{2021JOSS....6.3001B}
}

\bibliography{PAPER-Prot_Bayes, Mannbib}{}

@article{Meibom2015,
	adsurl = {https://ui.adsabs.harvard.edu/abs/2015Natur.517..589M},
	archiveprefix = {arXiv},
	author = {{Meibom}, S{\o}ren and {Barnes}, Sydney A. and {Platais}, Imants and {Gilliland}, Ronald L. and {Latham}, David W. and {Mathieu}, Robert D.},
	doi = {10.1038/nature14118},
	eprint = {1501.05651},
	journal = {\nat},
	month = jan,
	number = {7536},
	pages = {589-591},
	primaryclass = {astro-ph.SR},
	title = {{A spin-down clock for cool stars from observations of a 2.5-billion-year-old cluster}},
	volume = {517},
	year = 2015}

@article{ElBadry2025,
	adsurl = {https://ui.adsabs.harvard.edu/abs/2025OJAp....8E..62E},
	archiveprefix = {arXiv},
	author = {{El-Badry}, Kareem},
	doi = {10.33232/001c.138448},
	eid = {62},
	eprint = {2504.11528},
	journal = {The Open Journal of Astrophysics},
	month = may,
	pages = {62},
	primaryclass = {astro-ph.SR},
	title = {{How to use Gaia parallaxes for stars with poor astrometric fits}},
	volume = {8},
	year = 2025}

@article{Thao2024,
	adsurl = {https://ui.adsabs.harvard.edu/abs/2024AJ....168...41T},
	archiveprefix = {arXiv},
	author = {{Thao}, Pa Chia and {Mann}, Andrew W. and {Barber}, Madyson G. and {Kraus}, Adam L. and {Tofflemire}, Benjamin M. and {Bush}, Jonathan L. and {Wood}, Mackenna L. and {Collins}, Karen A. and {Vanderburg}, Andrew and {Quinn}, Samuel N. and {Zhou}, George and {Newton}, Elisabeth R. and {Ziegler}, Carl and {Law}, Nicholas and {Barkaoui}, Khalid and {Pozuelos}, Francisco J. and {Timmermans}, Mathilde and {Gillon}, Micha{\"e}l and {Jehin}, Emmanu{\"e}l and {Schwarz}, Richard P. and {Gan}, Tianjun and {Shporer}, Avi and {Horne}, Keith and {Sefako}, Ramotholo and {Suarez}, Olga and {Mekarnia}, Djamel and {Guillot}, Tristan and {Abe}, Lyu and {Triaud}, Amaury H.~M.~J. and {Radford}, Don J. and {Lopez Murillo}, Ana Isabel and {Ricker}, George R. and {Winn}, Joshua N. and {Jenkins}, Jon M. and {Bouma}, Luke G. and {Fausnaugh}, Michael and {Guerrero}, Natalia M. and {Kunimoto}, Michelle},
	doi = {10.3847/1538-3881/ad4993},
	eid = {41},
	eprint = {2406.05234},
	journal = {\aj},
	month = jul,
	number = {1},
	pages = {41},
	primaryclass = {astro-ph.EP},
	title = {{TESS Hunt for Young and Maturing Exoplanets (THYME). X. A Two-planet System in the 210 Myr MELANGE-5 Association}},
	volume = {168},
	year = 2024}

@article{Spina2017,
	adsurl = {https://ui.adsabs.harvard.edu/abs/2017A&A...601A..70S},
	archiveprefix = {arXiv},
	author = {{Spina}, L. and {Randich}, S. and {Magrini}, L. and {Jeffries}, R.~D. and {Friel}, E.~D. and {Sacco}, G.~G. and {Pancino}, E. and {Bonito}, R. and {Bravi}, L. and {Franciosini}, E. and {Klutsch}, A. and {Montes}, D. and {Gilmore}, G. and {Vallenari}, A. and {Bensby}, T. and {Bragaglia}, A. and {Flaccomio}, E. and {Koposov}, S.~E. and {Korn}, A.~J. and {Lanzafame}, A.~C. and {Smiljanic}, R. and {Bayo}, A. and {Carraro}, G. and {Casey}, A.~R. and {Costado}, M.~T. and {Damiani}, F. and {Donati}, P. and {Frasca}, A. and {Hourihane}, A. and {Jofr{\'e}}, P. and {Lewis}, J. and {Lind}, K. and {Monaco}, L. and {Morbidelli}, L. and {Prisinzano}, L. and {Sousa}, S.~G. and {Worley}, C.~C. and {Zaggia}, S.},
	doi = {10.1051/0004-6361/201630078},
	eid = {A70},
	eprint = {1702.03461},
	journal = {\aap},
	month = may,
	pages = {A70},
	primaryclass = {astro-ph.SR},
	title = {{The Gaia-ESO Survey: the present-day radial metallicity distribution of the Galactic disc probed by pre-main-sequence clusters}},
	volume = {601},
	year = 2017}

@article{Nguyen2022_parsec,
	adsurl = {https://ui.adsabs.harvard.edu/abs/2022A&A...665A.126N},
	archiveprefix = {arXiv},
	author = {{Nguyen}, C.~T. and {Costa}, G. and {Girardi}, L. and {Volpato}, G. and {Bressan}, A. and {Chen}, Y. and {Marigo}, P. and {Fu}, X. and {Goudfrooij}, P.},
	doi = {10.1051/0004-6361/202244166},
	eid = {A126},
	eprint = {2207.08642},
	journal = {\aap},
	month = sep,
	pages = {A126},
	primaryclass = {astro-ph.SR},
	title = {{PARSEC V2.0: Stellar tracks and isochrones of low- and intermediate-mass stars with rotation}},
	volume = {665},
	year = 2022}

@article{Hunt2024,
	adsurl = {https://ui.adsabs.harvard.edu/abs/2024A&A...686A..42H},
	archiveprefix = {arXiv},
	author = {{Hunt}, Emily L. and {Reffert}, Sabine},
	doi = {10.1051/0004-6361/202348662},
	eid = {A42},
	eprint = {2403.05143},
	journal = {\aap},
	month = jun,
	pages = {A42},
	primaryclass = {astro-ph.GA},
	title = {{Improving the open cluster census. III. Using cluster masses, radii, and dynamics to create a cleaned open cluster catalogue}},
	volume = {686},
	year = 2024}

@article{Bouma2024b,
	adsurl = {https://ui.adsabs.harvard.edu/abs/2024ApJ...976..234B},
	archiveprefix = {arXiv},
	author = {{Bouma}, Luke G. and {Hillenbrand}, Lynne A. and {Howard}, Andrew W. and {Isaacson}, Howard and {Masuda}, Kento and {Palumbo}, Elsa K.},
	doi = {10.3847/1538-4357/ad855f},
	eid = {234},
	eprint = {2410.06246},
	journal = {\apj},
	month = dec,
	number = {2},
	pages = {234},
	primaryclass = {astro-ph.SR},
	title = {{Ages of Stars and Planets in the Kepler Field Younger than Four Billion Years}},
	volume = {976},
	year = 2024}

@article{Boyle2026,
	adsurl = {https://ui.adsabs.harvard.edu/abs/2026arXiv260305586B},
	archiveprefix = {arXiv},
	author = {{Boyle}, Andrew W. and {Bouma}, Luke G. and {Mann}, Andrew W.},
	eid = {arXiv:2603.05586},
	eprint = {2603.05586},
	journal = {arXiv e-prints},
	month = mar,
	pages = {arXiv:2603.05586},
	primaryclass = {astro-ph.SR},
	title = {{The TESS All-Sky Rotation Survey: Periods for 944,056 Stars Within 500 pc}},
	year = 2026}

@article{Claytor2024,
	adsurl = {https://ui.adsabs.harvard.edu/abs/2024ApJ...962...47C},
	archiveprefix = {arXiv},
	author = {{Claytor}, Zachary R. and {van Saders}, Jennifer L. and {Cao}, Lyra and {Pinsonneault}, Marc H. and {Teske}, Johanna and {Beaton}, Rachael L.},
	doi = {10.3847/1538-4357/ad159a},
	eid = {47},
	eprint = {2307.05664},
	journal = {\apj},
	month = feb,
	number = {1},
	pages = {47},
	primaryclass = {astro-ph.SR},
	title = {{TESS Stellar Rotation up to 80 Days in the Southern Continuous Viewing Zone}},
	volume = {962},
	year = 2024}

@article{Kerr2023,
	adsurl = {https://ui.adsabs.harvard.edu/abs/2023ApJ...954..134K},
	archiveprefix = {arXiv},
	author = {{Kerr}, Ronan and {Kraus}, Adam L. and {Rizzuto}, Aaron C.},
	doi = {10.3847/1538-4357/ace5b3},
	eid = {134},
	eprint = {2306.08150},
	journal = {\apj},
	month = sep,
	number = {2},
	pages = {134},
	primaryclass = {astro-ph.GA},
	title = {{SPYGLASS. IV. New Stellar Survey of Recent Star Formation within 1 kpc}},
	volume = {954},
	year = 2023}

@article{Fitzpatrick2019,
	adsurl = {https://ui.adsabs.harvard.edu/abs/2019ApJ...886..108F},
	archiveprefix = {arXiv},
	author = {{Fitzpatrick}, E.~L. and {Massa}, Derck and {Gordon}, Karl D. and {Bohlin}, Ralph and {Clayton}, Geoffrey C.},
	doi = {10.3847/1538-4357/ab4c3a},
	eid = {108},
	eprint = {1910.08852},
	journal = {\apj},
	month = dec,
	number = {2},
	pages = {108},
	primaryclass = {astro-ph.GA},
	title = {{An Analysis of the Shapes of Interstellar Extinction Curves. VII. Milky Way Spectrophotometric Optical-through-ultraviolet Extinction and Its R-dependence}},
	volume = {886},
	year = 2019}

@article{Boyle2025b,
	adsurl = {https://ui.adsabs.harvard.edu/abs/2025ApJ...994...24B},
	archiveprefix = {arXiv},
	author = {{Boyle}, Andrew W. and {Bouma}, Luke G. and {Mann}, Andrew W.},
	doi = {10.3847/1538-4357/ae0724},
	eid = {24},
	eprint = {2511.07533},
	journal = {\apj},
	month = nov,
	number = {1},
	pages = {24},
	primaryclass = {astro-ph.SR},
	title = {{Lost Sisters Found: TESS and Gaia Reveal a Dissolving Pleiades Complex}},
	volume = {994},
	year = 2025}

@article{Boyle2025a,
	adsurl = {https://ui.adsabs.harvard.edu/abs/2025ApJ...985..233B},
	archiveprefix = {arXiv},
	author = {{Boyle}, Andrew W. and {Mann}, Andrew W. and {Bush}, Jonathan},
	doi = {10.3847/1538-4357/adcecc},
	eid = {233},
	eprint = {2504.13262},
	journal = {\apj},
	month = jun,
	number = {2},
	pages = {233},
	primaryclass = {astro-ph.SR},
	title = {{Quantifying the Limits of TESS Stellar Rotation Measurements with the K2-TESS Overlap}},
	volume = {985},
	year = 2025}

@article{astropy:2022,
	adsurl = {https://ui.adsabs.harvard.edu/abs/2022ApJ...935..167A},
	archiveprefix = {arXiv},
	author = {{Astropy Collaboration} and {Price-Whelan}, Adrian M. and {Lim}, Pey Lian and {Earl}, Nicholas and {Starkman}, Nathaniel and {Bradley}, Larry and {Shupe}, David L. and {Patil}, Aarya A. and {Corrales}, Lia and {Brasseur}, C.~E. and {N{"o}the}, Maximilian and {Donath}, Axel and {Tollerud}, Erik and {Morris}, Brett M. and {Ginsburg}, Adam and {Vaher}, Eero and {Weaver}, Benjamin A. and {Tocknell}, James and {Jamieson}, William and {van Kerkwijk}, Marten H. and {Robitaille}, Thomas P. and {Merry}, Bruce and {Bachetti}, Matteo and {G{"u}nther}, H. Moritz and {Aldcroft}, Thomas L. and {Alvarado-Montes}, Jaime A. and {Archibald}, Anne M. and {B{'o}di}, Attila and {Bapat}, Shreyas and {Barentsen}, Geert and {Baz{'a}n}, Juanjo and {Biswas}, Manish and {Boquien}, M{'e}d{'e}ric and {Burke}, D.~J. and {Cara}, Daria and {Cara}, Mihai and {Conroy}, Kyle E. and {Conseil}, Simon and {Craig}, Matthew W. and {Cross}, Robert M. and {Cruz}, Kelle L. and {D'Eugenio}, Francesco and {Dencheva}, Nadia and {Devillepoix}, Hadrien A.~R. and {Dietrich}, J{"o}rg P. and {Eigenbrot}, Arthur Davis and {Erben}, Thomas and {Ferreira}, Leonardo and {Foreman-Mackey}, Daniel and {Fox}, Ryan and {Freij}, Nabil and {Garg}, Suyog and {Geda}, Robel and {Glattly}, Lauren and {Gondhalekar}, Yash and {Gordon}, Karl D. and {Grant}, David and {Greenfield}, Perry and {Groener}, Austen M. and {Guest}, Steve and {Gurovich}, Sebastian and {Handberg}, Rasmus and {Hart}, Akeem and {Hatfield-Dodds}, Zac and {Homeier}, Derek and {Hosseinzadeh}, Griffin and {Jenness}, Tim and {Jones}, Craig K. and {Joseph}, Prajwel and {Kalmbach}, J. Bryce and {Karamehmetoglu}, Emir and {Ka{l}uszy{'n}ski}, Miko{l}aj and {Kelley}, Michael S.~P. and {Kern}, Nicholas and {Kerzendorf}, Wolfgang E. and {Koch}, Eric W. and {Kulumani}, Shankar and {Lee}, Antony and {Ly}, Chun and {Ma}, Zhiyuan and {MacBride}, Conor and {Maljaars}, Jakob M. and {Muna}, Demitri and {Murphy}, N.~A. and {Norman}, Henrik and {O'Steen}, Richard and {Oman}, Kyle A. and {Pacifici}, Camilla and {Pascual}, Sergio and {Pascual-Granado}, J. and {Patil}, Rohit R. and {Perren}, Gabriel I. and {Pickering}, Timothy E. and {Rastogi}, Tanuj and {Roulston}, Benjamin R. and {Ryan}, Daniel F. and {Rykoff}, Eli S. and {Sabater}, Jose and {Sakurikar}, Parikshit and {Salgado}, Jes{'u}s and {Sanghi}, Aniket and {Saunders}, Nicholas and {Savchenko}, Volodymyr and {Schwardt}, Ludwig and {Seifert-Eckert}, Michael and {Shih}, Albert Y. and {Jain}, Anany Shrey and {Shukla}, Gyanendra and {Sick}, Jonathan and {Simpson}, Chris and {Singanamalla}, Sudheesh and {Singer}, Leo P. and {Singhal}, Jaladh and {Sinha}, Manodeep and {Sip{H{o}}cz}, Brigitta M. and {Spitler}, Lee R. and {Stansby}, David and {Streicher}, Ole and {{\v{S}}umak}, Jani and {Swinbank}, John D. and {Taranu}, Dan S. and {Tewary}, Nikita and {Tremblay}, Grant R. and {Val-Borro}, Miguel de and {Van Kooten}, Samuel J. and {Vasovi{'c}}, Zlatan and {Verma}, Shresth and {de Miranda Cardoso}, Jos{'e} Vin{'i}cius and {Williams}, Peter K.~G. and {Wilson}, Tom J. and {Winkel}, Benjamin and {Wood-Vasey}, W.~M. and {Xue}, Rui and {Yoachim}, Peter and {Zhang}, Chen and {Zonca}, Andrea and {Astropy Project Contributors}},
	doi = {10.3847/1538-4357/ac7c74},
	eid = {167},
	eprint = {2206.14220},
	journal = {\apj},
	month = aug,
	number = {2},
	pages = {167},
	primaryclass = {astro-ph.IM},
	title = {{The Astropy Project: Sustaining and Growing a Community-oriented Open-source Project and the Latest Major Release (v5.0) of the Core Package}},
	volume = {935},
	year = 2022}

@article{astropy:2018,
	adsurl = {https://ui.adsabs.harvard.edu/abs/2018AJ....156..123A},
	archiveprefix = {arXiv},
	author = {{Astropy Collaboration} and {Price-Whelan}, A.~M. and {Sip{\H{o}}cz}, B.~M. and {G{\"u}nther}, H.~M. and {Lim}, P.~L. and {Crawford}, S.~M. and {Conseil}, S. and {Shupe}, D.~L. and {Craig}, M.~W. and {Dencheva}, N. and {Ginsburg}, A. and {Vand erPlas}, J.~T. and {Bradley}, L.~D. and {P{\'e}rez-Su{\'a}rez}, D. and {de Val-Borro}, M. and {Aldcroft}, T.~L. and {Cruz}, K.~L. and {Robitaille}, T.~P. and {Tollerud}, E.~J. and {Ardelean}, C. and {Babej}, T. and {Bach}, Y.~P. and {Bachetti}, M. and {Bakanov}, A.~V. and {Bamford}, S.~P. and {Barentsen}, G. and {Barmby}, P. and {Baumbach}, A. and {Berry}, K.~L. and {Biscani}, F. and {Boquien}, M. and {Bostroem}, K.~A. and {Bouma}, L.~G. and {Brammer}, G.~B. and {Bray}, E.~M. and {Breytenbach}, H. and {Buddelmeijer}, H. and {Burke}, D.~J. and {Calderone}, G. and {Cano Rodr{\'\i}guez}, J.~L. and {Cara}, M. and {Cardoso}, J.~V.~M. and {Cheedella}, S. and {Copin}, Y. and {Corrales}, L. and {Crichton}, D. and {D'Avella}, D. and {Deil}, C. and {Depagne}, {\'E}. and {Dietrich}, J.~P. and {Donath}, A. and {Droettboom}, M. and {Earl}, N. and {Erben}, T. and {Fabbro}, S. and {Ferreira}, L.~A. and {Finethy}, T. and {Fox}, R.~T. and {Garrison}, L.~H. and {Gibbons}, S.~L.~J. and {Goldstein}, D.~A. and {Gommers}, R. and {Greco}, J.~P. and {Greenfield}, P. and {Groener}, A.~M. and {Grollier}, F. and {Hagen}, A. and {Hirst}, P. and {Homeier}, D. and {Horton}, A.~J. and {Hosseinzadeh}, G. and {Hu}, L. and {Hunkeler}, J.~S. and {Ivezi{\'c}}, {\v{Z}}. and {Jain}, A. and {Jenness}, T. and {Kanarek}, G. and {Kendrew}, S. and {Kern}, N.~S. and {Kerzendorf}, W.~E. and {Khvalko}, A. and {King}, J. and {Kirkby}, D. and {Kulkarni}, A.~M. and {Kumar}, A. and {Lee}, A. and {Lenz}, D. and {Littlefair}, S.~P. and {Ma}, Z. and {Macleod}, D.~M. and {Mastropietro}, M. and {McCully}, C. and {Montagnac}, S. and {Morris}, B.~M. and {Mueller}, M. and {Mumford}, S.~J. and {Muna}, D. and {Murphy}, N.~A. and {Nelson}, S. and {Nguyen}, G.~H. and {Ninan}, J.~P. and {N{\"o}the}, M. and {Ogaz}, S. and {Oh}, S. and {Parejko}, J.~K. and {Parley}, N. and {Pascual}, S. and {Patil}, R. and {Patil}, A.~A. and {Plunkett}, A.~L. and {Prochaska}, J.~X. and {Rastogi}, T. and {Reddy Janga}, V. and {Sabater}, J. and {Sakurikar}, P. and {Seifert}, M. and {Sherbert}, L.~E. and {Sherwood-Taylor}, H. and {Shih}, A.~Y. and {Sick}, J. and {Silbiger}, M.~T. and {Singanamalla}, S. and {Singer}, L.~P. and {Sladen}, P.~H. and {Sooley}, K.~A. and {Sornarajah}, S. and {Streicher}, O. and {Teuben}, P. and {Thomas}, S.~W. and {Tremblay}, G.~R. and {Turner}, J.~E.~H. and {Terr{\'o}n}, V. and {van Kerkwijk}, M.~H. and {de la Vega}, A. and {Watkins}, L.~L. and {Weaver}, B.~A. and {Whitmore}, J.~B. and {Woillez}, J. and {Zabalza}, V. and {Astropy Contributors}},
	doi = {10.3847/1538-3881/aabc4f},
	eid = {123},
	eprint = {1801.02634},
	journal = {\aj},
	month = sep,
	number = {3},
	pages = {123},
	primaryclass = {astro-ph.IM},
	title = {{The Astropy Project: Building an Open-science Project and Status of the v2.0 Core Package}},
	volume = {156},
	year = 2018}

@article{astropy:2013,
	adsurl = {http://adsabs.harvard.edu/abs/2013A%26A...558A..33A},
	archiveprefix = {arXiv},
	author = {{Astropy Collaboration} and {Robitaille}, T.~P. and {Tollerud}, E.~J. and {Greenfield}, P. and {Droettboom}, M. and {Bray}, E. and {Aldcroft}, T. and {Davis}, M. and {Ginsburg}, A. and {Price-Whelan}, A.~M. and {Kerzendorf}, W.~E. and {Conley}, A. and {Crighton}, N. and {Barbary}, K. and {Muna}, D. and {Ferguson}, H. and {Grollier}, F. and {Parikh}, M.~M. and {Nair}, P.~H. and {Unther}, H.~M. and {Deil}, C. and {Woillez}, J. and {Conseil}, S. and {Kramer}, R. and {Turner}, J.~E.~H. and {Singer}, L. and {Fox}, R. and {Weaver}, B.~A. and {Zabalza}, V. and {Edwards}, Z.~I. and {Azalee Bostroem}, K. and {Burke}, D.~J. and {Casey}, A.~R. and {Crawford}, S.~M. and {Dencheva}, N. and {Ely}, J. and {Jenness}, T. and {Labrie}, K. and {Lim}, P.~L. and {Pierfederici}, F. and {Pontzen}, A. and {Ptak}, A. and {Refsdal}, B. and {Servillat}, M. and {Streicher}, O.},
	doi = {10.1051/0004-6361/201322068},
	eid = {A33},
	eprint = {1307.6212},
	journal = {\aap},
	month = oct,
	pages = {A33},
	primaryclass = {astro-ph.IM},
	title = {{Astropy: A community Python package for astronomy}},
	volume = 558,
	year = 2013}

@article{Lu2022,
	adsurl = {https://ui.adsabs.harvard.edu/abs/2022AJ....164..251L},
	archiveprefix = {arXiv},
	author = {{Lu}, Yuxi Lucy and {Curtis}, Jason L. and {Angus}, Ruth and {David}, Trevor J. and {Hattori}, Soichiro},
	doi = {10.3847/1538-3881/ac9bee},
	eid = {251},
	eprint = {2210.06604},
	journal = {\aj},
	month = dec,
	number = {6},
	pages = {251},
	primaryclass = {astro-ph.SR},
	title = {{Bridging the Gap-The Disappearance of the Intermediate Period Gap for Fully Convective Stars, Uncovered by New ZTF Rotation Periods}},
	volume = {164},
	year = 2022}

@article{McQuillan2014,
	adsurl = {https://ui.adsabs.harvard.edu/abs/2014ApJS..211...24M},
	archiveprefix = {arXiv},
	author = {{McQuillan}, A. and {Mazeh}, T. and {Aigrain}, S.},
	doi = {10.1088/0067-0049/211/2/24},
	eid = {24},
	eprint = {1402.5694},
	journal = {\apjs},
	month = apr,
	number = {2},
	pages = {24},
	primaryclass = {astro-ph.SR},
	title = {{Rotation Periods of 34,030 Kepler Main-sequence Stars: The Full Autocorrelation Sample}},
	volume = {211},
	year = 2014}

@article{2026ApJS..282...10S,
	adsurl = {https://ui.adsabs.harvard.edu/abs/2026ApJS..282...10S},
	archiveprefix = {arXiv},
	author = {{Schochet}, Meir E. and {Planet}, Penelope and {Claytor}, Zachary R. and {Tayar}, Jamie and {Feinstein}, Adina D.},
	doi = {10.3847/1538-4365/ae1ba7},
	eid = {10},
	eprint = {2509.14423},
	journal = {\apjs},
	month = jan,
	number = {1},
	pages = {10},
	primaryclass = {astro-ph.SR},
	title = {{200,000+ Deep Learning─inferred Periods of Stellar Variability from the All-Sky Automated Survey for Supernovae}},
	volume = {282},
	year = 2026}

@article{Jeffries2023_eagles,
	adsurl = {https://ui.adsabs.harvard.edu/abs/2023MNRAS.523..802J},
	archiveprefix = {arXiv},
	author = {{Jeffries}, R.~D. and {Jackson}, R.~J. and {Wright}, Nicholas J. and {Weaver}, G. and {Gilmore}, G. and {Randich}, S. and {Bragaglia}, A. and {Korn}, A.~J. and {Smiljanic}, R. and {Biazzo}, K. and {Casey}, A.~R. and {Frasca}, A. and {Gonneau}, A. and {Guiglion}, G. and {Morbidelli}, L. and {Prisinzano}, L. and {Sacco}, G.~G. and {Tautvai{\v{s}}ien{\.{e}}}, G. and {Worley}, C.~C. and {Zaggia}, S.},
	doi = {10.1093/mnras/stad1293},
	eprint = {2304.12197},
	journal = {\mnras},
	month = jul,
	number = {1},
	pages = {802-824},
	primaryclass = {astro-ph.SR},
	title = {{The Gaia-ESO Survey: empirical estimates of stellar ages from lithium equivalent widths (EAGLES)}},
	volume = {523},
	year = 2023}

@article{Barber2024b,
	adsurl = {https://ui.adsabs.harvard.edu/abs/2024Natur.635..574B},
	archiveprefix = {arXiv},
	author = {{Barber}, Madyson G. and {Mann}, Andrew W. and {Vanderburg}, Andrew and {Krolikowski}, Daniel and {Kraus}, Adam and {Ansdell}, Megan and {Pearce}, Logan and {Mace}, Gregory N. and {Andrews}, Sean M. and {Boyle}, Andrew W. and {Collins}, Karen A. and {De Furio}, Matthew and {Dragomir}, Diana and {Espaillat}, Catherine and {Feinstein}, Adina D. and {Fields}, Matthew and {Jaffe}, Daniel and {Lopez Murillo}, Ana Isabel and {Murgas}, Felipe and {Newton}, Elisabeth R. and {Palle}, Enric and {Sawczynec}, Erica and {Schwarz}, Richard P. and {Thao}, Pa Chia and {Tofflemire}, Benjamin M. and {Watkins}, Cristilyn N. and {Jenkins}, Jon M. and {Latham}, David W. and {Ricker}, George and {Seager}, Sara and {Vanderspek}, Roland and {Winn}, Joshua N. and {Charbonneau}, David and {Essack}, Zahra and {Rodriguez}, David R. and {Shporer}, Avi and {Twicken}, Joseph D. and {Villase{\~n}or}, Jesus Noel},
	doi = {10.1038/s41586-024-08123-3},
	eprint = {2411.18683},
	journal = {\nat},
	month = nov,
	number = {8039},
	pages = {574-577},
	primaryclass = {astro-ph.EP},
	title = {{A giant planet transiting a 3-Myr protostar with a misaligned disk}},
	volume = {635},
	year = 2024}

@article{Vach2024,
	adsurl = {https://ui.adsabs.harvard.edu/abs/2024arXiv240303261V},
	archiveprefix = {arXiv},
	author = {{Vach}, Sydney and {Zhou}, George and {Huang}, Chelsea X. and {Rogers}, James G and {Bouma}, L.~G. and {Douglas}, Stephanie T. and {Kunimoto}, Michelle and {Mann}, Andrew W. and {Barber}, Madyson G. and {Quinn}, Samuel N. and {Latham}, David W. and {Bieryla}, Allyson and {Collins}, Karen},
	doi = {10.48550/arXiv.2403.03261},
	eid = {arXiv:2403.03261},
	eprint = {2403.03261},
	journal = {arXiv e-prints},
	month = mar,
	pages = {arXiv:2403.03261},
	primaryclass = {astro-ph.EP},
	title = {{The occurrence of small, short-period planets younger than 200 Myr with TESS}},
	year = 2024}

@article{Boyle2023,
	adsurl = {https://ui.adsabs.harvard.edu/abs/2023AJ....166...14B},
	archiveprefix = {arXiv},
	author = {{Boyle}, Andrew W. and {Bouma}, Luke G.},
	doi = {10.3847/1538-3881/acd3e8},
	eid = {14},
	eprint = {2211.09822},
	journal = {\aj},
	month = jul,
	number = {1},
	pages = {14},
	primaryclass = {astro-ph.SR},
	title = {{Stellar Rotation and Structure of the {\ensuremath{\alpha}} Persei Complex: When Does Gyrochronology Start to Work?}},
	volume = {166},
	year = 2023}

@article{Bouma2023,
	adsurl = {https://ui.adsabs.harvard.edu/abs/2023ApJ...947L...3B},
	archiveprefix = {arXiv},
	author = {{Bouma}, Luke G. and {Palumbo}, Elsa K. and {Hillenbrand}, Lynne A.},
	doi = {10.3847/2041-8213/acc589},
	eid = {L3},
	eprint = {2303.08830},
	journal = {\apjl},
	month = apr,
	number = {1},
	pages = {L3},
	primaryclass = {astro-ph.SR},
	title = {{The Empirical Limits of Gyrochronology}},
	volume = {947},
	year = 2023}

@article{Meingast2021,
	adsurl = {https://ui.adsabs.harvard.edu/abs/2021A&A...645A..84M},
	archiveprefix = {arXiv},
	author = {{Meingast}, Stefan and {Alves}, Jo{\~a}o and {Rottensteiner}, Alena},
	doi = {10.1051/0004-6361/202038610},
	eid = {A84},
	eprint = {2010.06591},
	journal = {\aap},
	month = jan,
	pages = {A84},
	primaryclass = {astro-ph.GA},
	title = {{Extended stellar systems in the solar neighborhood. V. Discovery of coronae of nearby star clusters}},
	volume = {645},
	year = 2021}

@article{Hunt2023,
	adsurl = {https://ui.adsabs.harvard.edu/abs/2023arXiv230313424H},
	archiveprefix = {arXiv},
	author = {{Hunt}, Emily L. and {Reffert}, Sabine},
	doi = {10.48550/arXiv.2303.13424},
	eid = {arXiv:2303.13424},
	eprint = {2303.13424},
	journal = {arXiv e-prints},
	month = mar,
	pages = {arXiv:2303.13424},
	primaryclass = {astro-ph.GA},
	title = {{Improving the open cluster census. II. An all-sky cluster catalogue with Gaia DR3}},
	year = 2023}

@article{Roser2019,
	adsurl = {https://ui.adsabs.harvard.edu/abs/2019A&A...621L...2R},
	archiveprefix = {arXiv},
	author = {{R{\"o}ser}, Siegfried and {Schilbach}, Elena and {Goldman}, Bertrand},
	doi = {10.1051/0004-6361/201834608},
	eid = {L2},
	eprint = {1811.03845},
	journal = {\aap},
	month = jan,
	pages = {L2},
	primaryclass = {astro-ph.SR},
	title = {{Hyades tidal tails revealed by Gaia DR2}},
	volume = {621},
	year = 2019}

@article{Galindo-Guil2022,
	adsurl = {https://ui.adsabs.harvard.edu/abs/2022A&A...664A..70G},
	archiveprefix = {arXiv},
	author = {{Galindo-Guil}, F.~J. and {Barrado}, D. and {Bouy}, H. and {Olivares}, J. and {Bayo}, A. and {Morales-Calder{\'o}n}, M. and {Hu{\'e}lamo}, N. and {Sarro}, L.~M. and {Rivi{\`e}re-Marichalar}, P. and {Stoev}, H. and {Montesinos}, B. and {Stauffer}, J.~R.},
	doi = {10.1051/0004-6361/202141114},
	eid = {A70},
	eprint = {2205.06354},
	journal = {\aap},
	month = aug,
	pages = {A70},
	primaryclass = {astro-ph.SR},
	title = {{Lithium depletion boundary, stellar associations, and Gaia}},
	volume = {664},
	year = 2022}

@article{Cantat-Gaudin2020_ages,
	adsurl = {https://ui.adsabs.harvard.edu/abs/2020A&A...640A...1C},
	archiveprefix = {arXiv},
	author = {{Cantat-Gaudin}, T. and {Anders}, F. and {Castro-Ginard}, A. and {Jordi}, C. and {Romero-G{\'o}mez}, M. and {Soubiran}, C. and {Casamiquela}, L. and {Tarricq}, Y. and {Moitinho}, A. and {Vallenari}, A. and {Bragaglia}, A. and {Krone-Martins}, A. and {Kounkel}, M.},
	doi = {10.1051/0004-6361/202038192},
	eid = {A1},
	eprint = {2004.07274},
	journal = {\aap},
	month = aug,
	pages = {A1},
	primaryclass = {astro-ph.GA},
	title = {{Painting a portrait of the Galactic disc with its stellar clusters}},
	volume = {640},
	year = 2020}

@article{McInnes2017,
	author = {Leland McInnes and John Healy and Steve Astels},
	doi = {10.21105/joss.00205},
	journal = {Journal of Open Source Software},
	number = {11},
	pages = {205},
	publisher = {The Open Journal},
	title = {hdbscan: Hierarchical density based clustering},
	url = {https://doi.org/10.21105/joss.00205},
	volume = {2},
	year = {2017}}

@article{Bressan2012_PARSEC,
	adsurl = {https://ui.adsabs.harvard.edu/abs/2012MNRAS.427..127B},
	archiveprefix = {arXiv},
	author = {{Bressan}, Alessandro and {Marigo}, Paola and {Girardi}, L{\'e}o. and {Salasnich}, Bernardo and {Dal Cero}, Claudia and {Rubele}, Stefano and {Nanni}, Ambra},
	doi = {10.1111/j.1365-2966.2012.21948.x},
	eprint = {1208.4498},
	journal = {\mnras},
	month = nov,
	number = {1},
	pages = {127-145},
	primaryclass = {astro-ph.SR},
	title = {{PARSEC: stellar tracks and isochrones with the PAdova and TRieste Stellar Evolution Code}},
	volume = {427},
	year = 2012}

@article{2018A&A...620A.172Z,
	adsurl = {https://ui.adsabs.harvard.edu/abs/2018A&A...620A.172Z},
	archiveprefix = {arXiv},
	author = {{Zari}, E. and {Hashemi}, H. and {Brown}, A.~G.~A. and {Jardine}, K. and {de Zeeuw}, P.~T.},
	doi = {10.1051/0004-6361/201834150},
	eid = {A172},
	eprint = {1810.09819},
	journal = {\aap},
	month = dec,
	pages = {A172},
	primaryclass = {astro-ph.SR},
	title = {{3D mapping of young stars in the solar neighbourhood with Gaia DR2}},
	volume = {620},
	year = 2018}

@article{Kounkel2019,
	adsurl = {https://ui.adsabs.harvard.edu/abs/2019AJ....158..122K},
	archiveprefix = {arXiv},
	author = {{Kounkel}, Marina and {Covey}, Kevin},
	doi = {10.3847/1538-3881/ab339a},
	eid = {122},
	eprint = {1907.07709},
	journal = {\aj},
	month = sep,
	number = {3},
	pages = {122},
	primaryclass = {astro-ph.GA},
	title = {{Untangling the Galaxy. I. Local Structure and Star Formation History of the Milky Way}},
	volume = {158},
	year = 2019}

@article{GinzburgCorepowered2018,
	adsurl = {https://ui.adsabs.harvard.edu/abs/2018MNRAS.476..759G},
	archiveprefix = {arXiv},
	author = {{Ginzburg}, Sivan and {Schlichting}, Hilke E. and {Sari}, Re'em},
	doi = {10.1093/mnras/sty290},
	eprint = {1708.01621},
	journal = {\mnras},
	month = may,
	number = {1},
	pages = {759-765},
	primaryclass = {astro-ph.EP},
	title = {{Core-powered mass-loss and the radius distribution of small exoplanets}},
	volume = {476},
	year = 2018}

@article{hunter2007matplotlib,
	author = {Hunter, John D},
	journal = {Computing in science \& engineering},
	number = {3},
	pages = {90},
	publisher = {IEEE Computer Society},
	title = {Matplotlib: A 2D graphics environment},
	volume = {9},
	year = {2007}}

@article{OwenWu2013,
	adsurl = {https://ui.adsabs.harvard.edu/\#abs/2013ApJ...775..105O},
	archiveprefix = {arXiv},
	author = {{Owen}, James E. and {Wu}, Yanqin},
	doi = {10.1088/0004-637X/775/2/105},
	eid = {105},
	eprint = {1303.3899},
	journal = {\apj},
	month = {Oct},
	pages = {105},
	primaryclass = {astro-ph.EP},
	title = {{Kepler Planets: A Tale of Evaporation}},
	volume = {775},
	year = {2013}}

@article{2016ApJ...828...99C,
	adsurl = {http://adsabs.harvard.edu/abs/2016ApJ...828...99C},
	archiveprefix = {arXiv},
	author = {{Christiansen}, J.~L. and {Clarke}, B.~D. and {Burke}, C.~J. and {Jenkins}, J.~M. and {Bryson}, S.~T. and {Coughlin}, J.~L. and {Mullally}, F. and {Thompson}, S.~E. and {Twicken}, J.~D. and {Batalha}, N.~M. and {Haas}, M.~R. and {Catanzarite}, J. and {Campbell}, J.~R. and {Kamal Uddin}, A. and {Zamudio}, K. and {Smith}, J.~C. and {Henze}, C.~E.},
	doi = {10.3847/0004-637X/828/2/99},
	eid = {99},
	eprint = {1605.05729},
	journal = {\apj},
	month = sep,
	pages = {99},
	primaryclass = {astro-ph.EP},
	title = {{Measuring Transit Signal Recovery in the Kepler Pipeline. III. Completeness of the Q1-Q17 DR24 Planet Candidate Catalogue with Important Caveats for Occurrence Rate Calculations}},
	volume = 828,
	year = 2016}

@article{Netopil2016,
	adsurl = {http://adsabs.harvard.edu/abs/2016A%26A...585A.150N},
	archiveprefix = {arXiv},
	arxivurl = {http://arxiv.org/abs/1511.08884},
	author = {{Netopil}, M. and {Paunzen}, E. and {Heiter}, U. and {Soubiran}, C.},
	doi = {10.1051/0004-6361/201526370},
	eid = {A150},
	eprint = {1511.08884},
	journal = {\aap},
	month = jan,
	pages = {A150},
	primaryclass = {astro-ph.SR},
	title = {{On the metallicity of open clusters. III. Homogenised sample}},
	volume = 585,
	year = 2016}

@article{Mann2016a,
	adsurl = {http://adsabs.harvard.edu/abs/2016ApJ...818...46M},
	archiveprefix = {arXiv},
	arxivurl = {http://arxiv.org/abs/1512.00483},
	author = {{Mann}, A.~W. and {Gaidos}, E. and {Mace}, G.~N. and {Johnson}, M.~C. and {Bowler}, B.~P. and {LaCourse}, D. and {Jacobs}, T.~L. and {Vanderburg}, A. and {Kraus}, A.~L. and {Kaplan}, K.~F. and {Jaffe}, D.~T.},
	doi = {10.3847/0004-637X/818/1/46},
	eid = {46},
	eprint = {1512.00483},
	journal = {\apj},
	month = feb,
	pages = {46},
	primaryclass = {astro-ph.EP},
	title = {{Zodiacal Exoplanets in Time (ZEIT). I. A Neptune-sized Planet Orbiting an M4.5 Dwarf in the Hyades Star Cluster}},
	volume = 818,
	year = 2016}

@article{Howell2014,
	adsurl = {http://adsabs.harvard.edu/abs/2014PASP..126..398H},
	archiveprefix = {arXiv},
	author = {{Howell}, S.~B. and {Sobeck}, C. and {Haas}, M. and {Still}, M. and {Barclay}, T. and {Mullally}, F. and {Troeltzsch}, J. and {Aigrain}, S. and {Bryson}, S.~T. and {Caldwell}, D. and {Chaplin}, W.~J. and {Cochran}, W.~D. and {Huber}, D. and {Marcy}, G.~W. and {Miglio}, A. and {Najita}, J.~R. and {Smith}, M. and {Twicken}, J.~D. and {Fortney}, J.~J.},
	doi = {10.1086/676406},
	eprint = {1402.5163},
	journal = {\pasp},
	month = apr,
	pages = {398-408},
	primaryclass = {astro-ph.IM},
	title = {{The K2 Mission: Characterization and Early Results}},
	volume = 126,
	year = 2014}

@article{Raghavan2010,
	adsurl = {http://adsabs.harvard.edu/abs/2010ApJS..190....1R},
	archiveprefix = {arXiv},
	author = {{Raghavan}, D. and {McAlister}, H.~A. and {Henry}, T.~J. and {Latham}, D.~W. and {Marcy}, G.~W. and {Mason}, B.~D. and {Gies}, D.~R. and {White}, R.~J. and {ten Brummelaar}, T.~A.},
	doi = {10.1088/0067-0049/190/1/1},
	eprint = {1007.0414},
	journal = {\apjs},
	month = sep,
	pages = {1-42},
	primaryclass = {astro-ph.SR},
	title = {{A Survey of Stellar Families: Multiplicity of Solar-type Stars}},
	volume = 190,
	year = 2010}

@article{Borucki2010,
	adsurl = {http://adsabs.harvard.edu/abs/2010Sci...327..977B},
	author = {{Borucki}, W.~J. and {Koch}, D. and {Basri}, G. and {Batalha}, N. and {Brown}, T. and {Caldwell}, D. and {Caldwell}, J. and {Christensen-Dalsgaard}, J. and {Cochran}, W.~D. and {DeVore}, E. and {Dunham}, E.~W. and {Dupree}, A.~K. and {Gautier}, T.~N. and {Geary}, J.~C. and {Gilliland}, R. and {Gould}, A. and {Howell}, S.~B. and {Jenkins}, J.~M. and {Kondo}, Y. and {Latham}, D.~W. and {Marcy}, G.~W. and {Meibom}, S. and {Kjeldsen}, H. and {Lissauer}, J.~J. and {Monet}, D.~G. and {Morrison}, D. and {Sasselov}, D. and {Tarter}, J. and {Boss}, A. and {Brownlee}, D. and {Owen}, T. and {Buzasi}, D. and {Charbonneau}, D. and {Doyle}, L. and {Fortney}, J. and {Ford}, E.~B. and {Holman}, M.~J. and {Seager}, S. and {Steffen}, J.~H. and {Welsh}, W.~F. and {Rowe}, J. and {Anderson}, H. and {Buchhave}, L. and {Ciardi}, D. and {Walkowicz}, L. and {Sherry}, W. and {Horch}, E. and {Isaacson}, H. and {Everett}, M.~E. and {Fischer}, D. and {Torres}, G. and {Johnson}, J.~A. and {Endl}, M. and {MacQueen}, P. and {Bryson}, S.~T. and {Dotson}, J. and {Haas}, M. and {Kolodziejczak}, J. and {Van Cleve}, J. and {Chandrasekaran}, H. and {Twicken}, J.~D. and {Quintana}, E.~V. and {Clarke}, B.~D. and {Allen}, C. and {Li}, J. and {Wu}, H. and {Tenenbaum}, P. and {Verner}, E. and {Bruhweiler}, F. and {Barnes}, J. and {Prsa}, A.},
	doi = {10.1126/science.1185402},
	journal = {Science},
	month = feb,
	pages = {977-},
	title = {{Kepler Planet-Detection Mission: Introduction and First Results}},
	volume = 327,
	year = 2010}

@ARTICLE{Bellm2019,
       author = {{Bellm}, Eric C. and {Kulkarni}, Shrinivas R. and {Graham}, Matthew J. and {Dekany}, Richard and {Smith}, Roger M. and {Riddle}, Reed and {Masci}, Frank J. and {Helou}, George and {Prince}, Thomas A. and {Adams}, Scott M. and {Barbarino}, C. and {Barlow}, Tom and {Bauer}, James and {Beck}, Ron and {Belicki}, Justin and {Biswas}, Rahul and {Blagorodnova}, Nadejda and {Bodewits}, Dennis and {Bolin}, Bryce and {Brinnel}, Valery and {Brooke}, Tim and {Bue}, Brian and {Bulla}, Mattia and {Burruss}, Rick and {Cenko}, S. Bradley and {Chang}, Chan-Kao and {Connolly}, Andrew and {Coughlin}, Michael and {Cromer}, John and {Cunningham}, Virginia and {De}, Kishalay and {Delacroix}, Alex and {Desai}, Vandana and {Duev}, Dmitry A. and {Eadie}, Gwendolyn and {Farnham}, Tony L. and {Feeney}, Michael and {Feindt}, Ulrich and {Flynn}, David and {Franckowiak}, Anna and {Frederick}, S. and {Fremling}, C. and {Gal-Yam}, Avishay and {Gezari}, Suvi and {Giomi}, Matteo and {Goldstein}, Daniel A. and {Golkhou}, V. Zach and {Goobar}, Ariel and {Groom}, Steven and {Hacopians}, Eugean and {Hale}, David and {Henning}, John and {Ho}, Anna Y.~Q. and {Hover}, David and {Howell}, Justin and {Hung}, Tiara and {Huppenkothen}, Daniela and {Imel}, David and {Ip}, Wing-Huen and {Ivezi{\'c}}, {\v{Z}}eljko and {Jackson}, Edward and {Jones}, Lynne and {Juric}, Mario and {Kasliwal}, Mansi M. and {Kaspi}, S. and {Kaye}, Stephen and {Kelley}, Michael S.~P. and {Kowalski}, Marek and {Kramer}, Emily and {Kupfer}, Thomas and {Landry}, Walter and {Laher}, Russ R. and {Lee}, Chien-De and {Lin}, Hsing Wen and {Lin}, Zhong-Yi and {Lunnan}, Ragnhild and {Giomi}, Matteo and {Mahabal}, Ashish and {Mao}, Peter and {Miller}, Adam A. and {Monkewitz}, Serge and {Murphy}, Patrick and {Ngeow}, Chow-Choong and {Nordin}, Jakob and {Nugent}, Peter and {Ofek}, Eran and {Patterson}, Maria T. and {Penprase}, Bryan and {Porter}, Michael and {Rauch}, Ludwig and {Rebbapragada}, Umaa and {Reiley}, Dan and {Rigault}, Mickael and {Rodriguez}, Hector and {van Roestel}, Jan and {Rusholme}, Ben and {van Santen}, Jakob and {Schulze}, S. and {Shupe}, David L. and {Singer}, Leo P. and {Soumagnac}, Maayane T. and {Stein}, Robert and {Surace}, Jason and {Sollerman}, Jesper and {Szkody}, Paula and {Taddia}, F. and {Terek}, Scott and {Van Sistine}, Angela and {van Velzen}, Sjoert and {Vestrand}, W. Thomas and {Walters}, Richard and {Ward}, Charlotte and {Ye}, Quan-Zhi and {Yu}, Po-Chieh and {Yan}, Lin and {Zolkower}, Jeffry},
        title = "{The Zwicky Transient Facility: System Overview, Performance, and First Results}",
      journal = {\pasp},
         year = 2019,
        month = jan,
       volume = {131},
       number = {995},
        pages = {018002},
          doi = {10.1088/1538-3873/aaecbe},
archivePrefix = {arXiv},
       eprint = {1902.01932},
 primaryClass = {astro-ph.IM},
       adsurl = {https://ui.adsabs.harvard.edu/abs/2019PASP..131a8002B}
}

@ARTICLE{Kuhn2019,
       author = {{Kuhn}, Michael A. and {Hillenbrand}, Lynne A. and {Sills}, Alison and {Feigelson}, Eric D. and {Getman}, Konstantin V.},
        title = "{Kinematics in Young Star Clusters and Associations with Gaia DR2}",
      journal = {\apj},
         year = 2019,
        month = jan,
       volume = {870},
       number = {1},
          eid = {32},
        pages = {32},
          doi = {10.3847/1538-4357/aaef8c},
archivePrefix = {arXiv},
       eprint = {1807.02115},
 primaryClass = {astro-ph.GA},
       adsurl = {https://ui.adsabs.harvard.edu/abs/2019ApJ...870...32K}
}

@ARTICLE{Ricker2015,
       author = {{Ricker}, George R. and {Winn}, Joshua N. and {Vanderspek}, Roland and {Latham}, David W. and {Bakos}, G{\'a}sp{\'a}r {\'A}. and {Bean}, Jacob L. and {Berta-Thompson}, Zachory K. and {Brown}, Timothy M. and {Buchhave}, Lars and {Butler}, Nathaniel R. and {Butler}, R. Paul and {Chaplin}, William J. and {Charbonneau}, David and {Christensen-Dalsgaard}, J{\o}rgen and {Clampin}, Mark and {Deming}, Drake and {Doty}, John and {De Lee}, Nathan and {Dressing}, Courtney and {Dunham}, Edward W. and {Endl}, Michael and {Fressin}, Francois and {Ge}, Jian and {Henning}, Thomas and {Holman}, Matthew J. and {Howard}, Andrew W. and {Ida}, Shigeru and {Jenkins}, Jon M. and {Jernigan}, Garrett and {Johnson}, John Asher and {Kaltenegger}, Lisa and {Kawai}, Nobuyuki and {Kjeldsen}, Hans and {Laughlin}, Gregory and {Levine}, Alan M. and {Lin}, Douglas and {Lissauer}, Jack J. and {MacQueen}, Phillip and {Marcy}, Geoffrey and {McCullough}, Peter R. and {Morton}, Timothy D. and {Narita}, Norio and {Paegert}, Martin and {Palle}, Enric and {Pepe}, Francesco and {Pepper}, Joshua and {Quirrenbach}, Andreas and {Rinehart}, Stephen A. and {Sasselov}, Dimitar and {Sato}, Bun'ei and {Seager}, Sara and {Sozzetti}, Alessandro and {Stassun}, Keivan G. and {Sullivan}, Peter and {Szentgyorgyi}, Andrew and {Torres}, Guillermo and {Udry}, Stephane and {Villasenor}, Joel},
        title = "{Transiting Exoplanet Survey Satellite (TESS)}",
      journal = {Journal of Astronomical Telescopes, Instruments, and Systems},
         year = 2015,
        month = jan,
       volume = {1},
          eid = {014003},
        pages = {014003},
          doi = {10.1117/1.JATIS.1.1.014003},
       adsurl = {https://ui.adsabs.harvard.edu/abs/2015JATIS...1a4003R}
}

@ARTICLE{Grudic2022,
       author = {{Grudi{\'c}}, Michael Y. and {Guszejnov}, D{\'a}vid and {Offner}, Stella S.~R. and {Rosen}, Anna L. and {Raju}, Aman N. and {Faucher-Gigu{\`e}re}, Claude-Andr{\'e} and {Hopkins}, Philip F.},
        title = "{The dynamics and outcome of star formation with jets, radiation, winds, and supernovae in concert}",
      journal = {\mnras},
         year = 2022,
        month = may,
       volume = {512},
       number = {1},
        pages = {216-232},
          doi = {10.1093/mnras/stac526},
archivePrefix = {arXiv},
       eprint = {2201.00882},
 primaryClass = {astro-ph.GA},
       adsurl = {https://ui.adsabs.harvard.edu/abs/2022MNRAS.512..216G}
}

@article{aigrainTestingRecoveryStellar2015,
  title = {Testing the Recovery of Stellar Rotation Signals from {{Kepler}} Light Curves Using a Blind Hare-and-Hounds Exercise},
  author = {Aigrain, S. and Llama, J. and Ceillier, T. and das Chagas, M. L. and Davenport, J. R. A. and Garc{\'i}a, R. A. and Hay, K. L. and Lanza, A. F. and McQuillan, A. and Mazeh, T. and {de Medeiros}, J. R. and Nielsen, M. B. and Reinhold, T.},
  year = {2015},
  month = may,
  journal = {Monthly Notices of the Royal Astronomical Society},
  volume = {450},
  number = {3},
  pages = {3211--3226},
  issn = {0035-8711, 1365-2966},
  doi = {10.1093/mnras/stv853},
  langid = {english}
}

@article{bellSelfconsistentAbsoluteIsochronal2015,
  title = {A Self-Consistent, Absolute Isochronal Age Scale for Young Moving Groups in the Solar Neighbourhood},
  author = {Bell, Cameron P. M. and Mamajek, Eric E. and Naylor, Tim},
  year = {2015},
  month = nov,
  journal = {Monthly Notices of the Royal Astronomical Society},
  volume = {454},
  number = {1},
  pages = {593--614},
  issn = {0035-8711, 1365-2966},
  doi = {10.1093/mnras/stv1981},
  langid = {english}
}

@article{curtisWhenStalledStars2020,
  title = {When {{Do Stalled Stars Resume Spinning Down}}? {{Advancing Gyrochronology}} with {{Ruprecht}} 147},
  shorttitle = {When {{Do Stalled Stars Resume Spinning Down}}?},
  author = {Curtis, Jason Lee and Ag{\"u}eros, Marcel A. and Matt, Sean P. and Covey, Kevin R. and Douglas, Stephanie T. and Angus, Ruth and Saar, Steven H. and Cody, Ann Marie and Vanderburg, Andrew and Law, Nicholas M. and Kraus, Adam L. and Latham, David W. and Baranec, Christoph and Riddle, Reed and Ziegler, Carl and Lund, Mikkel N. and Torres, Guillermo and Meibom, S{\o}ren and Aguirre, Victor Silva and Wright, Jason T.},
  year = {2020},
  month = nov,
  journal = {The Astrophysical Journal},
  volume = {904},
  number = {2},
  pages = {140},
  issn = {1538-4357},
  doi = {10.3847/1538-4357/abbf58}
}

@article{gagneTauAssociation602020,
  title = {The {$\mu$} {{Tau Association}}: {{A}} 60 {{Myr Old Coeval Group}} at 150 Pc from the {{Sun}}},
  shorttitle = {The {$\mu$} {{Tau Association}}},
  author = {Gagn{\'e}, Jonathan and David, Trevor J. and Mamajek, Eric E. and Mann, Andrew W. and Faherty, Jacqueline K. and B{\'e}dard, Antoine},
  year = {2020},
  month = nov,
  journal = {The Astrophysical Journal},
  volume = {903},
  number = {2},
  pages = {96},
  issn = {0004-637X, 1538-4357},
  doi = {10.3847/1538-4357/abb77e}
}

@article{kerrStarsPhotometricallyYoung2021,
  title = {Stars with {{Photometrically Young Gaia Luminosities Around}} the {{Solar System}} ({{SPYGLASS}}) {{I}}: {{Mapping Young Stellar Structures}} and Their {{Star Formation Histories}}},
  shorttitle = {Stars with {{Photometrically Young Gaia Luminosities Around}} the {{Solar System}} ({{SPYGLASS}}) {{I}}},
  author = {Kerr, Ronan and Rizzuto, Aaron C. and Kraus, Adam L. and Offner, Stella S. R.},
  year = {2021},
  month = may,
  journal = {arXiv:2105.09338 [astro-ph]},
  eprint = {2105.09338},
  eprinttype = {arxiv},
  primaryclass = {astro-ph},
  archiveprefix = {arXiv}
}

@article{mamajekImprovedAgeEstimation2008,
  title = {Improved {{Age Estimation}} for {{Solar}}-{{Type Dwarfs Using Activity}}-{{Rotation Diagnostics}}},
  author = {Mamajek, Eric E. and Hillenbrand, Lynne A.},
  year = {2008},
  month = nov,
  journal = {The Astrophysical Journal},
  volume = {687},
  number = {2},
  pages = {1264--1293},
  issn = {0004-637X, 1538-4357},
  doi = {10.1086/591785},
  langid = {english}
}

@article{mannZODIACALEXOPLANETSTIME2016,
  title = {{{ZODIACAL EXOPLANETS IN TIME}} ({{ZEIT}}). {{I}}. {{A NEPTUNE-SIZED PLANET ORBITING AN M4}}.5 {{DWARF IN THE HYADES STAR CLUSTER}}},
  author = {Mann, Andrew W. and Gaidos, Eric and Mace, Gregory N. and Johnson, Marshall C. and Bowler, Brendan P. and LaCourse, Daryll and Jacobs, Thomas L. and Vanderburg, Andrew and Kraus, Adam L. and Kaplan, Kyle F. and Jaffe, Daniel T.},
  year = {2016},
  month = feb,
  journal = {The Astrophysical Journal},
  volume = {818},
  number = {1},
  pages = {46},
  issn = {1538-4357},
  doi = {10.3847/0004-637X/818/1/46}
}

@article{newtonTESSHuntYoung2019,
  title = {{{{\emph{TESS}}}} {{Hunt}} for {{Young}} and {{Maturing Exoplanets}} ({{THYME}}): {{A Planet}} in the 45 {{Myr Tucana}}\textendash{{Horologium Association}}},
  shorttitle = {{{{\emph{TESS}}}} {{Hunt}} for {{Young}} and {{Maturing Exoplanets}} ({{THYME}})},
  author = {Newton, Elisabeth R. and Mann, Andrew W. and Tofflemire, Benjamin M. and Pearce, Logan and Rizzuto, Aaron C. and Vanderburg, Andrew and Martinez, Raquel A. and Wang, Jason J. and Ruffio, Jean-Baptiste and Kraus, Adam L. and Johnson, Marshall C. and Thao, Pa Chia and Wood, Mackenna L. and Rampalli, Rayna and Nielsen, Eric L. and Collins, Karen A. and Dragomir, Diana and Hellier, Coel and Anderson, D. R. and Barclay, Thomas and Brown, Carolyn and Feiden, Gregory and Hart, Rhodes and Isopi, Giovanni and Kielkopf, John F. and Mallia, Franco and Nelson, Peter and Rodriguez, Joseph E. and Stockdale, Chris and Waite, Ian A. and Wright, Duncan J. and Lissauer, Jack J. and Ricker, George R. and Vanderspek, Roland and Latham, David W. and Seager, S. and Winn, Joshua N. and Jenkins, Jon M. and Bouma, Luke G. and Burke, Christopher J. and Davies, Misty and Fausnaugh, Michael and Li, Jie and Morris, Robert L. and Mukai, Koji and Villase{\~n}or, Joel and Villeneuva, Steven and De Rosa, Robert J. and Macintosh, Bruce and Mengel, Matthew W. and Okumura, Jack and Wittenmyer, Robert A.},
  year = {2019},
  month = jul,
  journal = {The Astrophysical Journal},
  volume = {880},
  number = {1},
  pages = {L17},
  issn = {2041-8213},
  doi = {10.3847/2041-8213/ab2988}
}

@article{reinholdStellarRotationPeriods2020,
  title = {Stellar Rotation Periods from {{K2 Campaigns}} 0\textendash 18: {{Evidence}} for Rotation Period Bimodality and Simultaneous Variability Decrease},
  shorttitle = {Stellar Rotation Periods from {{K2 Campaigns}} 0\textendash 18},
  author = {Reinhold, Timo and Hekker, Saskia},
  year = {2020},
  month = mar,
  journal = {Astronomy \& Astrophysics},
  volume = {635},
  pages = {A43},
  issn = {0004-6361, 1432-0746},
  doi = {10.1051/0004-6361/201936887}
}

@article{skumanichTimeScalesCA1972,
  title = {Time {{Scales}} for {{CA II Emission Decay}}, {{Rotational Braking}}, and {{Lithium Depletion}}},
  author = {Skumanich, A.},
  year = {1972},
  month = feb,
  journal = {The Astrophysical Journal},
  volume = {171},
  pages = {565},
  issn = {0004-637X, 1538-4357},
  doi = {10.1086/151310},
  langid = {english}
}

@article{soderblomAgesStars2010,
  title = {The {{Ages}} of {{Stars}}},
  author = {Soderblom, David R.},
  year = {2010},
  month = aug,
  journal = {Annual Review of Astronomy and Astrophysics},
  volume = {48},
  number = {1},
  pages = {581--629},
  issn = {0066-4146, 1545-4282},
  doi = {10.1146/annurev-astro-081309-130806},
  langid = {english}
}

@article{Santos_2021,
doi = {10.3847/1538-4365/ac033f},
url = {https://dx.doi.org/10.3847/1538-4365/ac033f},
year = {2021},
month = {jul},
publisher = {The American Astronomical Society},
volume = {255},
number = {1},
pages = {17},
author = {A. R. G. Santos and S. N. Breton and S. Mathur and R. A. García},
title = {Surface Rotation and Photometric Activity for Kepler Targets. II. G and F Main-sequence Stars and Cool Subgiant Stars},
journal = {The Astrophysical Journal Supplement Series}
}

@article{scikit-learn,
  title={Scikit-learn: Machine Learning in {P}ython},
  author={Pedregosa, F. and Varoquaux, G. and Gramfort, A. and Michel, V.
          and Thirion, B. and Grisel, O. and Blondel, M. and Prettenhofer, P.
          and Weiss, R. and Dubourg, V. and Vanderplas, J. and Passos, A. and
          Cournapeau, D. and Brucher, M. and Perrot, M. and Duchesnay, E.},
  journal={Journal of Machine Learning Research},
  volume={12},
  pages={2825--2830},
  year={2011}
}

@ARTICLE{2016A&A...595A...1G,
       author = {{Gaia Collaboration} and {Prusti}, T. and {de Bruijne}, J.~H.~J. and {Brown}, A.~G.~A. and {Vallenari}, A. and {Babusiaux}, C. and {Bailer-Jones}, C.~A.~L. and {Bastian}, U. and {Biermann}, M. and {Evans}, D.~W. and {Eyer}, L. and {Jansen}, F. and {Jordi}, C. and {Klioner}, S.~A. and {Lammers}, U. and {Lindegren}, L. and {Luri}, X. and {Mignard}, F. and {Milligan}, D.~J. and {Panem}, C. and {Poinsignon}, V. and {Pourbaix}, D. and {Randich}, S. and {Sarri}, G. and {Sartoretti}, P. and {Siddiqui}, H.~I. and {Soubiran}, C. and {Valette}, V. and {van Leeuwen}, F. and {Walton}, N.~A. and {Aerts}, C. and {Arenou}, F. and {Cropper}, M. and {Drimmel}, R. and {H{\o}g}, E. and {Katz}, D. and {Lattanzi}, M.~G. and {O'Mullane}, W. and {Grebel}, E.~K. and {Holland}, A.~D. and {Huc}, C. and {Passot}, X. and {Bramante}, L. and {Cacciari}, C. and {Casta{\~n}eda}, J. and {Chaoul}, L. and {Cheek}, N. and {De Angeli}, F. and {Fabricius}, C. and {Guerra}, R. and {Hern{\'a}ndez}, J. and {Jean-Antoine-Piccolo}, A. and {Masana}, E. and {Messineo}, R. and {Mowlavi}, N. and {Nienartowicz}, K. and {Ord{\'o}{\~n}ez-Blanco}, D. and {Panuzzo}, P. and {Portell}, J. and {Richards}, P.~J. and {Riello}, M. and {Seabroke}, G.~M. and {Tanga}, P. and {Th{\'e}venin}, F. and {Torra}, J. and {Els}, S.~G. and {Gracia-Abril}, G. and {Comoretto}, G. and {Garcia-Reinaldos}, M. and {Lock}, T. and {Mercier}, E. and {Altmann}, M. and {Andrae}, R. and {Astraatmadja}, T.~L. and {Bellas-Velidis}, I. and {Benson}, K. and {Berthier}, J. and {Blomme}, R. and {Busso}, G. and {Carry}, B. and {Cellino}, A. and {Clementini}, G. and {Cowell}, S. and {Creevey}, O. and {Cuypers}, J. and {Davidson}, M. and {De Ridder}, J. and {de Torres}, A. and {Delchambre}, L. and {Dell'Oro}, A. and {Ducourant}, C. and {Fr{\'e}mat}, Y. and {Garc{\'\i}a-Torres}, M. and {Gosset}, E. and {Halbwachs}, J.-L. and {Hambly}, N.~C. and {Harrison}, D.~L. and {Hauser}, M. and {Hestroffer}, D. and {Hodgkin}, S.~T. and {Huckle}, H.~E. and {Hutton}, A. and {Jasniewicz}, G. and {Jordan}, S. and {Kontizas}, M. and {Korn}, A.~J. and {Lanzafame}, A.~C. and {Manteiga}, M. and {Moitinho}, A. and {Muinonen}, K. and {Osinde}, J. and {Pancino}, E. and {Pauwels}, T. and {Petit}, J.-M. and {Recio-Blanco}, A. and {Robin}, A.~C. and {Sarro}, L.~M. and {Siopis}, C. and {Smith}, M. and {Smith}, K.~W. and {Sozzetti}, A. and {Thuillot}, W. and {van Reeven}, W. and {Viala}, Y. and {Abbas}, U. and {Abreu Aramburu}, A. and {Accart}, S. and {Aguado}, J.~J. and {Allan}, P.~M. and {Allasia}, W. and {Altavilla}, G. and {{\'A}lvarez}, M.~A. and {Alves}, J. and {Anderson}, R.~I. and {Andrei}, A.~H. and {Anglada Varela}, E. and {Antiche}, E. and {Antoja}, T. and {Ant{\'o}n}, S. and {Arcay}, B. and {Atzei}, A. and {Ayache}, L. and {Bach}, N. and {Baker}, S.~G. and {Balaguer-N{\'u}{\~n}ez}, L. and {Barache}, C. and {Barata}, C. and {Barbier}, A. and {Barblan}, F. and {Baroni}, M. and {Barrado y Navascu{\'e}s}, D. and {Barros}, M. and {Barstow}, M.~A. and {Becciani}, U. and {Bellazzini}, M. and {Bellei}, G. and {Bello Garc{\'\i}a}, A. and {Belokurov}, V. and {Bendjoya}, P. and {Berihuete}, A. and {Bianchi}, L. and {Bienaym{\'e}}, O. and {Billebaud}, F. and {Blagorodnova}, N. and {Blanco-Cuaresma}, S. and {Boch}, T. and {Bombrun}, A. and {Borrachero}, R. and {Bouquillon}, S. and {Bourda}, G. and {Bouy}, H. and {Bragaglia}, A. and {Breddels}, M.~A. and {Brouillet}, N. and {Br{\"u}semeister}, T. and {Bucciarelli}, B. and {Budnik}, F. and {Burgess}, P. and {Burgon}, R. and {Burlacu}, A. and {Busonero}, D. and {Buzzi}, R. and {Caffau}, E. and {Cambras}, J. and {Campbell}, H. and {Cancelliere}, R. and {Cantat-Gaudin}, T. and {Carlucci}, T. and {Carrasco}, J.~M. and {Castellani}, M. and {Charlot}, P. and {Charnas}, J. and {Charvet}, P. and {Chassat}, F. and {Chiavassa}, A. and {Clotet}, M. and {Cocozza}, G. and {Collins}, R.~S. and {Collins}, P. and {Costigan}, G.},
        title = "{The Gaia mission}",
      journal = {\aap},
         year = 2016,
        month = nov,
       volume = {595},
          eid = {A1},
        pages = {A1},
          doi = {10.1051/0004-6361/201629272},
archivePrefix = {arXiv},
       eprint = {1609.04153},
 primaryClass = {astro-ph.IM},
       adsurl = {https://ui.adsabs.harvard.edu/abs/2016A&A...595A...1G}
}

@ARTICLE{2023A&A...674A...1G,
       author = {{Gaia Collaboration} and {Vallenari}, A. and {Brown}, A.~G.~A. and {Prusti}, T. and {de Bruijne}, J.~H.~J. and {Arenou}, F. and {Babusiaux}, C. and {Biermann}, M. and {Creevey}, O.~L. and {Ducourant}, C. and {Evans}, D.~W. and {Eyer}, L. and {Guerra}, R. and {Hutton}, A. and {Jordi}, C. and {Klioner}, S.~A. and {Lammers}, U.~L. and {Lindegren}, L. and {Luri}, X. and {Mignard}, F. and {Panem}, C. and {Pourbaix}, D. and {Randich}, S. and {Sartoretti}, P. and {Soubiran}, C. and {Tanga}, P. and {Walton}, N.~A. and {Bailer-Jones}, C.~A.~L. and {Bastian}, U. and {Drimmel}, R. and {Jansen}, F. and {Katz}, D. and {Lattanzi}, M.~G. and {van Leeuwen}, F. and {Bakker}, J. and {Cacciari}, C. and {Casta{\~n}eda}, J. and {De Angeli}, F. and {Fabricius}, C. and {Fouesneau}, M. and {Fr{\'e}mat}, Y. and {Galluccio}, L. and {Guerrier}, A. and {Heiter}, U. and {Masana}, E. and {Messineo}, R. and {Mowlavi}, N. and {Nicolas}, C. and {Nienartowicz}, K. and {Pailler}, F. and {Panuzzo}, P. and {Riclet}, F. and {Roux}, W. and {Seabroke}, G.~M. and {Sordo}, R. and {Th{\'e}venin}, F. and {Gracia-Abril}, G. and {Portell}, J. and {Teyssier}, D. and {Altmann}, M. and {Andrae}, R. and {Audard}, M. and {Bellas-Velidis}, I. and {Benson}, K. and {Berthier}, J. and {Blomme}, R. and {Burgess}, P.~W. and {Busonero}, D. and {Busso}, G. and {C{\'a}novas}, H. and {Carry}, B. and {Cellino}, A. and {Cheek}, N. and {Clementini}, G. and {Damerdji}, Y. and {Davidson}, M. and {de Teodoro}, P. and {Nu{\~n}ez Campos}, M. and {Delchambre}, L. and {Dell'Oro}, A. and {Esquej}, P. and {Fern{\'a}ndez-Hern{\'a}ndez}, J. and {Fraile}, E. and {Garabato}, D. and {Garc{\'\i}a-Lario}, P. and {Gosset}, E. and {Haigron}, R. and {Halbwachs}, J.-L. and {Hambly}, N.~C. and {Harrison}, D.~L. and {Hern{\'a}ndez}, J. and {Hestroffer}, D. and {Hodgkin}, S.~T. and {Holl}, B. and {Jan{\ss}en}, K. and {Jevardat de Fombelle}, G. and {Jordan}, S. and {Krone-Martins}, A. and {Lanzafame}, A.~C. and {L{\"o}ffler}, W. and {Marchal}, O. and {Marrese}, P.~M. and {Moitinho}, A. and {Muinonen}, K. and {Osborne}, P. and {Pancino}, E. and {Pauwels}, T. and {Recio-Blanco}, A. and {Reyl{\'e}}, C. and {Riello}, M. and {Rimoldini}, L. and {Roegiers}, T. and {Rybizki}, J. and {Sarro}, L.~M. and {Siopis}, C. and {Smith}, M. and {Sozzetti}, A. and {Utrilla}, E. and {van Leeuwen}, M. and {Abbas}, U. and {{\'A}brah{\'a}m}, P. and {Abreu Aramburu}, A. and {Aerts}, C. and {Aguado}, J.~J. and {Ajaj}, M. and {Aldea-Montero}, F. and {Altavilla}, G. and {{\'A}lvarez}, M.~A. and {Alves}, J. and {Anders}, F. and {Anderson}, R.~I. and {Anglada Varela}, E. and {Antoja}, T. and {Baines}, D. and {Baker}, S.~G. and {Balaguer-N{\'u}{\~n}ez}, L. and {Balbinot}, E. and {Balog}, Z. and {Barache}, C. and {Barbato}, D. and {Barros}, M. and {Barstow}, M.~A. and {Bartolom{\'e}}, S. and {Bassilana}, J.-L. and {Bauchet}, N. and {Becciani}, U. and {Bellazzini}, M. and {Berihuete}, A. and {Bernet}, M. and {Bertone}, S. and {Bianchi}, L. and {Binnenfeld}, A. and {Blanco-Cuaresma}, S. and {Blazere}, A. and {Boch}, T. and {Bombrun}, A. and {Bossini}, D. and {Bouquillon}, S. and {Bragaglia}, A. and {Bramante}, L. and {Breedt}, E. and {Bressan}, A. and {Brouillet}, N. and {Brugaletta}, E. and {Bucciarelli}, B. and {Burlacu}, A. and {Butkevich}, A.~G. and {Buzzi}, R. and {Caffau}, E. and {Cancelliere}, R. and {Cantat-Gaudin}, T. and {Carballo}, R. and {Carlucci}, T. and {Carnerero}, M.~I. and {Carrasco}, J.~M. and {Casamiquela}, L. and {Castellani}, M. and {Castro-Ginard}, A. and {Chaoul}, L. and {Charlot}, P. and {Chemin}, L. and {Chiaramida}, V. and {Chiavassa}, A. and {Chornay}, N. and {Comoretto}, G. and {Contursi}, G. and {Cooper}, W.~J. and {Cornez}, T. and {Cowell}, S. and {Crifo}, F. and {Cropper}, M. and {Crosta}, M. and {Crowley}, C. and {Dafonte}, C. and {Dapergolas}, A. and {David}, M. and {David}, P. and {de Laverny}, P. and {De Luise}, F. and {De March}, R.},
        title = "{Gaia Data Release 3. Summary of the content and survey properties}",
      journal = {\aap},
         year = 2023,
        month = jun,
       volume = {674},
          eid = {A1},
        pages = {A1},
          doi = {10.1051/0004-6361/202243940},
archivePrefix = {arXiv},
       eprint = {2208.00211},
 primaryClass = {astro-ph.GA},
       adsurl = {https://ui.adsabs.harvard.edu/abs/2023A&A...674A...1G}
}

@misc{reback2020pandas,
    author       = {The pandas development team},
    title        = {pandas-dev/pandas: Pandas},
    month        = feb,
    year         = 2020,
    publisher    = {Zenodo},
    version      = {latest},
    doi          = {10.5281/zenodo.3509134},
    url          = {https://doi.org/10.5281/zenodo.3509134}
}

@InProceedings{mckinney-proc-scipy-2010,
  author    = { {W}es {M}c{K}inney },
  title     = { {D}ata {S}tructures for {S}tatistical {C}omputing in {P}ython },
  booktitle = { {P}roceedings of the 9th {P}ython in {S}cience {C}onference },
  pages     = { 56 - 61 },
  year      = { 2010 },
  editor    = { {S}t\'efan van der {W}alt and {J}arrod {M}illman },
  doi       = { 10.25080/Majora-92bf1922-00a }
}

@misc{https://doi.org/10.17909/0cp4-2j79,
doi = {10.17909/0CP4-2J79},
url = {http://archive.stsci.edu/doi/resolve/resolve.html?doi=10.17909/0cp4-2j79},
author = {{TESS Team}},
title = {TESS Calibrated Full Frame Images: All Sectors},
publisher = {STScI/MAST},
year = {2022}
}

@ARTICLE{2026arXiv260215695G,
       author = {{Gagn{\'e}}, Jonathan and {Moranta}, Leslie and {Faherty}, Jacqueline K. and {Curtis}, Jason Lee and {Bickle}, Thomas P. and {Couture}, Dominic and {Chiasson David}, Am{\'e}lie and {Christie}, Katie and {Lambier}, Samantha and {Leclerc}, Elise and {Poliquin}, Livia and {Belzile}, Danika and {Mamajek}, Eric E.},
        title = "{The Montreal Open Clusters and Associations (MOCA) Database: A Census of Nearby Associations, Open Clusters, and Young Substellar Objects within 500 pc of the Sun}",
      journal = {arXiv e-prints},
         year = 2026,
        month = feb,
          eid = {arXiv:2602.15695},
        pages = {arXiv:2602.15695},
          doi = {10.48550/arXiv.2602.15695},
archivePrefix = {arXiv},
       eprint = {2602.15695},
 primaryClass = {astro-ph.SR},
       adsurl = {https://ui.adsabs.harvard.edu/abs/2026arXiv260215695G}
}

@ARTICLE{2022ApJ...927..219C,
       author = {{Claytor}, Zachary R. and {van Saders}, Jennifer L. and {Llama}, Joe and {Sadowski}, Peter and {Quach}, Brandon and {Avallone}, Ellis A.},
        title = "{Recovery of TESS Stellar Rotation Periods Using Deep Learning}",
      journal = {\apj},
         year = 2022,
        month = mar,
       volume = {927},
       number = {2},
          eid = {219},
        pages = {219},
          doi = {10.3847/1538-4357/ac498f},
archivePrefix = {arXiv},
       eprint = {2104.14566},
 primaryClass = {astro-ph.SR},
       adsurl = {https://ui.adsabs.harvard.edu/abs/2022ApJ...927..219C}
}

@ARTICLE{2022ApJ...937...94M,
       author = {{Masuda}, Kento},
        title = "{Detectability of Rotational Modulation in Kepler Sun-like Stars as a Function of Age}",
      journal = {\apj},
         year = 2022,
        month = oct,
       volume = {937},
       number = {2},
          eid = {94},
        pages = {94},
          doi = {10.3847/1538-4357/ac8d58},
archivePrefix = {arXiv},
       eprint = {2209.03279},
 primaryClass = {astro-ph.SR},
       adsurl = {https://ui.adsabs.harvard.edu/abs/2022ApJ...937...94M}
}

@ARTICLE{2023ApJS..268...30L,
       author = {{Long}, Liu and {Bi}, Shaolan and {Zhang}, Jinghua and {Zhang}, Xianfei and {Zhang}, Liyun and {Ge}, Zhishuai and {Li}, Tanda and {Chen}, Xunzhou and {Li}, YaGuang and {Ye}, LiFei and {Sun}, TianCheng and {Zhou}, JianZhao},
        title = "{Investigating 16 Open Clusters in the Kepler/K2-Gaia DR3 Field. I. Membership, Binary Systems, and Rotation}",
      journal = {\apjs},
         year = 2023,
        month = sep,
       volume = {268},
       number = {1},
          eid = {30},
        pages = {30},
          doi = {10.3847/1538-4365/ace5af},
archivePrefix = {arXiv},
       eprint = {2307.06596},
 primaryClass = {astro-ph.GA},
       adsurl = {https://ui.adsabs.harvard.edu/abs/2023ApJS..268...30L}
}

@ARTICLE{2026arXiv260905179A,
       author = {{Alves}, Jo{\~a}o and {Meingast}, Stefan and {Rottensteiner}, Alena},
        title = "{The dispersal law of young star clusters: free expansion -- A Gaia/eROSITA census of Orion and Sco--Cen}",
      journal = {arXiv e-prints},
         year = 2026,
        month = sep,
          eid = {arXiv:2609.05179},
        pages = {arXiv:2609.05179},
          doi = {10.48550/arXiv.2609.05179},
archivePrefix = {arXiv},
       eprint = {2609.05179},
 primaryClass = {astro-ph.GA},
       adsurl = {https://ui.adsabs.harvard.edu/abs/2026arXiv260905179A}
}

@ARTICLE{2024A&A...690A..16R,
       author = {{Rottensteiner}, Alena and {Meingast}, Stefan},
        title = "{An empirical isochrone archive for nearby open clusters}",
      journal = {\aap},
         year = 2024,
        month = oct,
       volume = {690},
          eid = {A16},
        pages = {A16},
          doi = {10.1051/0004-6361/202347701},
archivePrefix = {arXiv},
       eprint = {2406.06691},
 primaryClass = {astro-ph.GA},
       adsurl = {https://ui.adsabs.harvard.edu/abs/2024A&A...690A..16R}
}

@ARTICLE{2025ApJ...993..144A,
       author = {{Ag{\"u}eros}, M.~A. and {Curtis}, J.~L. and {N{\'u}{\~n}ez}, A. and {Burhenne}, C. and {Rothstein}, P. and {Shaham}, B.~J. and {Singh}, K. and {Bergeron}, P. and {Kilic}, M. and {Covey}, K.~R. and {Douglas}, S.~T.},
        title = "{Crowning the Queen: Membership, Age, Rotation, and Activity for the Open Cluster Coma Berenices}",
      journal = {\apj},
         year = 2025,
        month = nov,
       volume = {993},
       number = {1},
          eid = {144},
        pages = {144},
          doi = {10.3847/1538-4357/ae03a3},
archivePrefix = {arXiv},
       eprint = {2509.03461},
 primaryClass = {astro-ph.SR},
       adsurl = {https://ui.adsabs.harvard.edu/abs/2025ApJ...993..144A}
}

@ARTICLE{2023ApJS..267....8A,
       author = {{Andrae}, Ren{\'e} and {Rix}, Hans-Walter and {Chandra}, Vedant},
        title = "{Robust Data-driven Metallicities for 175 Million Stars from Gaia XP Spectra}",
      journal = {\apjs},
         year = 2023,
        month = jul,
       volume = {267},
       number = {1},
          eid = {8},
        pages = {8},
          doi = {10.3847/1538-4365/acd53e},
archivePrefix = {arXiv},
       eprint = {2302.02611},
 primaryClass = {astro-ph.SR},
       adsurl = {https://ui.adsabs.harvard.edu/abs/2023ApJS..267....8A}
}

@ARTICLE{2012A&A...539A.143N,
       author = {{Nieva}, M.-F. and {Przybilla}, N.},
        title = "{Present-day cosmic abundances. A comprehensive study of nearby early B-type stars and implications for stellar and Galactic evolution and interstellar dust models}",
      journal = {\aap},
         year = 2012,
        month = mar,
       volume = {539},
          eid = {A143},
        pages = {A143},
          doi = {10.1051/0004-6361/201118158},
archivePrefix = {arXiv},
       eprint = {1203.5787},
 primaryClass = {astro-ph.SR},
       adsurl = {https://ui.adsabs.harvard.edu/abs/2012A&A...539A.143N}
}

@ARTICLE{2008A&A...480..889S,
       author = {{Santos}, N.~C. and {Melo}, C. and {James}, D.~J. and {Gameiro}, J.~F. and {Bouvier}, J. and {Gomes}, J.~I.},
        title = "{Chemical abundances in six nearby star-forming regions. Implications for galactic evolution and planet searches around very young stars}",
      journal = {\aap},
         year = 2008,
        month = mar,
       volume = {480},
       number = {3},
        pages = {889-897},
          doi = {10.1051/0004-6361:20079083},
archivePrefix = {arXiv},
       eprint = {0801.2529},
 primaryClass = {astro-ph},
       adsurl = {https://ui.adsabs.harvard.edu/abs/2008A&A...480..889S}
}

@ARTICLE{2009A&A...501..973D,
       author = {{D'Orazi}, V. and {Randich}, S. and {Flaccomio}, E. and {Palla}, F. and {Sacco}, G.~G. and {Pallavicini}, R.},
        title = "{Metallicity of low-mass stars in Orion}",
      journal = {\aap},
         year = 2009,
        month = jul,
       volume = {501},
       number = {3},
        pages = {973-983},
          doi = {10.1051/0004-6361/200811241},
archivePrefix = {arXiv},
       eprint = {0905.1840},
 primaryClass = {astro-ph.SR},
       adsurl = {https://ui.adsabs.harvard.edu/abs/2009A&A...501..973D}
}

@ARTICLE{2011A&A...526A.103D,
       author = {{D'Orazi}, V. and {Biazzo}, K. and {Randich}, S.},
        title = "{Chemical composition of the Taurus-Auriga association}",
      journal = {\aap},
         year = 2011,
        month = feb,
       volume = {526},
          eid = {A103},
        pages = {A103},
          doi = {10.1051/0004-6361/201015616},
archivePrefix = {arXiv},
       eprint = {1012.0848},
 primaryClass = {astro-ph.SR},
       adsurl = {https://ui.adsabs.harvard.edu/abs/2011A&A...526A.103D}
}

@ARTICLE{2024A&A...688A...1C,
       author = {{Castro-Ginard}, Alfred and {Penoyre}, Zephyr and {Casey}, Andrew R. and {Brown}, Anthony G.~A. and {Belokurov}, Vasily and {Cantat-Gaudin}, Tristan and {Drimmel}, Ronald and {Fouesneau}, Morgan and {Khanna}, Shourya and {Kurbatov}, Evgeny P. and {Price-Whelan}, Adrian M. and {Rix}, Hans-Walter and {Smart}, Richard L.},
        title = "{Gaia DR3 detectability of unresolved binary systems}",
      journal = {\aap},
         year = 2024,
        month = aug,
       volume = {688},
          eid = {A1},
        pages = {A1},
          doi = {10.1051/0004-6361/202450172},
archivePrefix = {arXiv},
       eprint = {2404.14127},
 primaryClass = {astro-ph.GA},
       adsurl = {https://ui.adsabs.harvard.edu/abs/2024A&A...688A...1C}
}

@ARTICLE{1995NIMPA.362..487D,
       author = {{D'Agostini}, G.},
        title = "{A multidimensional unfolding method based on Bayes' theorem}",
      journal = {Nuclear Instruments and Methods in Physics Research A},
         year = 1995,
        month = feb,
       volume = {362},
       number = {2},
        pages = {487-498},
          doi = {10.1016/0168-9002(95)00274-X},
       adsurl = {https://ui.adsabs.harvard.edu/abs/1995NIMPA.362..487D}
}

@ARTICLE{2010arXiv1010.0632D,
       author = {{D'Agostini}, G.},
        title = "{Improved iterative Bayesian unfolding}",
      journal = {arXiv e-prints},
         year = 2010,
        month = oct,
          eid = {arXiv:1010.0632},
        pages = {arXiv:1010.0632},
          doi = {10.48550/arXiv.1010.0632},
archivePrefix = {arXiv},
       eprint = {1010.0632},
 primaryClass = {physics.data-an},
       adsurl = {https://ui.adsabs.harvard.edu/abs/2010arXiv1010.0632D}
}

@ARTICLE{2021JOSS....6.3001B,
       author = {{Buchner}, Johannes},
        title = "{UltraNest - a robust, general purpose Bayesian inference engine}",
      journal = {The Journal of Open Source Software},
         year = 2021,
        month = apr,
       volume = {6},
       number = {60},
          eid = {3001},
        pages = {3001},
          doi = {10.21105/joss.03001},
archivePrefix = {arXiv},
       eprint = {2101.09604},
 primaryClass = {stat.CO},
       adsurl = {https://ui.adsabs.harvard.edu/abs/2021JOSS....6.3001B}
}

@ARTICLE{2020MNRAS.498.5284B,
       author = {{Baronchelli}, L. and {Nandra}, K. and {Buchner}, J.},
        title = "{Relativistic accretion disc reflection in AGN X-ray spectra at z = 0.5-4: a study of four Chandra Deep Fields}",
      journal = {\mnras},
         year = 2020,
        month = nov,
       volume = {498},
       number = {4},
        pages = {5284-5298},
          doi = {10.1093/mnras/staa2684},
archivePrefix = {arXiv},
       eprint = {2008.11761},
 primaryClass = {astro-ph.HE},
       adsurl = {https://ui.adsabs.harvard.edu/abs/2020MNRAS.498.5284B}
}

@ARTICLE{2026MNRAS.551g1557H,
       author = {{Hughes}, Alexander and {Gillen}, Edward and {Battley}, Matthew and {Chahal}, Deepak and {Caccherano}, Beatrice and {Anderson}, David and {Apergis}, Ioannis and {Bayliss}, Daniel and {Burleigh}, Matthew and {Fern{\'a}ndez Fern{\'a}ndez}, Jorge and {Goad}, Michael and {Harvey}, George and {Jenkins}, James S. and {Kendall}, Alicia and {McCormac}, James and {Moyano}, Jose and {Ramsay}, Gavin and {Saha}, Suman and {Vines}, Jose and {West}, Richard G. and {Wheatley}, Peter J.},
        title = "{NGTS clusters survey - VI. Stellar rotation in seven young open clusters within the PLATO LOPS2 field}",
      journal = {\mnras},
         year = 2026,
        month = sep,
       volume = {551},
       number = {3},
          eid = {stag1557},
        pages = {stag1557},
          doi = {10.1093/mnras/stag1557},
archivePrefix = {arXiv},
       eprint = {2608.27170},
 primaryClass = {astro-ph.SR},
       adsurl = {https://ui.adsabs.harvard.edu/abs/2026MNRAS.551g1557H}
}

@software{2024zndo..10463641F,
       author = {{Foreman-Mackey}, Daniel and {Yu}, Weixiang and {Yadav}, Sachin and {Reynolds Becker}, McCoy and {Caplar}, Neven and {Huppenkothen}, Daniela and {Killestein}, Thomas and {Tronsgaard}, Ren{\'e} and {Rashid}, Theo and {Schmerler}, Steve},
        title = "{dfm/tinygp: The tiniest of Gaussian Process libraries}",
         year = 2024,
        month = jan,
          eid = {10.5281/zenodo.10463641},
          doi = {10.5281/zenodo.10463641},
      version = {v0.3.0},
    publisher = {Zenodo},
       adsurl = {https://ui.adsabs.harvard.edu/abs/2024zndo..10463641F}
}

@ARTICLE{2023A&A...674A..27A,
       author = {{Andrae}, R. and {Fouesneau}, M. and {Sordo}, R. and {Bailer-Jones}, C.~A.~L. and {Dharmawardena}, T.~E. and {Rybizki}, J. and {De Angeli}, F. and {Lindstr{\o}m}, H.~E.~P. and {Marshall}, D.~J. and {Drimmel}, R. and {Korn}, A.~J. and {Soubiran}, C. and {Brouillet}, N. and {Casamiquela}, L. and {Rix}, H.-W. and {Abreu Aramburu}, A. and {{\'A}lvarez}, M.~A. and {Bakker}, J. and {Bellas-Velidis}, I. and {Bijaoui}, A. and {Brugaletta}, E. and {Burlacu}, A. and {Carballo}, R. and {Chaoul}, L. and {Chiavassa}, A. and {Contursi}, G. and {Cooper}, W.~J. and {Creevey}, O.~L. and {Dafonte}, C. and {Dapergolas}, A. and {de Laverny}, P. and {Delchambre}, L. and {Demouchy}, C. and {Edvardsson}, B. and {Fr{\'e}mat}, Y. and {Garabato}, D. and {Garc{\'\i}a-Lario}, P. and {Garc{\'\i}a-Torres}, M. and {Gavel}, A. and {Gomez}, A. and {Gonz{\'a}lez-Santamar{\'\i}a}, I. and {Hatzidimitriou}, D. and {Heiter}, U. and {Jean-Antoine Piccolo}, A. and {Kontizas}, M. and {Kordopatis}, G. and {Lanzafame}, A.~C. and {Lebreton}, Y. and {Licata}, E.~L. and {Livanou}, E. and {Lobel}, A. and {Lorca}, A. and {Magdaleno Romeo}, A. and {Manteiga}, M. and {Marocco}, F. and {Mary}, N. and {Nicolas}, C. and {Ordenovic}, C. and {Pailler}, F. and {Palicio}, P.~A. and {Pallas-Quintela}, L. and {Panem}, C. and {Pichon}, B. and {Poggio}, E. and {Recio-Blanco}, A. and {Riclet}, F. and {Robin}, C. and {Santove{\~n}a}, R. and {Sarro}, L.~M. and {Schultheis}, M.~S. and {Segol}, M. and {Silvelo}, A. and {Slezak}, I. and {Smart}, R.~L. and {S{\"u}veges}, M. and {Th{\'e}venin}, F. and {Torralba Elipe}, G. and {Ulla}, A. and {Utrilla}, E. and {Vallenari}, A. and {van Dillen}, E. and {Zhao}, H. and {Zorec}, J.},
        title = "{Gaia Data Release 3. Analysis of the Gaia BP/RP spectra using the General Stellar Parameterizer from Photometry}",
      journal = {\aap},
         year = 2023,
        month = jun,
       volume = {674},
          eid = {A27},
        pages = {A27},
          doi = {10.1051/0004-6361/202243462},
archivePrefix = {arXiv},
       eprint = {2206.06138},
 primaryClass = {astro-ph.SR},
       adsurl = {https://ui.adsabs.harvard.edu/abs/2023A&A...674A..27A}
}

@ARTICLE{2020Natur.586..528W,
       author = {{Winter}, Andrew J. and {Kruijssen}, J.~M. Diederik and {Longmore}, Steven N. and {Chevance}, M{\'e}lanie},
        title = "{Stellar clustering shapes the architecture of planetary systems}",
      journal = {\nat},
         year = 2020,
        month = oct,
       volume = {586},
       number = {7830},
        pages = {528-532},
          doi = {10.1038/s41586-020-2800-0},
archivePrefix = {arXiv},
       eprint = {2010.10531},
 primaryClass = {astro-ph.EP},
       adsurl = {https://ui.adsabs.harvard.edu/abs/2020Natur.586..528W}
}

@ARTICLE{2019ApJ...884L..42K,
       author = {{Kamdar}, Harshil and {Conroy}, Charlie and {Ting}, Yuan-Sen and {Bonaca}, Ana and {Smith}, Martin C. and {Brown}, Anthony G.~A.},
        title = "{Stars that Move Together Were Born Together}",
      journal = {\apjl},
         year = 2019,
        month = oct,
       volume = {884},
       number = {2},
          eid = {L42},
        pages = {L42},
          doi = {10.3847/2041-8213/ab4997},
archivePrefix = {arXiv},
       eprint = {1904.02159},
 primaryClass = {astro-ph.GA},
       adsurl = {https://ui.adsabs.harvard.edu/abs/2019ApJ...884L..42K}
}

@ARTICLE{2010ApJ...713..166B,
       author = {{Bland-Hawthorn}, Joss and {Krumholz}, Mark R. and {Freeman}, Ken},
        title = "{The Long-term Evolution of the Galactic Disk Traced by Dissolving Star Clusters}",
      journal = {\apj},
         year = 2010,
        month = apr,
       volume = {713},
       number = {1},
        pages = {166-179},
          doi = {10.1088/0004-637X/713/1/166},
archivePrefix = {arXiv},
       eprint = {1002.4357},
 primaryClass = {astro-ph.GA},
       adsurl = {https://ui.adsabs.harvard.edu/abs/2010ApJ...713..166B}
}

@ARTICLE{2003ARA&A..41...57L,
       author = {{Lada}, Charles J. and {Lada}, Elizabeth A.},
        title = "{Embedded Clusters in Molecular Clouds}",
      journal = {\araa},
         year = 2003,
        month = jan,
       volume = {41},
        pages = {57-115},
          doi = {10.1146/annurev.astro.41.011802.094844},
archivePrefix = {arXiv},
       eprint = {astro-ph/0301540},
 primaryClass = {astro-ph},
       adsurl = {https://ui.adsabs.harvard.edu/abs/2003ARA&A..41...57L}
}

@ARTICLE{2017AJ....154..250L,
       author = {{Lurie}, John C. and {Vyhmeister}, Karl and {Hawley}, Suzanne L. and {Adilia}, Jamel and {Chen}, Andrea and {Davenport}, James R.~A. and {Juri{\'c}}, Mario and {Puig-Holzman}, Michael and {Weisenburger}, Kolby L.},
        title = "{Tidal Synchronization and Differential Rotation of Kepler Eclipsing Binaries}",
      journal = {\aj},
         year = 2017,
        month = dec,
       volume = {154},
       number = {6},
          eid = {250},
        pages = {250},
          doi = {10.3847/1538-3881/aa974d},
archivePrefix = {arXiv},
       eprint = {1710.07339},
 primaryClass = {astro-ph.SR},
       adsurl = {https://ui.adsabs.harvard.edu/abs/2017AJ....154..250L}
}

@ARTICLE{2016AJ....151...68K,
       author = {{Kirk}, Brian and {Conroy}, Kyle and {Pr{\v{s}}a}, Andrej and {Abdul-Masih}, Michael and {Kochoska}, Angela and {Matijevi{\v{c}}}, Gal and {Hambleton}, Kelly and {Barclay}, Thomas and {Bloemen}, Steven and {Boyajian}, Tabetha and {Doyle}, Laurance R. and {Fulton}, B.~J. and {Hoekstra}, Abe Johannes and {Jek}, Kian and {Kane}, Stephen R. and {Kostov}, Veselin and {Latham}, David and {Mazeh}, Tsevi and {Orosz}, Jerome A. and {Pepper}, Joshua and {Quarles}, Billy and {Ragozzine}, Darin and {Shporer}, Avi and {Southworth}, John and {Stassun}, Keivan and {Thompson}, Susan E. and {Welsh}, William F. and {Agol}, Eric and {Derekas}, Aliz and {Devor}, Jonathan and {Fischer}, Debra and {Green}, Gregory and {Gropp}, Jeff and {Jacobs}, Tom and {Johnston}, Cole and {LaCourse}, Daryll Matthew and {Saetre}, Kristian and {Schwengeler}, Hans and {Toczyski}, Jacek and {Werner}, Griffin and {Garrett}, Matthew and {Gore}, Joanna and {Martinez}, Arturo O. and {Spitzer}, Isaac and {Stevick}, Justin and {Thomadis}, Pantelis C. and {Vrijmoet}, Eliot Halley and {Yenawine}, Mitchell and {Batalha}, Natalie and {Borucki}, William},
        title = "{Kepler Eclipsing Binary Stars. VII. The Catalog of Eclipsing Binaries Found in the Entire Kepler Data Set}",
      journal = {\aj},
         year = 2016,
        month = mar,
       volume = {151},
       number = {3},
          eid = {68},
        pages = {68},
          doi = {10.3847/0004-6256/151/3/68},
archivePrefix = {arXiv},
       eprint = {1512.08830},
 primaryClass = {astro-ph.SR},
       adsurl = {https://ui.adsabs.harvard.edu/abs/2016AJ....151...68K}
}

@ARTICLE{2025A&A...693A.305A,
       author = {{Almeida}, Duarte and {Moitinho}, Andr{\'e} and {Moreira}, Sandro},
        title = "{Open cluster dissolution rate and the initial cluster mass function in the solar neighbourhood: Modelling the age and mass distributions of clusters observed by Gaia}",
      journal = {\aap},
         year = 2025,
        month = jan,
       volume = {693},
          eid = {A305},
        pages = {A305},
          doi = {10.1051/0004-6361/202451853},
archivePrefix = {arXiv},
       eprint = {2412.19204},
 primaryClass = {astro-ph.GA},
       adsurl = {https://ui.adsabs.harvard.edu/abs/2025A&A...693A.305A}
}

@ARTICLE{2026A&A...706A.341H,
       author = {{Hunt}, Emily L. and {Cantat-Gaudin}, Tristan and {Anders}, Friedrich and {Malhotra}, Sagar and {Spina}, Lorenzo and {Castro-Ginard}, Alfred and {Cavallo}, Lorenzo},
        title = "{The selection function of the Gaia DR3 open cluster census}",
      journal = {\aap},
         year = 2026,
        month = feb,
       volume = {706},
          eid = {A341},
        pages = {A341},
          doi = {10.1051/0004-6361/202557781},
archivePrefix = {arXiv},
       eprint = {2510.18343},
 primaryClass = {astro-ph.GA},
       adsurl = {https://ui.adsabs.harvard.edu/abs/2026A&A...706A.341H}
}

@ARTICLE{2024A&A...683A..10D,
       author = {{Della Croce}, A. and {Dalessandro}, E. and {Livernois}, A. and {Vesperini}, E.},
        title = "{Young, wild, and free: The early expansion of star clusters}",
      journal = {\aap},
         year = 2024,
        month = mar,
       volume = {683},
          eid = {A10},
        pages = {A10},
          doi = {10.1051/0004-6361/202347420},
archivePrefix = {arXiv},
       eprint = {2312.02263},
 primaryClass = {astro-ph.GA},
       adsurl = {https://ui.adsabs.harvard.edu/abs/2024A&A...683A..10D}
}

@ARTICLE{2021A&A...645L...2A,
       author = {{Anders}, Friedrich and {Cantat-Gaudin}, Tristan and {Quadrino-Lodoso}, Irene and {Gieles}, Mark and {Jordi}, Carme and {Castro-Ginard}, Alfred and {Balaguer-N{\'u}{\~n}ez}, Lola},
        title = "{The star cluster age function in the Galactic disc with Gaia DR2. Fewer old clusters and a low cluster formation efficiency}",
      journal = {\aap},
         year = 2021,
        month = jan,
       volume = {645},
          eid = {L2},
        pages = {L2},
          doi = {10.1051/0004-6361/202038532},
archivePrefix = {arXiv},
       eprint = {2006.01690},
 primaryClass = {astro-ph.GA},
       adsurl = {https://ui.adsabs.harvard.edu/abs/2021A&A...645L...2A}
}

@ARTICLE{2025A&A...701L...2Q,
       author = {{Quintana}, Alexis L. and {Hunt}, Emily L. and {Parul}, Hanna},
        title = "{How many stars form in compact clusters in the local Milky Way?}",
      journal = {\aap},
         year = 2025,
        month = sep,
       volume = {701},
          eid = {L2},
        pages = {L2},
          doi = {10.1051/0004-6361/202556366},
archivePrefix = {arXiv},
       eprint = {2508.12788},
 primaryClass = {astro-ph.GA},
       adsurl = {https://ui.adsabs.harvard.edu/abs/2025A&A...701L...2Q}
}

@ARTICLE{2010MNRAS.405..857G,
       author = {{Goddard}, Q.~E. and {Bastian}, N. and {Kennicutt}, R.~C.},
        title = "{On the fraction of star clusters surviving the embedded phase}",
      journal = {\mnras},
         year = 2010,
        month = jun,
       volume = {405},
       number = {2},
        pages = {857-869},
          doi = {10.1111/j.1365-2966.2010.16511.x},
archivePrefix = {arXiv},
       eprint = {1002.2894},
 primaryClass = {astro-ph.CO},
       adsurl = {https://ui.adsabs.harvard.edu/abs/2010MNRAS.405..857G}
}

@ARTICLE{2017ApJ...849..128C,
       author = {{Chandar}, Rupali and {Fall}, S. Michael and {Whitmore}, Bradley C. and {Mulia}, Alexander J.},
        title = "{The Fraction of Stars That Form in Clusters in Different Galaxies}",
      journal = {\apj},
         year = 2017,
        month = nov,
       volume = {849},
       number = {2},
          eid = {128},
        pages = {128},
          doi = {10.3847/1538-4357/aa92ce},
archivePrefix = {arXiv},
       eprint = {1806.11537},
 primaryClass = {astro-ph.GA},
       adsurl = {https://ui.adsabs.harvard.edu/abs/2017ApJ...849..128C}
}

@ARTICLE{2016ApJ...827...33J,
       author = {{Johnson}, L. Clifton and {Seth}, Anil C. and {Dalcanton}, Julianne J. and {Beerman}, Lori C. and {Fouesneau}, Morgan and {Lewis}, Alexia R. and {Weisz}, Daniel R. and {Williams}, Benjamin F. and {Bell}, Eric F. and {Dolphin}, Andrew E. and et al.},
        title = "{Panchromatic Hubble Andromeda Treasury. XVI. Star Cluster Formation Efficiency and the Clustered Fraction of Young Stars}",
      journal = {\apj},
         year = 2016,
        month = aug,
       volume = {827},
       number = {1},
          eid = {33},
        pages = {33},
          doi = {10.3847/0004-637X/827/1/33},
archivePrefix = {arXiv},
       eprint = {1606.05349},
 primaryClass = {astro-ph.GA},
       adsurl = {https://ui.adsabs.harvard.edu/abs/2016ApJ...827...33J}
}

@ARTICLE{2012MNRAS.426.3008K,
       author = {{Kruijssen}, J.~M. Diederik},
        title = "{On the fraction of star formation occurring in bound stellar clusters}",
      journal = {\mnras},
         year = 2012,
        month = nov,
       volume = {426},
       number = {4},
        pages = {3008-3040},
          doi = {10.1111/j.1365-2966.2012.21923.x},
archivePrefix = {arXiv},
       eprint = {1208.2963},
 primaryClass = {astro-ph.CO},
       adsurl = {https://ui.adsabs.harvard.edu/abs/2012MNRAS.426.3008K}
}

@ARTICLE{2024MNRAS.527.6732F,
       author = {{Farias}, Juan P. and {Offner}, Stella S.~R. and {Grudi{\'c}}, Michael Y. and {Guszejnov}, D{\'a}vid and {Rosen}, Anna L.},
        title = "{Stellar populations in STARFORGE: the origin and evolution of star clusters and associations}",
      journal = {\mnras},
         year = 2024,
        month = jan,
       volume = {527},
       number = {3},
        pages = {6732-6751},
          doi = {10.1093/mnras/stad3609},
archivePrefix = {arXiv},
       eprint = {2309.11415},
 primaryClass = {astro-ph.GA},
       adsurl = {https://ui.adsabs.harvard.edu/abs/2024MNRAS.527.6732F}
}

@ARTICLE{2022A&A...660A..61D,
       author = {{Dinnbier}, Franti{\v{s}}ek and {Kroupa}, Pavel and {Anderson}, Richard I.},
        title = "{Do the majority of stars form as gravitationally unbound?}",
      journal = {\aap},
         year = 2022,
        month = apr,
       volume = {660},
          eid = {A61},
        pages = {A61},
          doi = {10.1051/0004-6361/202142082},
archivePrefix = {arXiv},
       eprint = {2201.06582},
 primaryClass = {astro-ph.GA},
       adsurl = {https://ui.adsabs.harvard.edu/abs/2022A&A...660A..61D}
}

@ARTICLE{2026arXiv260531439K,
       author = {{Kos}, Janez and {Risojevi{\'c}}, Jovana and {Ilc}, Samo},
        title = "{Dynamics of tidal tails of open clusters: I. effects of bar, spiral arms and giant molecular clouds}",
      journal = {arXiv e-prints},
         year = 2026,
        month = may,
          eid = {arXiv:2605.31439},
        pages = {arXiv:2605.31439},
          doi = {10.48550/arXiv.2605.31439},
archivePrefix = {arXiv},
       eprint = {2605.31439},
 primaryClass = {astro-ph.GA},
       adsurl = {https://ui.adsabs.harvard.edu/abs/2026arXiv260531439K}
}

@ARTICLE{2003MNRAS.340..227B,
       author = {{Baumgardt}, Holger and {Makino}, Junichiro},
        title = "{Dynamical evolution of star clusters in tidal fields}",
      journal = {\mnras},
         year = 2003,
        month = mar,
       volume = {340},
       number = {1},
        pages = {227-246},
          doi = {10.1046/j.1365-8711.2003.06286.x},
archivePrefix = {arXiv},
       eprint = {astro-ph/0211471},
 primaryClass = {astro-ph},
       adsurl = {https://ui.adsabs.harvard.edu/abs/2003MNRAS.340..227B}
}

@ARTICLE{2025arXiv250913607H,
       author = {{Hutschenreuter}, S. and {Alves}, J. and {Posch}, L. and {Gro{\ss}schedl}, J. and {Piecka}, M. and {Miret-Roig}, N. and {Ratzenb{\"o}ck}, S. and {Swiggum}, C.},
        title = "{The velocity field of the Scorpius-Centaurus OB association}",
      journal = {arXiv e-prints},
         year = 2025,
        month = sep,
          eid = {arXiv:2509.13607},
        pages = {arXiv:2509.13607},
          doi = {10.48550/arXiv.2509.13607},
archivePrefix = {arXiv},
       eprint = {2509.13607},
 primaryClass = {astro-ph.GA},
       adsurl = {https://ui.adsabs.harvard.edu/abs/2025arXiv250913607H}
}

@BOOK{1987degc.book.....S,
       author = {{Spitzer}, Lyman},
        title = "{Dynamical evolution of globular clusters}",
         year = 1987,
       adsurl = {https://ui.adsabs.harvard.edu/abs/1987degc.book.....S}
}

@ARTICLE{2017MNRAS.468L..63B,
       author = {{Bovy}, Jo},
        title = "{Galactic rotation in Gaia DR1}",
      journal = {\mnras},
         year = 2017,
        month = jun,
       volume = {468},
       number = {1},
        pages = {L63-L67},
          doi = {10.1093/mnrasl/slx027},
archivePrefix = {arXiv},
       eprint = {1610.07610},
 primaryClass = {astro-ph.GA},
       adsurl = {https://ui.adsabs.harvard.edu/abs/2017MNRAS.468L..63B}
}

@INPROCEEDINGS{2023ASPC..534..129W,
       author = {{Wright}, N.~J. and {Kounkel}, M. and {Zari}, E. and {Goodwin}, S. and {Jeffries}, R.~D.},
        title = "{OB Associations}",
    booktitle = {Protostars and Planets VII},
         year = 2023,
       editor = {{Inutsuka}, S. and {Aikawa}, Y. and {Muto}, T. and {Tomida}, K. and {Tamura}, M.},
       series = {Astronomical Society of the Pacific Conference Series},
       volume = {534},
        month = jul,
        pages = {129},
       adsurl = {https://ui.adsabs.harvard.edu/abs/2023ASPC..534..129W}
}

@ARTICLE{2024Natur.631...49S,
       author = {{Swiggum}, Cameren and {Alves}, Jo{\~a}o and {Benjamin}, Robert and {Ratzenb{\"o}ck}, Sebastian and {Miret-Roig}, N{\'u}ria and {Gro{\ss}schedl}, Josefa and {Meingast}, Stefan and {Goodman}, Alyssa and {Konietzka}, Ralf and {Zucker}, Catherine and {Hunt}, Emily L. and {Reffert}, Sabine},
        title = "{Most nearby young star clusters formed in three massive complexes}",
      journal = {\nat},
         year = 2024,
        month = jul,
       volume = {631},
       number = {8019},
        pages = {49-53},
          doi = {10.1038/s41586-024-07496-9},
archivePrefix = {arXiv},
       eprint = {2406.06510},
 primaryClass = {astro-ph.GA},
       adsurl = {https://ui.adsabs.harvard.edu/abs/2024Natur.631...49S}
}

@ARTICLE{2002ARA&A..40..487F,
       author = {{Freeman}, Ken and {Bland-Hawthorn}, Joss},
        title = "{The New Galaxy: Signatures of Its Formation}",
      journal = {\araa},
         year = 2002,
        month = jan,
       volume = {40},
        pages = {487-537},
          doi = {10.1146/annurev.astro.40.060401.093840},
archivePrefix = {arXiv},
       eprint = {astro-ph/0208106},
 primaryClass = {astro-ph},
       adsurl = {https://ui.adsabs.harvard.edu/abs/2002ARA&A..40..487F}
}

@ARTICLE{1980ApJ...235..986H,
       author = {{Hills}, J.~G.},
        title = "{The effect of mass loss on the dynamical evolution of a stellar system - Analytic approximations}",
      journal = {\apj},
         year = 1980,
        month = feb,
       volume = {235},
        pages = {986-991},
          doi = {10.1086/157703},
       adsurl = {https://ui.adsabs.harvard.edu/abs/1980ApJ...235..986H}
}

@ARTICLE{2006MNRAS.373..752G,
       author = {{Goodwin}, Simon P. and {Bastian}, Nate},
        title = "{Gas expulsion and the destruction of massive young clusters}",
      journal = {\mnras},
         year = 2006,
        month = dec,
       volume = {373},
       number = {2},
        pages = {752-758},
          doi = {10.1111/j.1365-2966.2006.11078.x},
archivePrefix = {arXiv},
       eprint = {astro-ph/0609477},
 primaryClass = {astro-ph},
       adsurl = {https://ui.adsabs.harvard.edu/abs/2006MNRAS.373..752G}
}

@ARTICLE{2010MNRAS.409L..54B,
       author = {{Bressert}, E. and {Bastian}, N. and {Gutermuth}, R. and {Megeath}, S.~T. and {Allen}, L. and {Evans}, II, Neal J. and {Rebull}, L.~M. and {Hatchell}, J. and {Johnstone}, D. and {Bourke}, T.~L. and {Cieza}, L.~A. and {Harvey}, P.~M. and {Merin}, B. and {Ray}, T.~P. and {Tothill}, N.~F.~H.},
        title = "{The spatial distribution of star formation in the solar neighbourhood: do all stars form in dense clusters?}",
      journal = {\mnras},
         year = 2010,
        month = nov,
       volume = {409},
       number = {1},
        pages = {L54-L58},
          doi = {10.1111/j.1745-3933.2010.00946.x},
archivePrefix = {arXiv},
       eprint = {1009.1150},
 primaryClass = {astro-ph.SR},
       adsurl = {https://ui.adsabs.harvard.edu/abs/2010MNRAS.409L..54B}
}

@ARTICLE{2020MNRAS.495..663W,
       author = {{Ward}, Jacob L. and {Kruijssen}, J.~M. Diederik and {Rix}, Hans-Walter},
        title = "{Not all stars form in clusters - Gaia-DR2 uncovers the origin of OB associations}",
      journal = {\mnras},
         year = 2020,
        month = jun,
       volume = {495},
       number = {1},
        pages = {663-685},
          doi = {10.1093/mnras/staa1056},
archivePrefix = {arXiv},
       eprint = {1910.06974},
 primaryClass = {astro-ph.SR},
       adsurl = {https://ui.adsabs.harvard.edu/abs/2020MNRAS.495..663W}
}

@ARTICLE{2005A&A...441..117L,
       author = {{Lamers}, H.~J.~G.~L.~M. and {Gieles}, M. and {Bastian}, N. and {Baumgardt}, H. and {Kharchenko}, N.~V. and {Portegies Zwart}, S.},
        title = "{An analytical description of the disruption of star clusters in tidal fields with an application to Galactic open clusters}",
      journal = {\aap},
         year = 2005,
        month = oct,
       volume = {441},
       number = {1},
        pages = {117-129},
          doi = {10.1051/0004-6361:20042241},
archivePrefix = {arXiv},
       eprint = {astro-ph/0505558},
 primaryClass = {astro-ph},
       adsurl = {https://ui.adsabs.harvard.edu/abs/2005A&A...441..117L}
}

@ARTICLE{2006MNRAS.371..793G,
       author = {{Gieles}, M. and {Portegies Zwart}, S.~F. and {Baumgardt}, H. and {Athanassoula}, E. and {Lamers}, H.~J.~G.~L.~M. and {Sipior}, M. and {Leenaarts}, J.},
        title = "{Star cluster disruption by giant molecular clouds}",
      journal = {\mnras},
         year = 2006,
        month = sep,
       volume = {371},
       number = {2},
        pages = {793-804},
          doi = {10.1111/j.1365-2966.2006.10711.x},
archivePrefix = {arXiv},
       eprint = {astro-ph/0606451},
 primaryClass = {astro-ph},
       adsurl = {https://ui.adsabs.harvard.edu/abs/2006MNRAS.371..793G}
}

@ARTICLE{2023A&A...678A..71R,
       author = {{Ratzenb{\"o}ck}, Sebastian and {Gro{\ss}schedl}, Josefa E. and {Alves}, Jo{\~a}o and {Miret-Roig}, N{\'u}ria and {Bomze}, Immanuel and {Forbes}, John and {Goodman}, Alyssa and {Hacar}, {\'A}lvaro and {Lin}, Doug and {Meingast}, Stefan and {M{\"o}ller}, Torsten and {Piecka}, Martin and {Posch}, Laura and {Rottensteiner}, Alena and {Swiggum}, Cameren and {Zucker}, Catherine},
        title = "{The star formation history of the Sco-Cen association. Coherent star formation patterns in space and time}",
      journal = {\aap},
         year = 2023,
        month = oct,
       volume = {678},
          eid = {A71},
        pages = {A71},
          doi = {10.1051/0004-6361/202346901},
archivePrefix = {arXiv},
       eprint = {2302.07853},
 primaryClass = {astro-ph.SR},
       adsurl = {https://ui.adsabs.harvard.edu/abs/2023A&A...678A..71R}
}

@ARTICLE{2024A&A...685A..82E,
       author = {{Edenhofer}, Gordian and {Zucker}, Catherine and {Frank}, Philipp and {Saydjari}, Andrew K. and {Speagle}, Joshua S. and {Finkbeiner}, Douglas and {En{\ss}lin}, Torsten A.},
        title = "{A parsec-scale Galactic 3D dust map out to 1.25 kpc from the Sun}",
      journal = {\aap},
         year = 2024,
        month = may,
       volume = {685},
          eid = {A82},
        pages = {A82},
          doi = {10.1051/0004-6361/202347628},
archivePrefix = {arXiv},
       eprint = {2308.01295},
 primaryClass = {astro-ph.GA},
       adsurl = {https://ui.adsabs.harvard.edu/abs/2024A&A...685A..82E}
}

@ARTICLE{2023MNRAS.524.1855Z,
       author = {{Zhang}, Xiangyu and {Green}, Gregory M. and {Rix}, Hans-Walter},
        title = "{Parameters of 220 million stars from Gaia BP/RP spectra}",
      journal = {\mnras},
         year = 2023,
        month = sep,
       volume = {524},
       number = {2},
        pages = {1855-1884},
          doi = {10.1093/mnras/stad1941},
archivePrefix = {arXiv},
       eprint = {2303.03420},
 primaryClass = {astro-ph.SR},
       adsurl = {https://ui.adsabs.harvard.edu/abs/2023MNRAS.524.1855Z}
}

@ARTICLE{2022MNRAS.515..167G,
       author = {{Guszejnov}, D{\'a}vid and {Markey}, Carleen and {Offner}, Stella S.~R. and {Grudi{\'c}}, Michael Y. and {Faucher-Gigu{\`e}re}, Claude-Andr{\'e} and {Rosen}, Anna L. and {Hopkins}, Philip F.},
        title = "{Cluster assembly and the origin of mass segregation in the STARFORGE simulations}",
      journal = {\mnras},
         year = 2022,
        month = sep,
       volume = {515},
       number = {1},
        pages = {167-184},
          doi = {10.1093/mnras/stac1737},
archivePrefix = {arXiv},
       eprint = {2201.01781},
 primaryClass = {astro-ph.GA},
       adsurl = {https://ui.adsabs.harvard.edu/abs/2022MNRAS.515..167G}
}

@ARTICLE{2020ApJ...889..108A,
       author = {{Amard}, Louis and {Matt}, Sean P.},
        title = "{The Impact of Metallicity on the Evolution of the Rotation and Magnetic Activity of Sun-like Stars}",
      journal = {\apj},
         year = 2020,
        month = feb,
       volume = {889},
       number = {2},
          eid = {108},
        pages = {108},
          doi = {10.3847/1538-4357/ab6173},
archivePrefix = {arXiv},
       eprint = {2001.10404},
 primaryClass = {astro-ph.SR},
       adsurl = {https://scixplorer.org/abs/2020ApJ...889..108A}
}

@ARTICLE{2020ApJ...888...43C,
       author = {{Claytor}, Zachary R. and {van Saders}, Jennifer L. and {Santos}, {\^A}ngela R.~G. and {Garc{\'\i}a}, Rafael A. and {Mathur}, Savita and {Tayar}, Jamie and {Pinsonneault}, Marc H. and {Shetrone}, Matthew},
        title = "{Chemical Evolution in the Milky Way: Rotation-based Ages for APOGEE-Kepler Cool Dwarf Stars}",
      journal = {\apj},
         year = 2020,
        month = jan,
       volume = {888},
       number = {1},
          eid = {43},
        pages = {43},
          doi = {10.3847/1538-4357/ab5c24},
archivePrefix = {arXiv},
       eprint = {1911.04518},
 primaryClass = {astro-ph.SR},
       adsurl = {https://scixplorer.org/abs/2020ApJ...888...43C}
}

@ARTICLE{2026ApJS..287....8G,
       author = {{Gagn{\'e}}, Jonathan and {Moranta}, Leslie and {Faherty}, Jacqueline K. and {Curtis}, Jason Lee and {Bickle}, Thomas P. and {Couture}, Dominic and {Chiasson David}, Am{\'e}lie and {Christie}, Katie and {Lambier}, Samantha and {Leclerc}, Elise and et al.},
        title = "{The Montreal Open Clusters and Associations (MOCA) Database: A Census of Nearby Associations, Open Clusters, and Young Substellar Objects within 500 pc of the Sun}",
      journal = {\apjs},
         year = 2026,
        month = nov,
       volume = {287},
       number = {1},
          eid = {8},
        pages = {8},
          doi = {10.3847/1538-4365/ae9b09},
archivePrefix = {arXiv},
       eprint = {2602.15695},
 primaryClass = {astro-ph.SR},
       adsurl = {https://scixplorer.org/abs/2026ApJS..287....8G}
}

@ARTICLE{2020RSOS....701271P,
       author = {{Parker}, Richard J.},
        title = "{The birth environment of planetary systems}",
      journal = {Royal Society Open Science},
         year = 2020,
        month = nov,
       volume = {7},
       number = {11},
          eid = {201271},
        pages = {201271},
          doi = {10.1098/rsos.201271},
archivePrefix = {arXiv},
       eprint = {2007.07890},
 primaryClass = {astro-ph.EP},
       adsurl = {https://scixplorer.org/abs/2020RSOS....701271P}
}

@ARTICLE{1998MNRAS.295..691B,
       author = {{Bonnell}, Ian A. and {Davies}, Melvyn B.},
        title = "{Mass segregation in young stellar clusters}",
      journal = {\mnras},
         year = 1998,
        month = apr,
       volume = {295},
       number = {3},
        pages = {691-698},
          doi = {10.1046/j.1365-8711.1998.01372.x},
       adsurl = {https://scixplorer.org/abs/1998MNRAS.295..691B}
}
\bibliographystyle{aasjournalv7.1}

\end{document}